\documentclass[%
 reprint,
 amsmath,amssymb,
 aps,
 superscriptaddress,
]{revtex4-2}

\usepackage{docmute}

\usepackage{amsmath, amssymb}
\usepackage{amsthm}
\usepackage{graphicx}
\usepackage{dcolumn}
\usepackage{bm}
\usepackage{xcolor}
\usepackage{tikz-cd}
\usepackage{comment}
\usepackage{booktabs, makecell}
\usepackage{hyperref}
\hypersetup{
  colorlinks=true,
  linkcolor=blue,
  citecolor=blue,
  urlcolor=black
}
\usepackage{dsfont}

\newcommand{\HilSurv}{h_s}
\newcommand{\HilSurvParameter}{\xi}
\newcommand{\one}{\mathbbm{1}}
\newcommand{\N}{\mathbb{N}}
\newcommand{\Z}{\mathbb{Z}}
\newcommand{\R}{\mathbb{R}}
\newcommand{\field}{\mathbb{F}}
\newcommand{\OO}{\mathcal{O}}
\newcommand{\Offset}{\mathcal{O}}
\newcommand{\Cech}{\mathcal{C}}
\newcommand{\Geo}{\mathcal{G}}
\newcommand{\EuDist}{\dist_\mathrm{euc}}
\newcommand{\GeoDist}{\dist_\mathrm{geo}}
\newcommand{\GraphDist}{\dist_\mathrm{gra}}

\newcommand{\microm}{{\textmu}m}
\newcommand{\original}{\textsc{original}}
\newcommand{\smooth}{\textsc{smooth}}
\newcommand{\smoothresized}{\textsc{smooth\_resized}}

\DeclareMathOperator{\Prob}{P}

\DeclareMathOperator{\len}{L}
\DeclareMathOperator{\id}{id}
\DeclareMathOperator{\dist}{\mathnormal{d}}
\DeclareMathOperator{\rk}{rk}

\newcommand{\cse}[1]{\textcolor{red}{\textbf{CSElab:} #1}}
\newcommand{\dendrites}[1]{\textcolor{blue}{\textbf{Brandeis:} #1}}
\newcommand{\robtodo}[1]{\textcolor{orange}{\textbf{RobToDo:} #1}}
\newcommand{\leontodo}[1]{\textcolor{magenta}{\textbf{LeonToDo:} #1}}

\newcommand{\si}{\ifisarxivversion \textit{Appendices}\else\textit{Supplementary Material}\fi}
\newcommand{\indicatorone}{\mathds{1}}

\newcommand{\SIref}[1]{\ifisarxivversion Appendix~\ref{#1}\else the \si\fi}
\newcommand{\secref}[1]{\ifisarxivversion Appendix~\ref{#1}\else Section~\ref{#1}\fi}

\newtheorem{theorem}{Theorem}

\newtheorem{definition}[theorem]{Definition}

\makeatletter\def\p@subsection{}\makeatother
\newif\ifisarxivversion
\isarxivversiontrue

\newcommand{\arxivappendices}{%
  \clearpage
  \onecolumngrid
  \appendix
  \renewcommand{\thesubsection}{\thesection.\arabic{subsection}}%
  \begingroup

    \def\maketitle{}%
    \renewcommand{\tableofcontents}{}%
    \renewcommand{\title}[2][]{}%
    \renewcommand{\author}[2][]{}%
    \renewcommand{\affiliation}[2][]{}%
    \renewcommand{\altaffiliation}[2][]{}%
    \renewcommand{\email}[2][]{}%
    \renewcommand{\homepage}[2][]{}%
    \renewcommand{\bibliography}[1]{}%
    \documentclass[
  aps,
  prl,
  reprint,
  onecolumn,
  superscriptaddress
]{revtex4-2}
\setcounter{secnumdepth}{2}
\makeatletter\def\p@subsection{}\makeatother
\renewcommand{\thesection}{S\arabic{section}}
\renewcommand{\thesubsection}{\thesection.\arabic{subsection}}
\renewcommand{\thefigure}{S\arabic{figure}}
\renewcommand{\thetable}{S\arabic{table}}
\renewcommand{\theequation}{S\arabic{equation}}

\newif\ifisarxivversion

\makeatletter
\newcommand*{\addFileDependency}[1]{%
  \typeout{(#1)}%
  \@addtofilelist{#1}%
  \IfFileExists{#1}{}{\typeout{No file #1.}}%
}
\makeatother
\usepackage{xr}
\newcommand*{\myexternaldocument}[1]{%
  \externaldocument{#1}%
  \addFileDependency{#1.tex}%
  \addFileDependency{#1.aux}%
}

\myexternaldocument{main}

\begin{document}
\providecommand{\SIname}{\ifisarxivversion Appendix\else \si \fi}

\title{Supplementary Material for: \\Curvature topological data analysis distinguishes morphological transitions in biology}

\author{Robert A. McDonald}
\altaffiliation{These authors contributed equally to this work.}
\affiliation{Mathematical Institute, University of Oxford, Radcliffe Observatory Quarter, Oxford OX2 6GG, United Kingdom}

\author{Leon Renkin}
\altaffiliation{These authors contributed equally to this work.}
\affiliation{Max Planck Institute of Molecular Cell Biology and Genetics, 01307 Dresden, Germany}
\affiliation{Center for Systems Biology Dresden, 01307 Dresden, Germany}
\affiliation{Faculty of Mathematics, Technische Universit{\"a}t Dresden,
  01062 Dresden, Germany}

\author{Abdel Kader A. Geraldo} 
\affiliation{Department of Mathematics, Brandeis University, Waltham, MA 02453, USA}

\author{Lucas Amoudruz} 
\affiliation{School of Engineering and Applied Sciences, Harvard University, Cambridge, MA 02138, USA}

\author{Petros Koumoutsakos} 
\affiliation{School of Engineering and Applied Sciences, Harvard University, Cambridge, MA 02138, USA}

\author{Helen M. Byrne}
\affiliation{Mathematical Institute, University of Oxford, Radcliffe Observatory Quarter, Oxford OX2 6GG, United Kingdom}
\affiliation{Ludwig Institute for Cancer Research, Nuffield Department of Medicine,
University of Oxford, Oxford OX3 7DQ, United Kingdom}

\author{Thomas G. Fai} 
\affiliation{Department of Mathematics, Brandeis University, Waltham, MA 02453, USA}

\author{Heather A. Harrington}
\affiliation{Max Planck Institute of Molecular Cell Biology and Genetics, 01307 Dresden, Germany}
\affiliation{Center for Systems Biology Dresden, 01307 Dresden, Germany}
\affiliation{Faculty of Mathematics, Technische Universit{\"a}t Dresden,
  01062 Dresden, Germany}
\affiliation{Mathematical Institute, University of Oxford, Radcliffe Observatory Quarter, Oxford OX2 6GG, United Kingdom}

\maketitle
\tableofcontents
\clearpage

\section{Overview}

In this \SIname, we provide additional details about the methodology used in the main text{\ifisarxivversion \else \ of \textit{Curvature topological data analysis distinguishes morphological transitions in biology}\fi}.

We review well-known notions of surface curvature and discuss how to approximate curvature on biological surface mesh data in \secref{SI:sec:curvature}.
We plot curvature approximations for four curvature types for different red blood cells and segments of neuronal dendrites.

In \secref{SI:sec:bifiltrations} we present a rigorous introduction to bifiltrations, multiparameter persistent homology (MPH), and the two vectorization methods of MPH we use (the Hilbert matrix and persistence landscapes).
In particular, we give a full definition of the geodesic bifiltration and explain the combinatorial approximation, based on graph distance, that we use in our computations.

\secref{SI:sec:rbc_results} provides additional information on the red blood cell (RBC) classification results presented in the main text.
We show an example geodesic bifiltration and the corresponding persistence landscapes for each RBC type. 
We discuss our choice of each hyperparameter used in our pipeline
and compare different curvature types.

The Hilbert-count survival curve, which approximates the number of spines on a neuronal dendrite, is constructed in \secref{SI:sec:ds_results}.
In particular, we show how to define the region of interest (ROI) in parameter space, which is required to define the Hilbert-count survival curve. 
We present count results for the full dendrite dataset analyzed in this study, giving 28 examples in total.
We also provide a gallery of some examples where our spine count estimate differs from expert annotations and discuss why this happens.
We show that the counts obtained by our novel geodesic bifiltration strongly outperform counting results yielded by standard filtrations based on Euclidean distance.
Additionally, we compare different curvature types and investigate the effects of mesh smoothing and downsampling on the spine counts.

\clearpage

\section{Curvature}
\label{SI:sec:curvature}
\subsection{Types of curvature on surfaces}
There are four standard measures of curvature on surfaces: maximum principal curvature, minimum principal curvature, mean curvature and Gaussian curvature.
We give brief and intuitive descriptions of these curvature types below, and refer the reader to \cite{panozzo2010curvature} and \cite{rbc_curvature} for a more thorough treatment.

Curvatures $\kappa: S \to \R$ may be defined on a surface $S \subseteq \R^3$ which is `smooth', in the sense that a tangent plane may be defined at each point on the surface, which varies differentiably between nearby points. 
To compute curvature, a normal vector, which is orthogonal to the tangent plane, must be defined at each point on the surface.
We adopt the convention that the normal vector points outward from the interior of each RBC or dendritic spine.

At each point, the surface may bend away from the normal vector in some directions and towards it in others. 
The principal curvatures $\kappa_1$ and $\kappa_2$ are called maximum and minimum curvatures respectively, and they measure the maximum and minimum extents to which the surface bends away from the normal vector at each point.
In locally convex regions, the surface bends away from the (outward pointing) normal vector in all directions, meaning that $\kappa_1, \kappa_2 >0$.
In locally concave regions, the surface bends towards the normal vector in all directions, meaning that $\kappa_1, \kappa_2 <0$. 
In saddle-like regions, the surface bends away from the normal in some directions and towards the normal in others, meaning that $\kappa_1>0>\kappa_2$.
On a flat plane, for example, both principal curvatures are zero at every point.
On a sphere, however, the principal curvatures are positive and equal at every point.
The two principal curvatures may be summarized as the mean curvature $(\kappa_1 + \kappa_2)/2$ or the Gaussian product curvature $\kappa_1 \cdot \kappa_2$.

\subsection{Approximating curvature on mesh data}

The RBC and dendrite data are triangulated meshes rather than smooth surfaces.
We therefore compute an approximate analogue of principal curvature at each vertex using the \texttt{libigl} Python package~\cite{libigl}.
Each vertex in the mesh corresponds to a point on the underlying biological surface. 
The \texttt{libigl} package considers all vertices within a predefined `principal radius' \cite{panozzo2010curvature} of this point, and fits a smooth surface to those vertices.
The principal curvatures $\kappa_1$ and $\kappa_2$ of this fitted surface may be computed analytically, and these serve as approximations to the principal curvatures of the underlying surface at that point.
The principal radius parameter is measured in number of edges on the mesh.
A small value of the principal radius parameter results in the approximated curvature being sensitive to noise and local mesh variations.
Larger values of the principal radius give approximations which are more robust with respect to mesh vertex perturbations, but may obscure small-scale geometric features. 
We make a heuristic choice of principal radius for RBC and dendritic spine datasets, which we discuss in \secref{SI:sec:rbc_results} and \secref{SI:sec:ds_results}.

Each of the four curvature types would generate a different geodesic bifiltration on an RBC or dendritic spine mesh.
Figures \ref{SI:fig:rbc_curvature_types} and \ref{SI:fig:ds_curvature_types} show four copies of several RBC and dendritic spine meshes, each colored according to a different curvature type. 

\subsection{Curvature of red blood cells}
\begin{figure}[b]
    \centering
    \includegraphics[width=.65\linewidth]{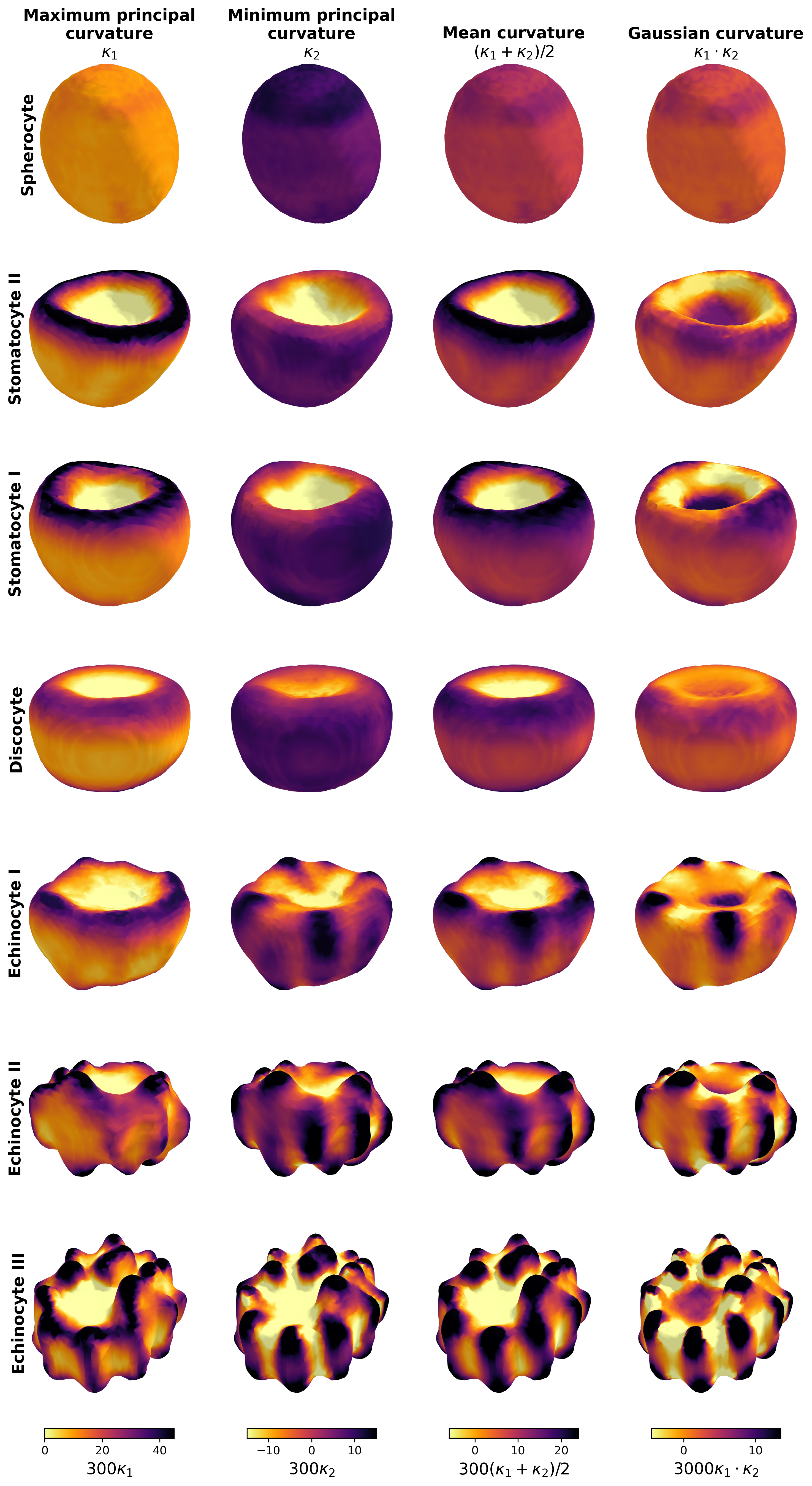}
    \caption{Red blood cells on the SDE pathway, each colored according to one of the four curvature types: maximum $\kappa_1$, minimum $\kappa_2$, mean $(\kappa_1 + \kappa_2)/2$, and Gaussian product $\kappa_1 \cdot \kappa_2$.
}\label{SI:fig:rbc_curvature_types}
\end{figure}

 To choose which curvature type to use when analyzing the RBCs, we consider Figure \ref{SI:fig:rbc_curvature_types}.
We seek a curvature type which will distinguish the characteristic features of each RBC type as topological features in the geodesic bifiltration.
Echinocyte spikes have positive curvature for all curvature types, and any choice of curvature would represent these as connected components in the geodesic bifiltration. 
However, the ridges which surround the concave indentations in the stomatocytes and discocytes are only represented as loops when using either maximum $\kappa_1$ or mean $(\kappa_1 + \kappa_2)/2$ curvature. 
In \secref{SI:sec:rbc_results}, we perform an empirical analysis of the RBC dataset to determine which of these two curvatures provides a stronger classification of SDE type. 
The maximum $\kappa_1$ curvature provides the better classification, which is why it is used in Figure \ref{fig:rbc_classifier} of the main text. 

\clearpage

\subsection{Curvature of dendritic spines}

\begin{figure}[h!]
    \centering
    \includegraphics[width=.65\linewidth]{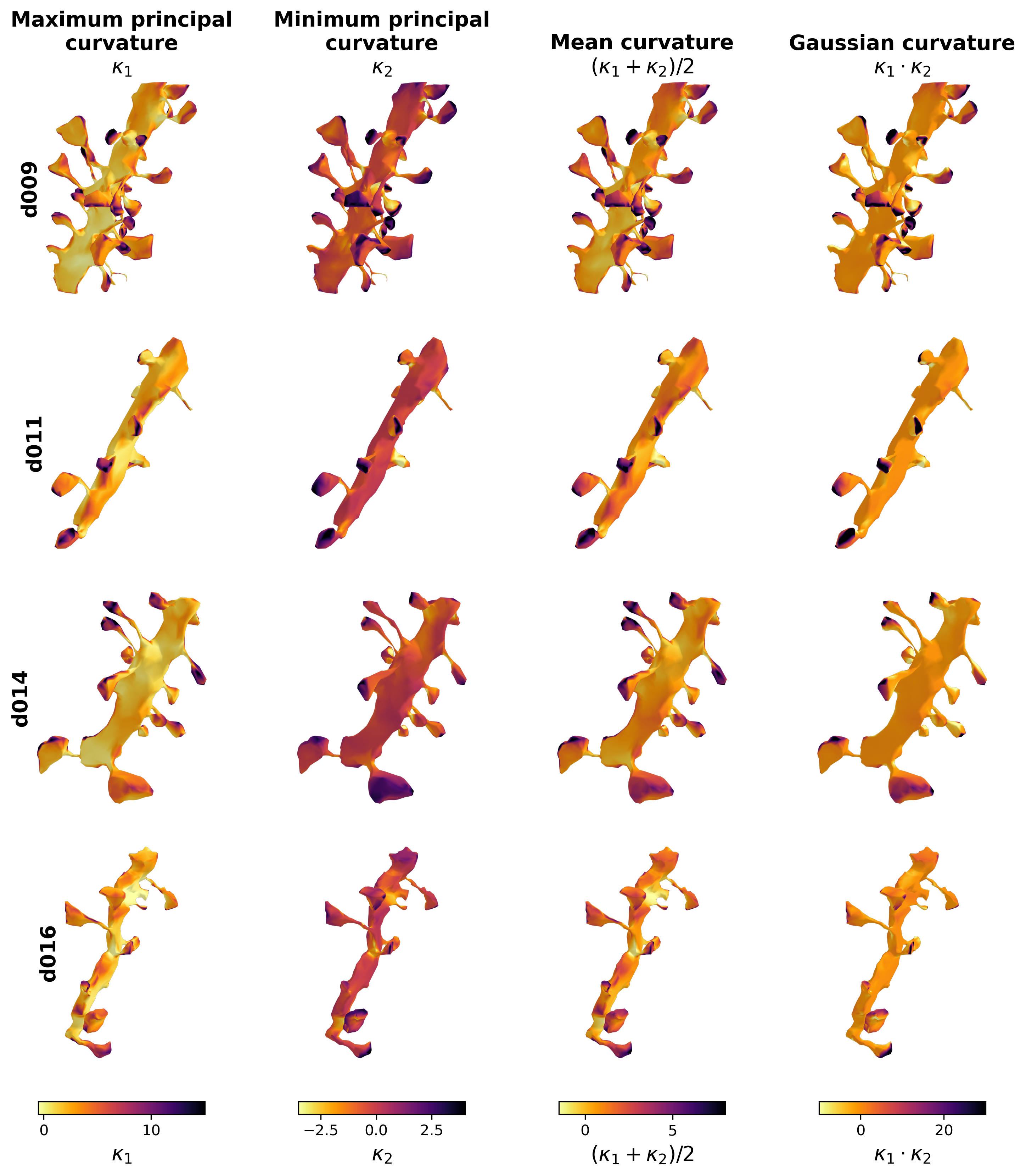}
    \caption{Four dendrite segments, each colored according to one of the four curvature types: maximum $\kappa_1$, minimum $\kappa_2$, mean $(\kappa_1 + \kappa_2)/2$, and Gaussian product $\kappa_1 \cdot \kappa_2$.
    }
    \label{SI:fig:ds_curvature_types}
\end{figure}

To analyze the dendrite datasets, we seek a curvature type which will enable us to count spines.
Gaussian product curvature is positive on dome-like regions ($\kappa_1,\kappa_2>0$), zero on cylindrical regions ($\kappa_2=0$) and negative on saddle-like regions ($\kappa_1>0>\kappa_2$).
On dendritic spines, therefore, Gaussian product curvature will be positive on spine heads, zero on the dendrite shaft and spine necks, and negative at the intersection of spine necks with the dendrite shaft; see Figure~\ref{SI:fig:ds_curvature_types}.
Positive Gaussian product curvature will hence represent points on different spine heads as separate connected components in the geodesic bifiltration, which is why we use it to compute the Hilbert-count survival curves in Figure \ref{fig:dendritecount} of the main text.
We note that the same reasoning holds for minimum $\kappa_2$ curvature, 
making it another suitable choice of curvature type for spine counting. 
\vspace{2em}
\clearpage

\section{Bifiltrations and 2-parameter persistent homology}
\label{SI:sec:bifiltrations}
In the main text, we present the geodesic bifiltration which we use to compute multiparameter persistent homology (MPH) on RBCs and dendrite segments.
Here, we give a formal definition of a bifiltration and show how the geodesic bifiltration compares to the more conventional `Euclidean bifiltration', which is a 2-parameter variant of the offset filtration for level sets.
We also formally define the combinatorial approximation of the geodesic bifiltration based on the graph distance which we use to compute MPH in this work.  
We refer the reader to \cite{Botnan2023} for a more thorough introduction to bifiltrations and multiparameter persistent homology.

\subsection{Euclidean and geodesic bifiltrations}

\begin{definition}[Bifiltrations]
    A \emph{sublevel bifiltration} is a family of topological spaces $X_{s,t}$ for $(s,t)\in \R^2$ 
    such that $X_{s_1,t_1}\subseteq X_{s_2,t_2}$ whenever $s_1\leq s_2$ and $t_1\leq t_2$.
    A sublevel bifiltration of simplicial complexes $K_{\bullet}$ is a family of simplicial complexes $K_{s,t}$ for $(s,t)\in \R^2$ 
    such that $K_{s_1,t_1}\subseteq K_{s_2,t_2}$ whenever $(s_1,t_1)\leq(s_2,t_2)$.

    Similarly, a \emph{superlevel bifiltration} is a family of topological spaces $X_{s,t}$ for $(s,t)\in \R^2$ 
    such that $X_{s_1,t_1}\subseteq X_{s_2,t_2}$ whenever $s_1\leq s_2$ and $t_1\geq t_2$. 
    Superlevel bifiltrations of simplicial complexes are defined analogously.

\end{definition}

A bifiltration, also called a 2-parameter filtration, can be viewed as a 2-parameter grid of increasing topological spaces. 
Diagram \ref{SI:eq:bifiltration} provides an illustration of a general sublevel bifiltration in which the arrows represent inclusion maps between topological spaces.

\begin{equation}
\begin{tikzcd}[column sep=.75em, row sep=1em]
X_{s_0,t_J} \arrow[r, hook]
& \cdots \arrow[r, hook]
& X_{s_i,t_J} \arrow[r, hook]
& \cdots \arrow[r, hook]
& X_{s_I,t_J} \\
\vdots\arrow[u, hook] & & \vdots\arrow[u, hook] & & \vdots\arrow[u, hook] \\
X_{s_0,t_j} \arrow[r, hook] \arrow[u, hook]
& \cdots \arrow[r, hook]
& X_{s_i,t_j} \arrow[r, hook] \arrow[u, hook]
& \cdots \arrow[r, hook]
& X_{s_I,t_j} \arrow[u, hook] \\
\vdots \arrow[u, hook]& & \vdots \arrow[u, hook]& & \vdots\arrow[u, hook] \\
X_{s_0,t_0} \arrow[r, hook] \arrow[u, hook]
& \cdots \arrow[r, hook]
& X_{s_i,t_0} \arrow[r, hook] \arrow[u, hook]
& \cdots \arrow[r, hook]
& X_{s_I,t_0} \arrow[u, hook]
\end{tikzcd}
\label{SI:eq:bifiltration}
\end{equation}

If $X_{s,t}$ is a superlevel bifiltration, then $X_{s,-t}$ is a sublevel bifiltration. 
The study of superlevel and sublevel bifiltrations is thus equivalent.
Literature on multiparameter persistence and software implementations often only use sublevel bifiltrations, and simply refer to them as bifiltrations.

For a metric $\dist$ on a metric space, we denote the $r$-ball at $v$ with respect to $\dist$ by $B_r(v,{\dist})=\{x:d(v,x)\leq r\}$.
We denote the Euclidean distance on $\R^n$ by $\EuDist$.

\begin{definition}[Euclidean bifiltration]\label{def:euclidean-bifilt}
    Let $X\subseteq\R^n$ and $f:X\to \R$ be a function defined on points in $X$.
    The Euclidean sublevel and superlevel bifiltrations of $X$ with respect to $f$ are defined as 
    \[
    E^{\leq f}_{r,c}:=\bigcup_{v\in f^{-1}((-\infty, c])}B_r(v,{\EuDist})\quad \text{ and } 
    \quad E^{\geq f}_{r,c}:=\bigcup_{v\in f^{-1}([c,\infty))}B_r(v,{\EuDist}).
    \]
\end{definition}

The Delaunay bifiltration, which was introduced in~\cite{DelaunayBifiltrations}, is a filtered simplicial complex which has isomorphic persistent homology to the Euclidean bifiltration.
The Delaunay bifiltration is therefore commonly used to enable efficient computation of persistent homology of the Euclidean bifiltration.

\begin{definition}[Geodesic bifiltration]\label{def:geodesic-bifilt}
    Let $S\subseteq\R^3$ be a surface and let $\GeoDist$ be the geodesic distance on $S$.
    Let $X\subseteq S$ and $f:X\to \R$.
    The geodesic sublevel and superlevel bifiltrations of $X$ with respect to $f$ are given by 
    \[
    G^{\leq f}_{r,c}:=\bigcup_{v\in f^{-1}((-\infty, c])}B_r(v,{\GeoDist})\quad \text{ and } 
    \quad G^{\geq f}_{r,c}:=\bigcup_{v\in f^{-1}([c,\infty))}B_r(v,{\GeoDist}).
    \]
\end{definition}

Since the geodesic distance is expensive to compute on a triangulated mesh surface, we instead construct a combinatorial proxy for the true geodesic bifiltration.
Let $K$ be a triangulation of a surface in $\R^3$. 
Denote the set of vertices by $K^{(0)}$, the set of edges by $K^{(1)}$ and the set of triangles by $K^{(2)}$.
We use the shortest-path distance on the $1$-skeleton of $K$ in place of the true geodesic distance of the underlying surface.
Specifically, for vertices $v_1,v_2\in K^{(0)}$, 
we define the \emph{graph-geodesic distance} $\GraphDist(v_1,v_2)$ as the length of the minimal path from $v_1$ to $v_2$ consisting of edges in $K^{(1)}$.
Here, the length of a path refers to the sum of the Euclidean lengths of its edges.
The graph-geodesic distance is a computationally inexpensive and discrete proxy for the geodesic distance on the triangulated surface.

For subsets of vertices $W\subseteq K^{(0)}$ and a vertex $v\in K^{(0)}$, we set $\GraphDist(v,W)=\inf_{v'\in W}\GraphDist(v,v')$, and given an edge $e\in K^{(1)}$, we denote its length by $L(e)$.
These definitions allow us to define our approximation of the geodesic bifiltration.

\begin{definition}[Combinatorial geodesic bifiltration]
    Let $K$ be a triangulation of a surface in $\R^3$ and $f:K^{(0)}\to \R$.
    The \emph{combinatorial geodesic sublevel bifiltration} $K^{\leq f}_{r,c}$ is constructed as follows:
    \begin{enumerate}
        \item For a vertex $v\in K^{(0)}$, $v$ is in $K^{\leq f}_{r,c}$ if and only if $\GraphDist\big(v,f^{-1}\big((-\infty,c]\big)\big)\leq r$.
        \item An edge $e\in K^{(1)}$ with faces $v_1,v_2\in K^{(0)}$ is in $K^{\leq f}_{r,c}$ if and only if $\exists i\in\{1,2\}$ such that $v_i\in K^{\leq f}_{r-\len(e),c}$.
        \item A triangle $t\in K^{(2)}$ is in $K^{\leq f}_{r,c}$ if and only if all its facets $e_1,e_2,e_3\in K^{(1)}$ are in $K^{\leq f}_{r,c}$.
    \end{enumerate}
    The \emph{combinatorial geodesic superlevel bifiltration} $K^{\geq f}_{r,c}$ is constructed analogously, with the only difference being that a vertex $v\in K^{(0)}$ gets added to $K^{\geq f}_{r,c}$ if and only if $\GraphDist\big(v,f^{-1}\big([c,\infty)\big)\big)\leq r$.
\end{definition}

The constructive nature of this definition enables us to utilize a multi-source Dijkstra algorithm \cite{introtoalgorithms} to efficiently compute the combinatorial geodesic bifiltration.
We use the combinatorial geodesic bifiltration as a proxy for the geodesic bifiltration in all our computations. 
We note that the combinatorial geodesic bifiltration is a multicritical filtration (see \cite{Botnan2023} for a definition of multicriticality). 
 
\subsection{Bipersistence modules}

For $s_1,s_2,t_1,t_2\in \R$, we write $(s_1,t_1)\leq(s_2,t_2)$ if $s_1\leq s_2$ and $t_1\leq t_2$.
This yields a partial order on $\R\times\R$.
For the remainder of this section, we fix a field $\field$, and all vector spaces in this section are defined over this field.
The multipers Python package \cite{multipers}, which we utilize to compute multiparameter persistent homology, uses the $2$-element finite field $\field=\field_2$ because $\field_2$ enables efficient algebraic computations. 

\begin{definition}[Persistence modules]\label{def:pers-module}
    A \emph{sublevel bipersistence module} $(V_\bullet,\phi)$, also called a 2-parameter persistence module, consists of a family of finite-dimensional vector spaces $V_{s,t}$ for $(s,t)\in \R^2$ together with maps $\phi((s_1,t_1)\leq(s_2,t_2)):V_{s_1,t_1}\to V_{s_2,t_2}$ for $(s_1,t_1)\leq(s_2,t_2)$ which satisfy
    \begin{enumerate}
        \item $\phi((s,t)\leq(s,t))=\id_{V_{s,t}}$ for $s,t\in \R$
        \item $\phi((s_2,t_2)\leq(s_3,t_3)) \circ \phi((s_1,t_1)\leq(s_2,t_2))= \phi((s_1,t_1)\leq(s_3,t_3))$ for $(s_1,t_1)\leq(s_2,t_2)\leq(s_3,t_3)\in \R^2$.
    \end{enumerate}
\end{definition}

Equivalently, a sublevel persistence module is a functor from the poset category $(\R\times\R,\leq)$ into the category of finite-dimensional vector spaces.
A superlevel persistence module is defined similarly, as a functor from the poset category $(\R\times\R,\leq_{\text{sup}})$ into the category of finite-dimensional vector spaces, where $(s_1,t_1)\leq_{\text{sup}}(s_2,t_2)$ if $s_1\leq s_2$ and $t_1\geq t_2$.
This definition of superlevel persistence module corresponds to Definition~\ref{def:pers-module} with the partial order $\leq_{\text{sup}}$ instead of $\leq$.

The homology functor in degree $p$ assigns to a topological space $X$ a vector space $H_p(X)$ such that $\dim H_p(X)$ is equal to the number of $p$-dimensional topological features in $X$.
Topological features in degree $0$ are connected components, features in degree $1$ are loops, and features in degree $2$ are spherical voids.

Given a sublevel bifiltration $(X_{s,t})_{s,t\in \R}$, we can apply the degree $p$ homology functor to obtain the sublevel bipersistence module $H_p(X_{s,t})$ for $s,t\in \R$. 
The map $\phi((s_1,t_1)\leq(s_2,t_2))$ is given by the map $H_p(X_{s_1,t_1})\to H_p(X_{s_2,t_2})$ induced by the inclusion $X_{s_1,t_1}\hookrightarrow X_{s_2,t_2}$. 
We can visualize the bipersistence module $(H_p(X_\bullet),\phi)$ obtained by this construction as a diagram of vector spaces as in equation \ref{eq:bipersmod}.
Here, the arrows represent the maps given by $\phi$.
A superlevel persistence module can be obtained from a superlevel bifiltration in the same way.
Persistent homology in degree $p$ of a bifiltration refers to this bipersistence module.
Persistent homology of a bifiltration of simplicial complexes is defined analogously.\\

\begin{equation}
\begin{tikzcd}[column sep=.75em, row sep=1em]
H_p(X_{s_0,t_J}) \arrow[r]
& \cdots \arrow[r]
& H_p(X_{s_i,t_J}) \arrow[r]
& \cdots \arrow[r]
& H_p(X_{s_I,t_J}) \\
\vdots\arrow[u] & & \vdots\arrow[u] & & \vdots\arrow[u] \\
H_p(X_{s_0,t_j}) \arrow[r] \arrow[u]
& \cdots \arrow[r]
& H_p(X_{s_i,t_j}) \arrow[r] \arrow[u]
& \cdots \arrow[r]
& H_p(X_{s_I,t_j}) \arrow[u] \\
\vdots \arrow[u]& & \vdots\arrow[u] & & \vdots\arrow[u] \\
H_p(X_{s_0,t_0}) \arrow[r] \arrow[u]
& \cdots \arrow[r]
& H_p(X_{s_i,t_0}) \arrow[r] \arrow[u]
& \cdots \arrow[r]
& H_p(X_{s_I,t_0}) \arrow[u]
\end{tikzcd}
\label{eq:bipersmod}
\end{equation}

\subsection{Vectorizations of bipersistence modules}

In this work, we use two common vectorizations of the bipersistence module.
We denote the dimension of a vector space $V$ by $\dim V$.

\begin{definition}[Hilbert function]
    Let $(V_\bullet,\phi)$ be a sub- or superlevel bipersistence module. 
    The \emph{Hilbert function} $h:\R\times\R\to \R$ is defined as $h^{V_\bullet}(s,t):=\dim V_{s,t}$.
    We obtain a \emph{Hilbert matrix} by evaluating the Hilbert function on a grid.
\end{definition}

If $V_\bullet$ is of the form $H_p(X_\bullet)$ for a bifiltration $X_\bullet$, we write $h^{X,p}(s,t)$, or just $h^{p}(s,t)$ if the bifiltration is clear from context.
In this setting, the Hilbert function simply counts the number of topological features in degree $p$ at every parameter pair.

We note that the Hilbert function is equivariant with respect to rescaling of filtration values.
Namely, let $X_\bullet$ be a sub- or superlevel bifiltration, let $a,b>0$ and define the bifiltration $Y_{s,t}=X_{as,bt}$.
Then for any degree $p$, the Hilbert function of $Y$ is given by
$h^{Y_\bullet,p}(s,t)=h^{X_\bullet,p}(as,bt)$.

The Hilbert function captures the topology of a bifiltration at each fixed parameter pair, 
but it does not track features across the bifiltration.
Persistence landscapes assign a score to each topological feature 
based on the size of the parameter range in the bifiltration for which this feature exists.
To avoid infinite persistence scores and ensure that persistence landscapes are well-defined, 
we restrict our analysis to persistence modules which are the constant vector space $0$ for sufficiently small parameter pairs $(s,t)$.

We call a sublevel persistence module $(V_\bullet,\phi)$ bounded from below if there exists $(s',t')\in \R^2$ such that $V_{s,t}=0$ for all $s\leq s'$ and $t\leq t'$.
We analogously call a superlevel persistence module $(V_\bullet,\phi)$ bounded from below if there exists $(s',t')\in \R^2$ such that $V_{s,t}=0$ for all $s\leq s'$ and $t\geq t'$. 

All persistence modules induced by the Euclidean and geodesic sublevel and superlevel filtrations (Definitions \ref{def:euclidean-bifilt} and \ref{def:geodesic-bifilt}) with respect to $f:X\to\R$ are bounded from below if $f$ is bounded, i.e., $\|f\|_\infty:=\sup_{x\in X}|f(x)|< \infty$.
Indeed, we have $E^{\leq f}_{r,c}=G^{\leq f}_{r,c}=\emptyset$ for all $c< -\|f\|_\infty$, and $E^{\geq f}_{r,c}=G^{\geq f}_{r,c}=\emptyset$ for all $c> \|f\|_\infty$.
It immediately follows that for any homology degree $p$, $H_p(E^{\leq f}_{r,c})=H_p(G^{\leq f}_{r,c})=0$ for all $c< -\|f\|_\infty$, and $H_p(E^{\geq f}_{r,c})=H_p(G^{\geq f}_{r,c})=0$ for all $c> \|f\|_\infty$.

If $X$ is a finite set and $f:X\to \R$, then $f$ is bounded.
In our applications, $X$ is the vertex set of a finite triangulation of a surface and $f:X\to \R$ is a curvature function. 
The Euclidean and geodesic bifiltrations in this setting induce persistence modules which are bounded from below.
We can therefore use persistence landscapes to compute well-defined and finite statistics from RBC and dendrite data.

Denote the rank of a linear map $L$ by $\rk L$.

\begin{definition}[2-parameter persistence landscapes \cite{Vipond2021}]
\label{SI:def:PL}
    For a sublevel bipersistence module $(V_\bullet,\phi)$ which is bounded from below, the $k$th persistence landscape is defined as 
    \[\lambda^{V_\bullet}_k(s,t):=\sup\{h\geq0: \rk\phi((s-h,t-h)\leq(s+h,t+h))\geq k\}.\]
    Symmetrically, for a superlevel bipersistence module $(V_\bullet,\phi)$ which is bounded from below, the $k$th persistence landscape is defined as 
    \[\lambda^{V_\bullet}_k(s,t):=\sup\{h\geq0: \rk\phi((s-h,t+h)\leq(s+h,t-h))\geq k\}.\]
\end{definition}

If $V_\bullet$ is of the form $H_p(X_\bullet)$ for a bifiltration $X_\bullet$, we write $\lambda^{X,p}_k(s,t)$, or just $\lambda^{p}_k(s,t)$ if the filtration is clear from context.
We obtain topological statistics from persistence landscapes by evaluating a fixed number of landscape layers on a grid.
Integrating over a fixed rectangle $I$ yields a real number $\int_I \lambda_k(s, t) \textnormal{d}s\textnormal{d}t$ for each landscape layer $k$. 

The Hilbert function is related to persistence landscapes as follows. 
For finitely presented persistence modules \cite{Botnan2023}, the Hilbert function $h^{V_\bullet}(s,t)$ equals the number of non-zero landscape layers at $(s,t)$, i.e. $h^{V_\bullet}(s,t)=\max\{k:\lambda_k(s,t)\ne 0\}$.
(We note that both the Euclidean and geodesic bifiltrations on finite vertex sets $X$ are finitely generated.)
In particular, persistence landscapes contain strictly more information than the Hilbert function for finitely presented persistence modules. 
The choice of which vectorization to use must be made according to the task being studied. For dendrites, we sought a method of counting dendritic spines, which took into account spines of different sizes and curvature ranges (and hence persistences) so the Hilbert function was most suitable. 
For the RBCs, we wished to quantify loops and spikes of different persistences, therefore persistence landscapes were more appropriate.

\subsection{Stability and scaling of persistence landscapes}

Persistence landscapes are stable with respect to the interleaving of filtrations. 
Specifically, if two sublevel bifiltrations $X_\bullet,Y_\bullet$ are $\epsilon$-interleaved, meaning that $X_{r,s}\subseteq Y_{r+\epsilon,s+\epsilon}\subseteq X_{r+2\epsilon,s+2\epsilon}$ for every $r,s\in \R$, then the persistence modules $H_p(X_\bullet), H_p(Y_\bullet)$ are also $\epsilon$-interleaved \cite{Botnan2023},
and their persistence landscapes satisfy (see \cite{Vipond2021}) \[\|\lambda^{X,p}_k-\lambda^{Y,p}_k\|_\infty=\sup_{s,t\in \R}| \lambda^{X,p}_k(s,t)-\lambda^{Y,p}_k(s,t)|\leq \epsilon.\]
An analogous statement holds for superlevel bifiltrations. 
We note that superlevel bifiltrations $X_\bullet,Y_\bullet$ are $\epsilon$-interleaved if 
$X_{r,s}\subseteq Y_{r+\epsilon,s-\epsilon}\subseteq X_{r+2\epsilon,s-2\epsilon}$ for every $r,s\in \R$.

For the Euclidean bifiltrations with respect to the curvature function $f$, the stability of persistence landscapes ensures that if the vertices in a mesh change positions by at most $\epsilon$ and if their curvature values change by at most $\epsilon$, 
then the persistence landscapes also change by at most $\epsilon$.
More precisely, let $S\subseteq \R^3$ be a surface with triangulation~$T$ built on the finite vertex set $V=\{x_1,\dots ,x_n\}\subseteq\R^3$, and $f:V\to \R$.
Assume that we have a slightly perturbed vertex set $V'=\{y_1,\dots,y_n\}\subseteq\R^3$ such that $\|x_i-y_i\|\leq \epsilon/2$, and that we have the slightly perturbed curvature function $g:V'\to \R$ such that $|f(x_i)-g(y_i)|\leq \epsilon$.
Then the Euclidean sublevel bifiltrations $E_\bullet$ on $V$ and $E'_\bullet$ on $V'$ are $\epsilon$-interleaved, and by the stability of persistence landscapes, their landscapes differ by at most $\epsilon$, i.e., $\|\lambda^{E,p}_k-\lambda^{E',p}_k\|_\infty\leq \epsilon$ for every level $k$ and degree $p$.
The same results hold for the Euclidean superlevel bifiltration. 

The situation is more nuanced for the combinatorial geodesic bifiltration.
Once again, changing the curvature function by at most $\epsilon$ changes the landscapes by at most $\epsilon$.
However, perturbing the vertices by at most $\epsilon$ can change the graph distance between points by more than $\epsilon$.
To formulate stability for the combinatorial geodesic bifiltration, let $S\subseteq \R^3$ be a surface with triangulation $T$ built on the finite vertex set $V=\{x_1,\dots ,x_n\}\subseteq\R^3$, and $f:V\to \R$.
Let $T'$ be the triangulation on the set $V'=\{y_1,\dots,y_n\}\subseteq\R^3$ obtained from $T$ via the map $x_i\mapsto y_i$. 
Assume that the graph distances on $T$ and $T'$ differ by at most $\epsilon$, i.e., $|\GraphDist(x_i,x_j)-\GraphDist(y_i,y_j)|\leq \epsilon$ for every $i,j=1,\dots, n$.
This condition is for example satisfied if $\|x_i-y_i\|\leq \epsilon/2n$ for each $i=1,\dots, n$.
Let $g:V'\to\R$ such that $|f(x_i)-g(y_i)|\leq \epsilon$ for $i=1,\dots, n$.
Then the combinatorial geodesic sublevel bifiltrations $G_\bullet$ on $V$ and $G'_\bullet$ on $V'$ are $\epsilon$-interleaved, where we identify $x_i$ with $y_i$ for the inclusion $G_{r,c}\subseteq G'_{r+\epsilon,c+\epsilon}\subseteq G_{r+2\epsilon,c+2\epsilon}$.
Overall, it follows that $\|\lambda^{G,p}_k-\lambda^{G',p}_k\|_\infty\leq \epsilon$ for every level $k$ and degree $p$.
This stability result holds analogously for the combinatorial geodesic superlevel bifiltration.\\

Unlike the Hilbert matrix, persistence landscapes are not equivariant with respect to rescaling of filtration parameters.
Definition \ref{SI:def:PL} defines the value of a persistence landscape at parameter pair $(s, t)$ as the largest amount either parameter can be changed before the rank of the corresponding map $\phi$ decreases.
To avoid this value being dominated by either parameter, it is often appropriate to scale the parameters $s,t$ so that they span a similar range of values in the bifiltration. 
Scaling of curvature values for RBC and dendrite data is discussed in \secref{SI:sec:rbc_results} and \secref{SI:sec:ds_results}.

\clearpage

\section{Supplementary results: red blood cells}
\label{SI:sec:rbc_results}
In this section, we provide additional details on the results presented in Figure \ref{fig:rbc_classifier} of the main text.
Throughout this work, we use a principal radius value of $8$ to approximate curvature on RBCs (see \secref{SI:sec:curvature} for a discussion of curvature approximation). 
The principal radius should be large enough that the approximated curvature is stable to small defects in the mesh data, but small enough to accurately represent curvature changes between nearby structural features.
The smallest features among RBCs on the SDE pathway are the spikes on the Echinocyte III, on which curvature rapidly changes from positive to negative. 
Visual inspection suggests that these spikes are approximately 16 vertices wide, hence a principal radius of 8 will accurately represent the most curved regions of these spikes.

\subsection{Curvature and radius ranges}

Before computing persistence landscapes and their integrals, we choose the ranges of geodesic radius and curvature values used to construct the bifiltration.
For small values of $r$ and large values of $c$, the space $G_{r, c}$ is a collection of disconnected vertices corresponding to vertices in the mesh data whose curvature is greater than or equal to $c$.
For large values of $r$ and small values of $c$, $G_{r, c}$ is a collection of vertices, edges, and triangles equivalent to the full mesh.
The ranges $[c_{\min} , c_{\max}]$ and $[r_{\min} , r_{\max}]$ must therefore be large enough to represent these two extremes as spaces in the bifiltration, and fine enough to capture topological changes in $G_{r, c}$ for intermediate parameter values. 
For curvature, $c_{\min}$ and $c_{\max}$ are the smallest and largest curvature values observed across all RBC meshes in the dataset.
For geodesic radius, $r_{\min}=0$ and ${r_{\max{}}}$ is the largest `diameter', defined as the largest distance between two points, observed in the dataset.
Table \ref{SI:tab:curvature_scaling} shows these ranges for each RBC type.

We must also choose a scaling to apply to curvature values in each mesh before computing persistence landscapes.

The intuitive definition given in the main text constructs persistence landscapes from `persistence scores' of each topological feature present in the bifiltration.
The persistence score at $(r, c)$ is equal to the minimum value by which either $r$ or $c$ can change before a feature in $G_{r, c}$ is no longer present in the bifiltration.
Since curvature values are much smaller than geodesic radius values, curvature values should be scaled so that they span a range similar to that of the geodesic radii, so that the persistence score is not dominated by the geodesic radius parameter.
To determine the scaling we apply to all RBCs, we consider the observed curvature range and the observed diameters of each cell type, shown in Table \ref{SI:tab:curvature_scaling}.
The Echinocytes III have the largest range of curvature values, since their surfaces contain small concavities and convexities.
Scaling up each curvature type by a factor of \textbf{300} makes the Echinocyte III curvature range approximately equal to its geodesic radius range (which is the largest observed diameter) for all types other than Gaussian product curvature, which requires a factor of \textbf{3000}.

\begin{table}[b]
\centering
\small
\begin{tabular}{lrrcccc}
\toprule
Cell type & $n$ & \makecell{Maximum \\ diameter} & \makecell{$\kappa_1$ \\ min $\to$ max \\ range \\ \textbf{factor}} & \makecell{$\kappa_2$ \\ min
$\to$ max \\ range \\ \textbf{factor}} & \makecell{$(\kappa_1 + \kappa_2)/2$ \\ min $\to$ max \\ range \\ \textbf{factor}} & \makecell{$\kappa_1 \cdot \kappa_2$ \\ min $\to$ max \\ range \\ \textbf{factor}} \\
\midrule
Spherocyte & 93 & 104.6 & \makecell{$0.023 \to 0.057$ \\ 0.034 \\ \textbf{3088}} & \makecell{$0.011 \to 0.043$ \\
0.032 \\ \textbf{3303}} & \makecell{$0.018 \to 0.047$ \\ 0.029 \\ \textbf{3593}} & \makecell{$0.0003 \to 0.0021$ \\
0.0019 \\ \textbf{56458}} \\
\addlinespace
Stomatocyte II & 11 & 84.6 & \makecell{$-0.061 \to 0.189$ \\ 0.250 \\ \textbf{338}} & \makecell{$-0.117 \to
0.042$ \\ 0.158 \\ \textbf{534}} & \makecell{$-0.076 \to 0.098$ \\ 0.174 \\ \textbf{485}} & \makecell{$-0.0023 \to
0.0051$ \\ 0.0073 \\ \textbf{11542}} \\
\addlinespace
Stomatocyte I & 30 & 104.4 & \makecell{$-0.055 \to 0.204$ \\ 0.259 \\ \textbf{404}} & \makecell{$-0.110 \to
0.038$ \\ 0.148 \\ \textbf{706}} & \makecell{$-0.079 \to 0.104$ \\ 0.183 \\ \textbf{570}} & \makecell{$-0.0032 \to
0.0054$ \\ 0.0085 \\ \textbf{12268}} \\
\addlinespace
Discocyte & 176 & 100.1 & \makecell{$-0.044 \to 0.150$ \\ 0.194 \\ \textbf{516}} & \makecell{$-0.089 \to 0.038$ \\
0.128 \\ \textbf{785}} & \makecell{$-0.058 \to 0.084$ \\ 0.141 \\ \textbf{709}} & \makecell{$-0.0021 \to 0.0038$ \\
0.0059 \\ \textbf{17070}} \\
\addlinespace
Echinocyte I & 46 & 108.4 & \makecell{$-0.029 \to 0.178$ \\ 0.207 \\ \textbf{524}} & \makecell{$-0.104 \to 0.079$ \\
0.183 \\ \textbf{592}} & \makecell{$-0.055 \to 0.115$ \\ 0.170 \\ \textbf{638}} & \makecell{$-0.0050 \to 0.0107$ \\
0.0157 \\ \textbf{6900}} \\
\addlinespace
Echinocyte II & 77 & 99.8 & \makecell{$-0.035 \to 0.241$ \\ 0.276 \\ \textbf{362}} & \makecell{$-0.114 \to 0.094$ \\
0.208 \\ \textbf{481}} & \makecell{$-0.062 \to 0.142$ \\ 0.204 \\ \textbf{489}} & \makecell{$-0.0070 \to 0.0164$ \\
0.0234 \\ \textbf{4260}} \\
\addlinespace
Echinocyte III & 168 & 106.9 & \makecell{$-0.172 \to 0.233$ \\ 0.406 \\ \textbf{264}} & \makecell{$-0.229 \to 0.096$
\\ 0.325 \\ \textbf{329}} & \makecell{$-0.193 \to 0.150$ \\ 0.343 \\ \textbf{311}} & \makecell{$-0.0095 \to 0.0373$ \\
0.0467 \\ \textbf{2286}} \\
\midrule
\textbf{All SDE} & 601 & 108.4 & \makecell{$-0.172 \to 0.241$ \\ 0.413 \\ \textbf{262}} & \makecell{$-0.229 \to 0.096$ \\
0.325 \\ \textbf{333}} & \makecell{$-0.193 \to 0.150$ \\ 0.343 \\ \textbf{316}} & \makecell{$-0.0095 \to 0.0373$ \\
0.0467 \\ \textbf{2319}} \\
\bottomrule
\end{tabular}
\caption{Curvature ranges and maximum diameter per SDE cell type. \textbf{Factor} = max diameter / curvature range.
A scaling of $300$ is applied to all curvature types in our analysis apart from Gaussian product curvature, which requires a scaling of $3000$.}
\label{SI:tab:curvature_scaling}
\end{table}
\subsection{Persistence landscape computations for each SDE type}

\begin{figure}
    \centering
    \includegraphics[width=\linewidth]{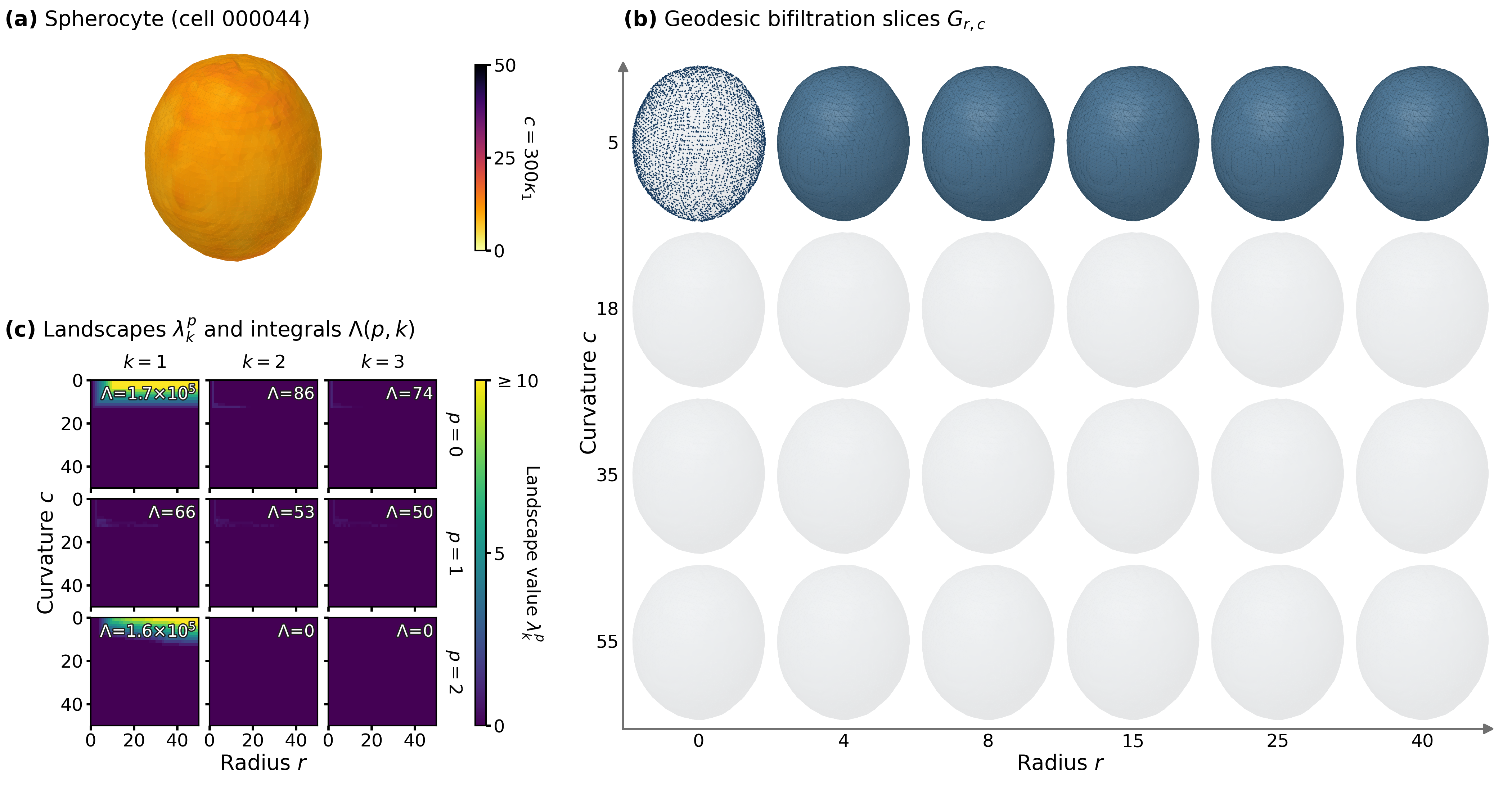}

    \caption{Persistence landscapes for the spherocyte. Since all vertices have approximately equal curvature, all vertices appear in $G_{r, c}$ at a similar value of $c$, and all edges and triangles appear for small $r$. As such, the spherocyte has no persistent features (other than those in $\lambda^0_1$ and $\lambda^2_1$, which are present in all RBCs).}
    \label{SI:fig:landscapes_spherocyte}
    
    \vspace{2em}
    \includegraphics[width=\linewidth]{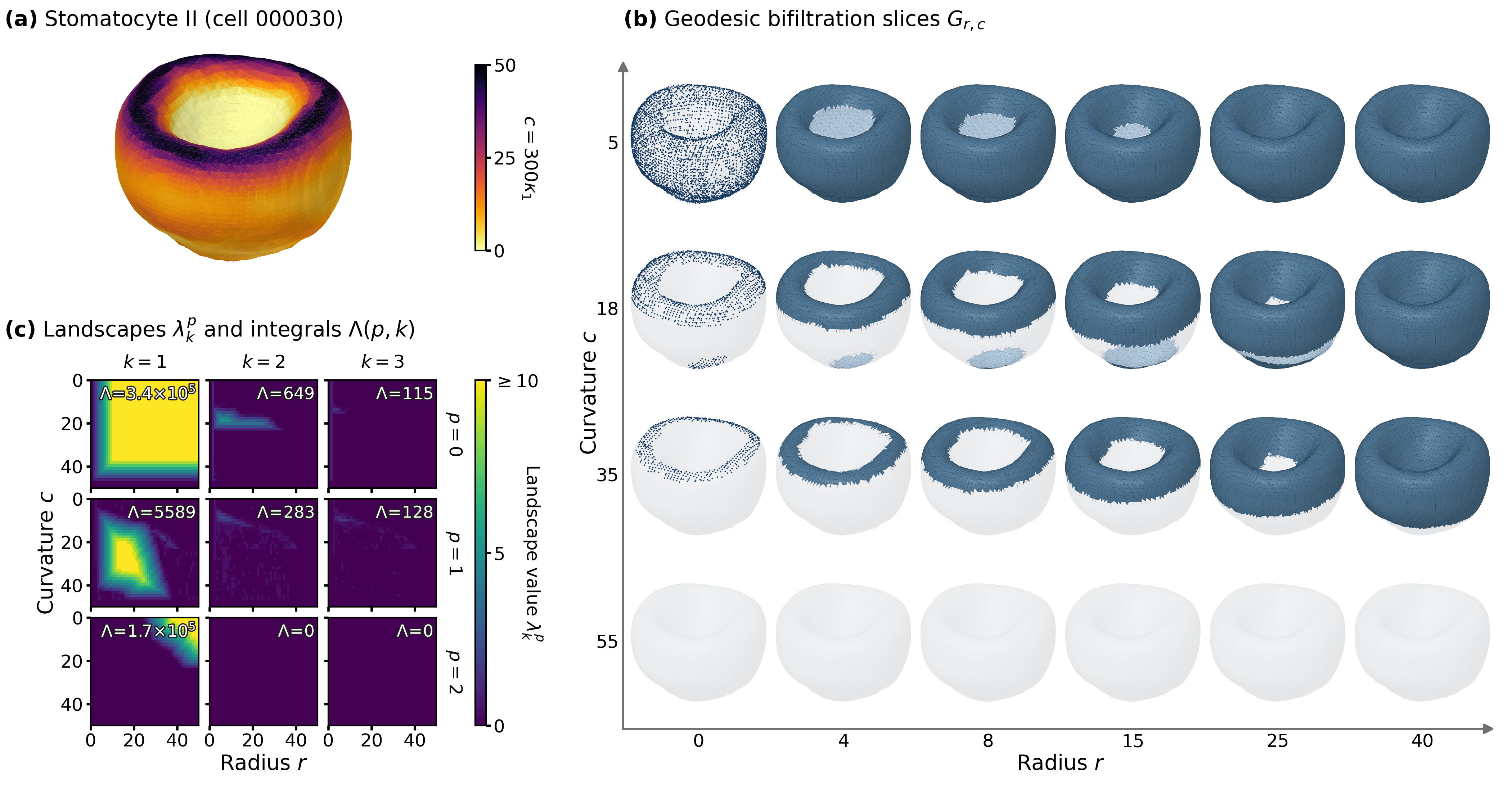}

    \caption{Persistence landscapes for the stomatocyte II. There is a single persistent loop which appears in $G_{r, c}$ for a large range of parameter values $r$ and $c$.
    The persistence of this loop is measured in the landscape $\lambda^1_1$.
    There is also an additional connected component which appears in $G_{r, c}$ for a small range of values $(r, c)$. 
    The persistence of this component is small, and it is measured in the landscape $\lambda^0_2$.
    }
    \label{SI:fig:landscapes_stomatocyte_II}
\end{figure}

\begin{figure}
    \centering
    \includegraphics[width=\linewidth]{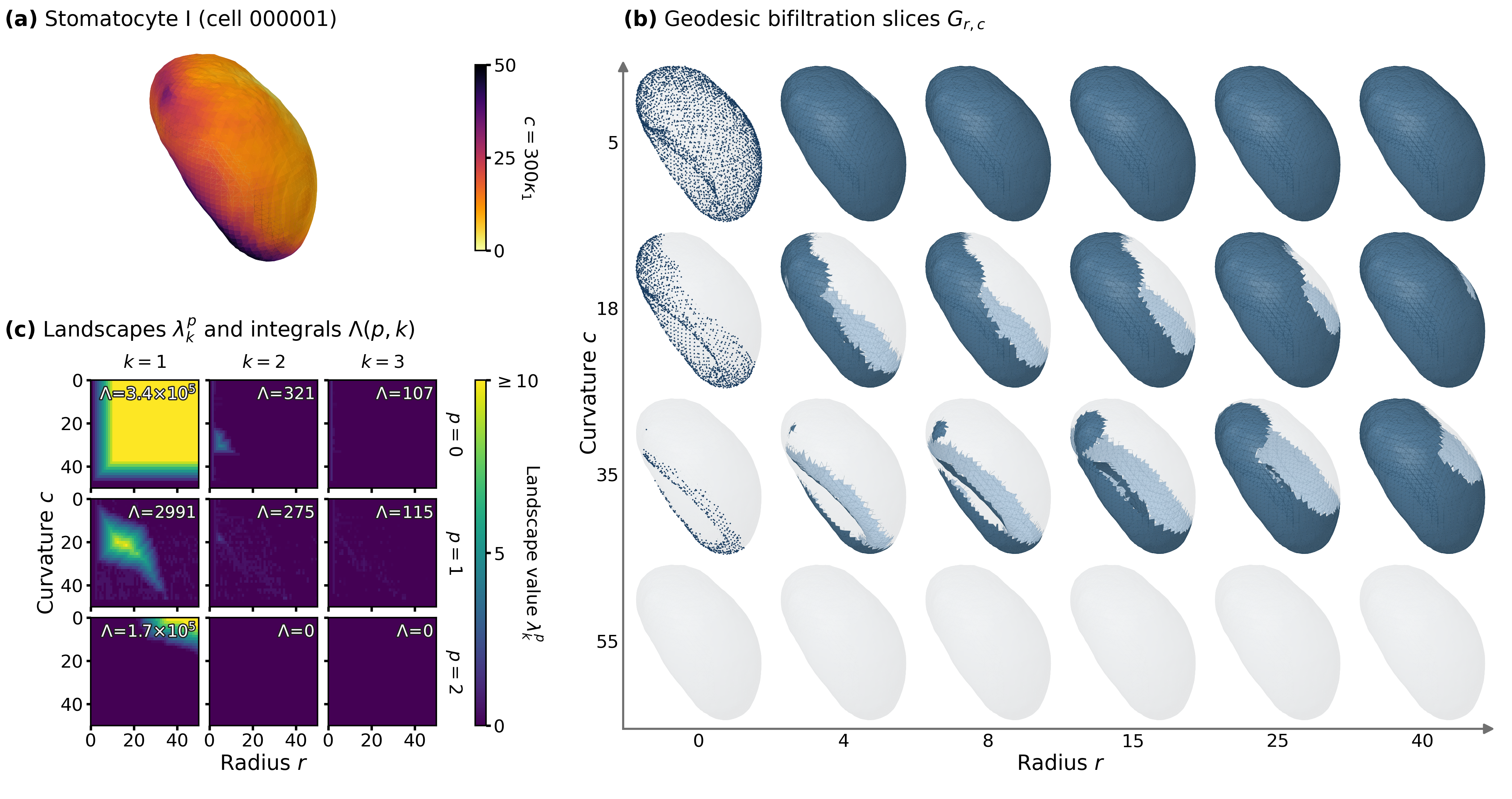}

    \caption{Persistence landscapes for the stomatocyte I. There is a single persistent loop which appears in $G_{r, c}$ for a large range of parameter values $r$ and $c$.
    The persistence of this loop is measured by the landscape $\lambda^1_1$.
    Although the landscape $\lambda^0_2$ has a smaller integral than for the stomatocyte II, this difference is not significant across the dataset, and more data would be needed to distinguish the stomatocytes I and II, which is why we merged them in our analysis in the main text. 
    }    \label{SI:fig:landscapes_stomatocyte_I}
    
    \vspace{2em}
    \includegraphics[width=\linewidth]{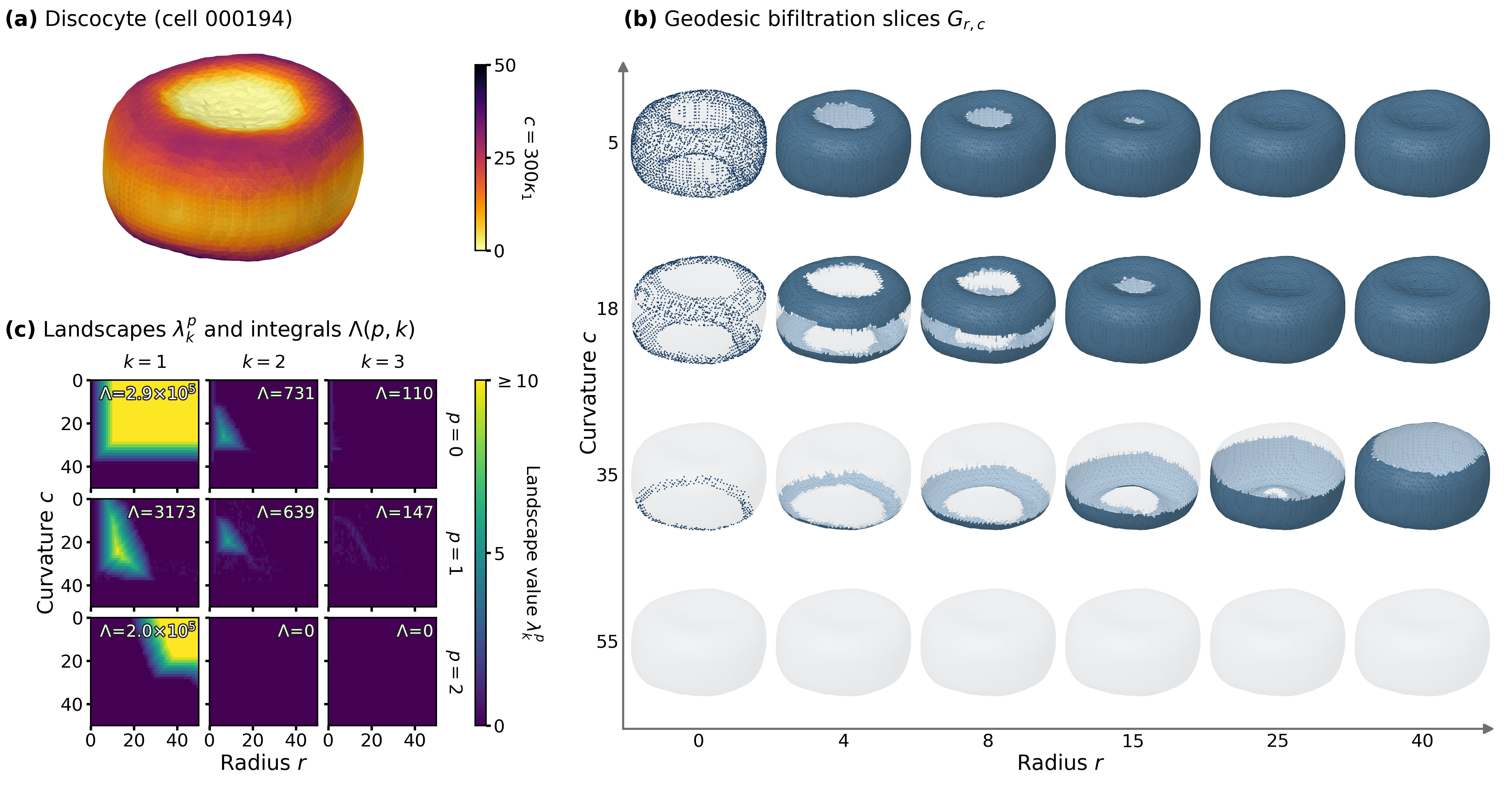}

    \caption{Persistence landscapes for the discocyte. There are two persistent loops which appear in $G_{r, c}$ for different parameter values $r$ and $c$.
    The persistence of these loops is measured by the landscapes $\lambda^1_1$ and $\lambda^1_2$.
    The second loop also appears as an extra connected component in $G_{r, c}$, whose persistence is measured by $\lambda^0_2$. }    \label{SI:fig:landscapes_discocyte}
\end{figure}

\begin{figure}
    \centering
    \includegraphics[width=\linewidth]{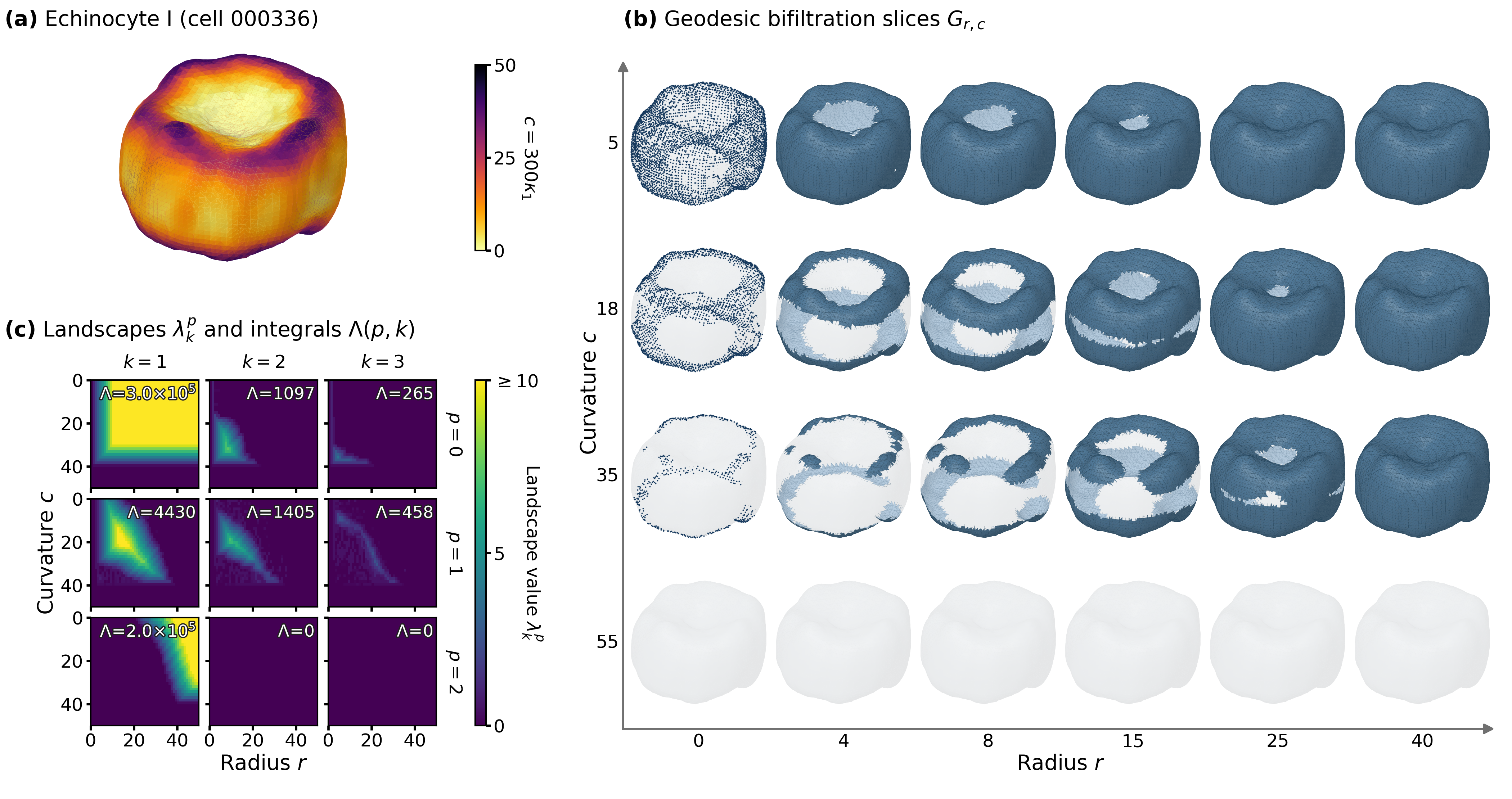}

    \caption{Persistence landscapes for the echinocyte I. There are two persistent loops in the bifiltration, just as there are for the discocyte.
    The parameter values for which these loops are present are measured by the landscapes $\lambda^1_1$ and $\lambda^1_2$.
    The echinocyte I is distinguished from the discocyte by the degree $p=0$ landscapes, which have positive integral for several values of $k\geq 2$, and which represent small spikes on the RBC surface which give connected components in $G_{r, c}$.}    \label{SI:fig:landscapes_echinocyte_I}

    \vspace{.5em}
    \includegraphics[width=\linewidth]{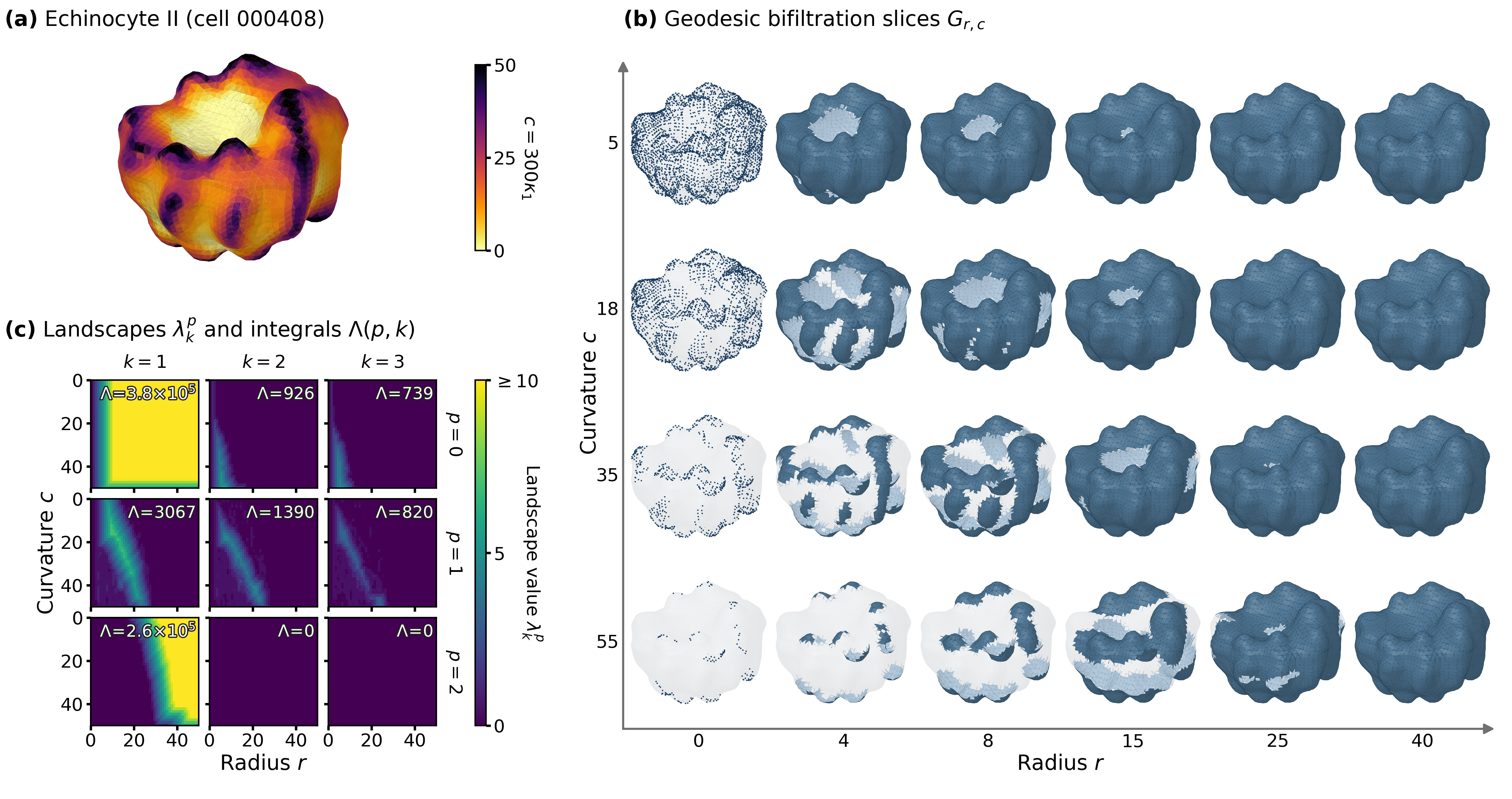}

    \caption{Persistence landscapes for the echinocyte II. 
    The spikes on the surface of this RBC appear as connected components in $G_{r, c}$ for a range of parameter values $r$ and $c$, which are measured in the landscapes $\lambda^0_k$ for $k\geq 2$.
    The echinocyte II still mildly resembles a biconcave disc, and the landscape $\lambda^1_1$ measures the persistence of the horizontal (but spiky) loop going around the equator of the RBC.
    Additionally, several loops form between the spikes for small ranges of parameter values.
    These loops have small persistence, and are measured in the landscapes $\lambda^1_k$ for $k\geq 2$. 
    }    \label{SI:fig:landscapes_echinocyte_II}
\end{figure}

\begin{figure}
    \centering
    \includegraphics[width=\linewidth]{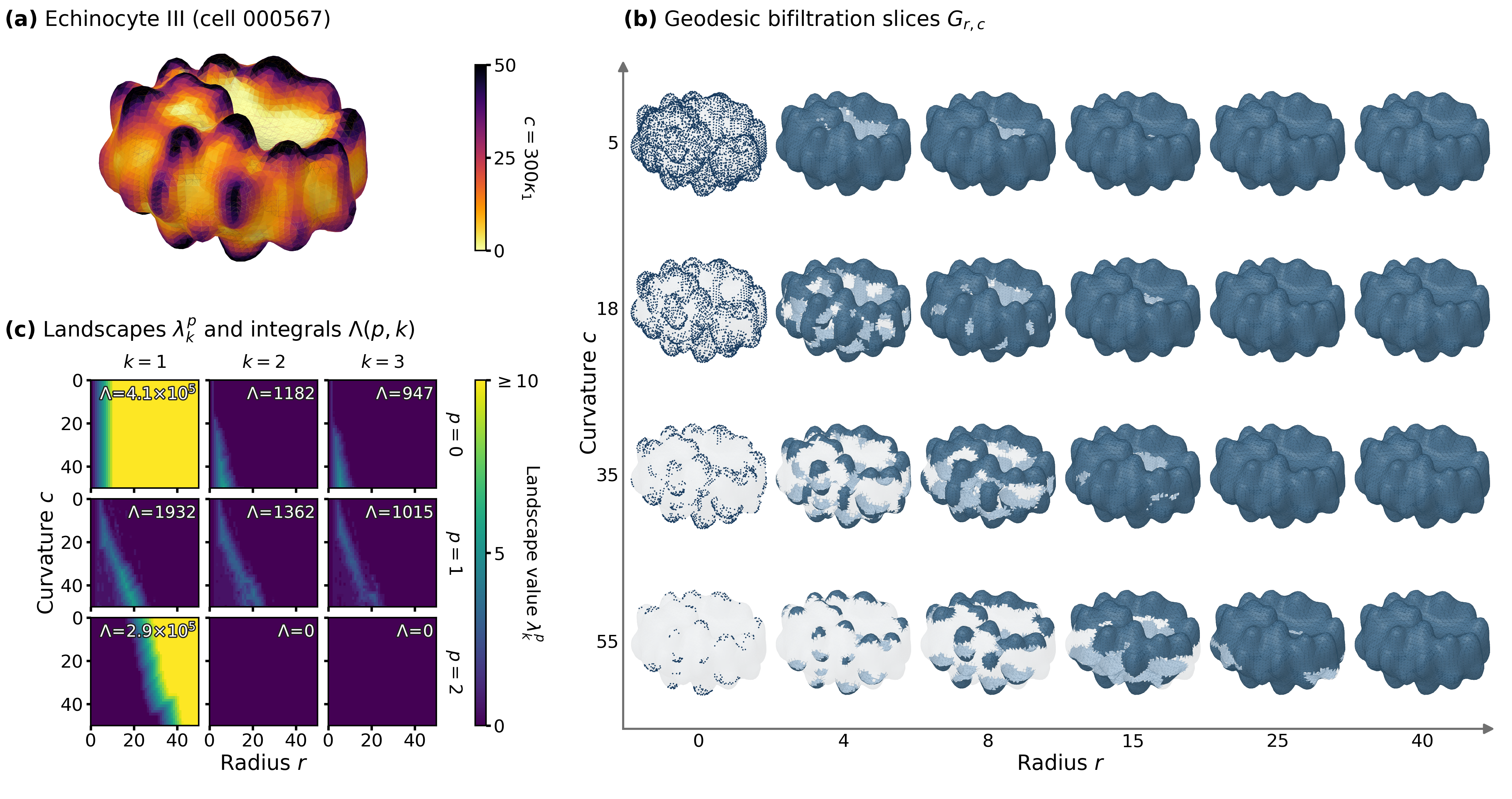}

    \caption{Persistence landscapes for the echinocyte III. 
    The many spikes on the surface of this RBC appear as connected components in $G_{r, c}$ for a range of parameter values $r$ and $c$, which are measured in the landscapes $\lambda^0_k$ for $k\geq 2$.
    The echinocyte III has such a spiked surface that it no longer has the two indentations of the discocyte. 
    However, many small loops form between the spikes for small ranges of parameter values.
    These loops have small persistences, which are measured in the landscapes $\lambda^1_k$ for $k\geq 1$. 
    }     \label{SI:fig:landscapes_echinocyte_III}
\end{figure}

Figure \ref{fig:pipeline} of the main text shows a computation of persistence landscapes for the discocyte RBC. Here, we present persistence landscapes for all RBC types on the SDE pathway to illustrate how they differ for different morphologies. 
Figures \ref{SI:fig:landscapes_spherocyte}--\ref{SI:fig:landscapes_echinocyte_III} show (a): an image of the RBC, (b): the geodesic bifiltration, and (c): the persistence landscapes.
For $r=0$, $G_{r, c}$ is simply the vertices in the mesh with curvature greater than or equal to $c$.
As $r$ is increased, points within a geodesic radius $r$ of these vertices are included in $G_{r, c}$, as well as any connecting edges and triangles.
All cell types have a single persistent feature in dimensions 0 and 2, representing the single connected component and single void present in each RBC.
The landscapes $\lambda^0_k$ for $k\geq2$ and $\lambda^1_k$ for $k\geq1$ distinguish the morphology of different RBCs.
Note that, while we separate the stomatocytes II and I in these figures, we merge these classes when doing our analysis, since these classes have only $11$ and $30$ examples respectively.
\clearpage

\clearpage

\clearpage

\clearpage

\subsection{Comparison of different curvature types}
As discussed in \secref{SI:sec:curvature}, all curvature types distinguish echinocyte spikes as different connected components in the geodesic bifiltration. 
However, only the maximum $\kappa_1$ and mean $(\kappa_1 + \kappa_2)/2$ curvatures represent the ridges surrounding the indentation(s) on the stomatocytes/discocytes as loops in the geodesic bifiltration.
Here, we compare the classification accuracy of the maximum and mean curvature on the RBC dataset.
We also test the classification accuracy of the Euclidean bifiltration defined in \secref{SI:sec:bifiltrations} against the geodesic bifiltration.
As discussed in \secref{SI:sec:bifiltrations}, this more conventional bifiltration construction uses the Euclidean distance rather than geodesic distance. 
In the Euclidean bifiltration, the persistence of loops and components is quantified by their distance apart in space, rather than on the surface $S$.

\begin{figure}[t]
    \centering
    \includegraphics{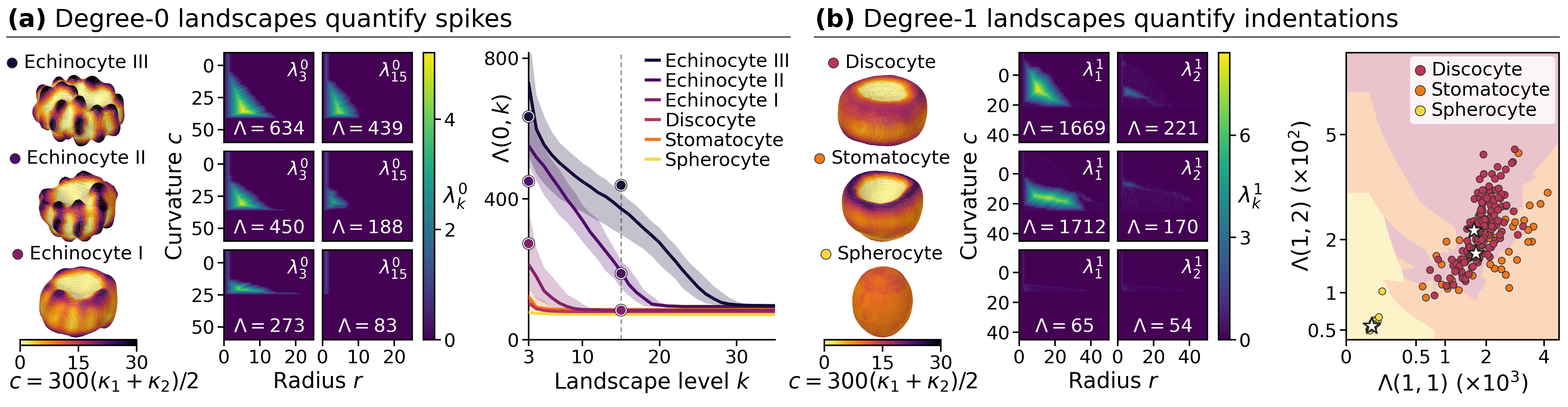}
    \caption{
The geodesic bifiltration captures spikes and indentations on the surface of different RBCs. The methodology for this figure is the same as for Figure \ref{fig:rbc_classifier} of the main text, but with mean curvature used in place of maximum curvature.   
}
    \label{SI:fig:mean_curvature_rbc_classifier}
\end{figure}

First, we repeat the analysis shown in Figure \ref{fig:rbc_classifier} of the main text, with mean curvature used in place of maximum curvature (again using the geodesic bifiltration).
Figure \ref{SI:fig:mean_curvature_rbc_classifier} shows how mean curvature distinguishes RBCs on the SDE spectrum.
Mean curvature provides broadly the same analysis as maximum curvature, except that the two ridges on the discocyte are slightly less easily distinguished, which leads to a poorer distinction between discocytes and stomatocytes in Figure \ref{SI:fig:mean_curvature_rbc_classifier}(b).

\clearpage
Next, we give an empirical analysis of which curvature and distance types provide the best classification of the RBC dataset.
Specifically, we split the RBC dataset into training/test data using a 70:30 split, and train a simple nearest-neighbors model to learn the relationship between the four landscape integrals $\Lambda(0, 3), \Lambda(0, 15), \Lambda(1, 1)$ and $\Lambda(1, 2)$ and the SDE type.
Since connected components and loops appear in different parameter ranges in the geodesic bifiltration, we must scale these features before using a nearest-neighbors model. 
To do so, we simply take the logarithm of each feature, and then standardize it, by subtracting the mean and then dividing by the standard deviation of that feature in the training dataset. 
We remove 4 RBCs in which we observed meshing artifacts, leaving a total of 597 RBCs for this analysis.
The nearest-neighbors model assigns each test cell the most common SDE type among the training cells whose scaled integrals are closest to its own, with the number of neighbors considered chosen by testing several options on subsets of the training data alone.

Table \ref{SI:tab:superlevel_comparison} shows that maximum $\kappa_1$ curvature using geodesic distance provides the best classification, but that mean curvature and Euclidean distance both provide a similar accuracy.
Since there are only $597$ usable RBCs on the SDE spectrum in the training dataset published in \cite{Simionato2021}, we would only suggest using more 
complex machine learning models, which may achieve higher accuracy, if more training data were available.

\begin{table}[ht]
\centering
\small
\setlength{\tabcolsep}{6pt}
{\normalsize\textbf{Accuracy of the nearest-neighbors model using 4 topological statistics}}\par\vspace{4pt}
\begin{tabular}{l cc}
\toprule
Distance
 & \makecell{Maximum curvature \\ $\kappa_1$}
 & \makecell{Mean curvature \\ $(\kappa_1 + \kappa_2)/2$} \\
\midrule
  Geodesic
   & \makecell{$\mathbf{0.922}$ \\ $\boldsymbol{\pm} \mathbf{0.016}$}
   & \makecell{$0.905$ \\ $\pm 0.018$} \\
\addlinespace
  Euclidean
   & \makecell{$\mathbf{0.917}$ \\ $\boldsymbol{\pm} \mathbf{0.016}$}
   & \makecell{$0.913$ \\ $\pm 0.018$} \\
\bottomrule
\end{tabular}
\caption{Accuracy of a nearest-neighbors model which uses landscape integrals arising from the curvature and distance based bifiltration to classify RBCs on the SDE spectrum. 
The columns give the curvature used for the filtration, the rows give the distance used. 
 Each cell gives the mean accuracy $\pm$ standard deviation on the held-back test data over 200 random 70:30 training/test splits. In each split, the number of neighbors considered was chosen by testing several options on the training data alone. 
 The best accuracy in each row is shown in bold.}
\label{SI:tab:superlevel_comparison}
\end{table}
\clearpage

\section{Supplementary results: dendritic spines}
\label{SI:sec:ds_results}
In this section, we provide additional details on the results presented in Figure \ref{fig:dendritecount} of the main text.
Our method seeks to count spines on dendrite segments using approximations of curvature and geodesic distance computed on their mesh. 
We analyze those dendrite segment meshes presented in \cite{harris_2015} where all four human annotations from~\cite{Bartol2015} report at least one spine, giving us 28 meshes in total.

We approximate curvature on dendritic spine segments using a principal radius of 14 (see \secref{SI:sec:curvature} for a discussion of curvature computation).
The principal radius parameter should be small enough to accurately represent regions of high curvature on the spine segment (which are the spine heads), but be large enough to be stable to small mesh defects on the dendrite shaft.
We chose the principal radius parameter to reflect this.

The expected spine length for male adult rats is $0.69\pm0.29$\microm\ (mean $\pm$ standard deviation (SD)) \cite[page 2290]{rat-spine-length-and-head-size}.
For principal radius $14$, we get an average graph distance diameter of $1.358$\microm\ for the neighborhood considered by the curvature approximation.
Dividing the diameter by $2$ yields an estimate for the average neighborhood radius $1.358/2=0.679$\microm, which is close to the expected spine length $0.69$\microm.
We note that for a point at the tip of a spine head, the graph distance to the dendrite shaft is usually larger than the true length of the spine.
This is because the geodesic distance between points on a curved surface like a spine is larger than the Euclidean distance, and because the graph distance we use in computations is larger still when compared to the true geodesic distance. 
A principal radius of $14$ therefore corresponds to neighborhoods on the dendrite mesh which are smaller than a spine, but larger than bumps and ridges on the dendrite shaft.

\subsection{Region of interest}\label{SI:sec:roi-definition}

\begin{figure}
    \centering
    \includegraphics{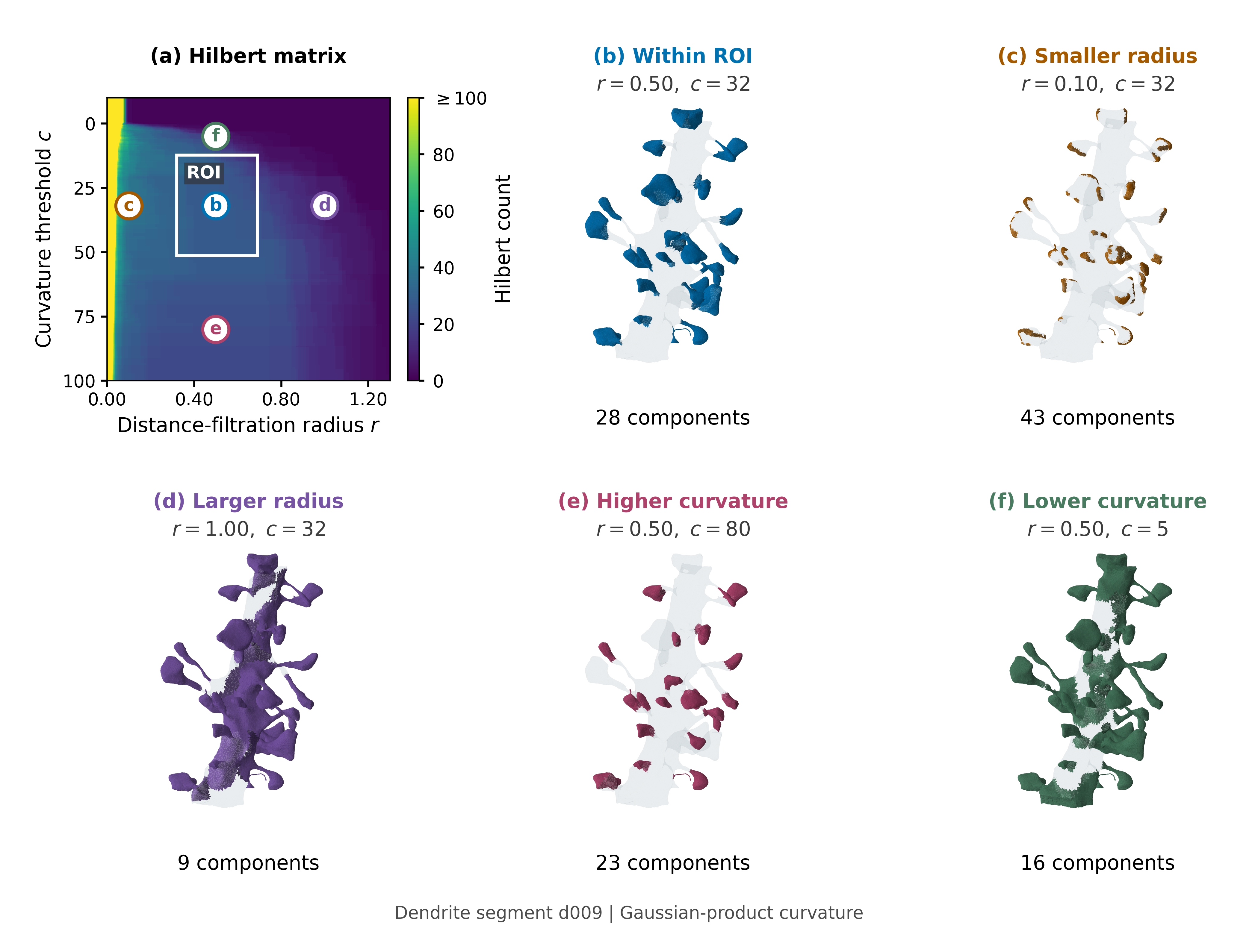}
    \caption{We define a region of interest (ROI) in radius-curvature parameter space within which we expect different connected components in the bifiltration to correspond to different dendritic spines. 
    \textbf{(a)} A Hilbert matrix in degree 0 of the dendrite segment d009.
    \textbf{(b)} The geodesic bifiltration $G_{r,c}$ for radius-curvature pair $(r,c)$ inside the region of interest, for which there is a one-to-one correspondence between connected components and spines.
    \textbf{(c)} If the radius is too small, $G_{r, c}$ contains multiple distinct connected components on the same spine head.
    \textbf{(d)} If the radius is too large, then some distinct spines are connected in $G_{r, c}$.
    \textbf{(e)} If the curvature threshold is too high, then some spines do not contain points of this curvature and thus do not give rise to a connected component in $G_{r, c}$.
    \textbf{(f)} If the curvature threshold is too low, then points on the dendrite shaft get included in $G_{r, c}$ which leads to distinct spines being connected.
    }
    \label{SI:fig:region-of-interest}
\end{figure}

We wish to count dendritic spines by studying the number of connected components in the geodesic bifiltration.
For some values of the parameters $(r, c)$, separate connected components in $G_{r, c}$ correspond to different spine heads in the dendrite. 
However, this is not the case for all radius values $r$ and curvature thresholds $c$, 
see Figure \ref{SI:fig:region-of-interest}.
Indeed, there is no one-to-one correspondence for any single parameter pair $(r, c)$, since spine heads have different lengths and curvature ranges, and they therefore merge at different rates in the geodesic bifiltration.
We therefore define a \textit{region of interest}, henceforth abbreviated as ROI, as the ranges $[c_{\min},c_{\max{}}]$ and $[r_{\min},r_{\max{}}]$ of curvature and geodesic radius values which we expect may distinguish different spine heads in the geodesic bifiltration.
The ROI is used to compute the Hilbert-count survival curve, which provides a probabilistic estimate of the number of spines on the dendrite.
We note that it is better to overestimate this range than underestimate it, since a large range decreases the impact of small perturbations of curvature values and distances on the resulting Hilbert-count survival curve.\\

\textbf{Choosing the geodesic radius range}\\

A radius value $r$ within the ROI should satisfy the following two properties.
Any two points on the same spine head should be a graph distance of less than $2r$ apart, 
and any two points on distinct spine heads should be a graph distance of more than $2r$ apart.
Note that two points in the geodesic bifiltration $G_{r,c}$ are connected if their graph distance is less than or equal to $2r$.
The first condition therefore ensures that every spine head contributes at most one connected component to $G_{r, c}$, while the second condition prevents connected components corresponding to two distinct spine heads from merging in $G_{r, c}$.

To choose the range of geodesic radii which satisfy these two properties, we consider measurements of spine morphology from the literature.
For male adult rats, \cite[page 2290]{rat-spine-length-and-head-size} gives an expected spine head diameter of $0.35\pm0.14$\microm\ (mean $\pm$ standard deviation (SD)).
Using $\text{mean}+2\cdot \text{SD}$, we obtain $0.315=\frac{1}{2}(0.35+2\cdot 0.14)$ as an estimate for the radius of a large spine head.
Rounding up, we choose $r_{\min} = 0.32$\microm\ as the minimum geodesic radius threshold for the ROI.
The threshold $0.32$ means that for any radius $r\geq 0.32$, there is at most one connected component per spine head in $G_{r, c}$.
Figure \ref{SI:fig:region-of-interest}(c) shows an example of what happens when $r$ is chosen to be smaller than this value.
The expected spine length of male adult rats is $0.69\pm0.29$\microm\ \cite[page 2290]{rat-spine-length-and-head-size}. 
We thus set $r_{\max{}}=0.69$\microm\ as the upper limit for the radius range of the ROI to prevent points on distinct spine heads from being connected as in Figure~\ref{SI:fig:region-of-interest}(d). 
The threshold $0.69$ aims to ensure that, for $r\leq 0.69$, every spine head containing a point of curvature above $c$ contributes at least one connected component to $G_{r,c}$.
We once again note that the graph distance from a point on a spine head to the dendrite shaft is larger than the spine length, meaning that even separate spines of below the average length of $0.69$ tend to be disconnected at $r=0.69$.\\
\clearpage

\textbf{Choosing the curvature range}\\

\begin{figure}[h]
    \centering
    \includegraphics{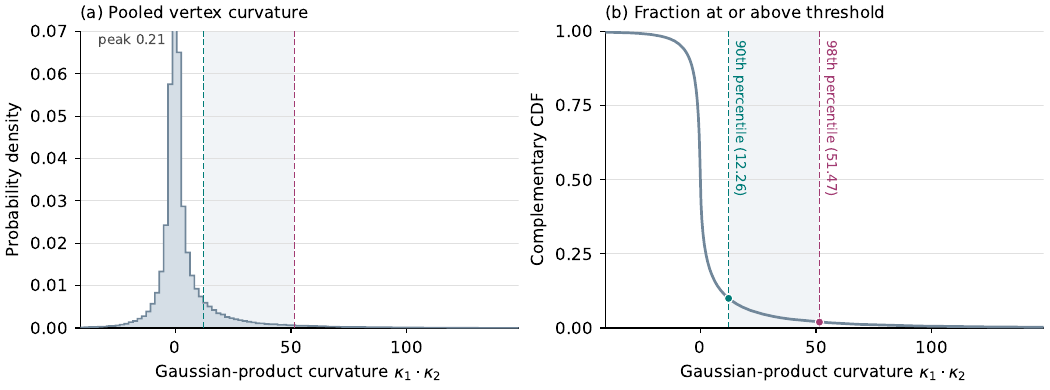}
    \caption{
    Curvature percentiles are used to determine the curvature threshold range in the ROI. 
    The curve shows the proportion of mesh vertices with Gaussian-product curvature at or above each threshold, pooled across the 28 dendrite segment meshes (324,741 vertices overall).
    Dashed lines mark the 90th and 98th percentiles, corresponding to curvature thresholds 12.26 and 51.47, respectively.
    }
    \label{SI:fig:curvature-percentiles}
\end{figure}

A curvature value $c$ within the ROI should satisfy the following two properties. 
Every spine head should contain at least one point of curvature greater than or equal to $c$, and all points of curvature greater than or equal to $c$ should be located on spine heads.
We determine a range of suitable curvature thresholds~$c$ using percentiles of the curvature values in our dataset of 28 dendrite segment meshes.
We assume that the majority of vertices in each mesh are on the dendrite shaft or on spine necks, and hence have Gaussian product curvature close to zero.
Vertices with high curvature are on spine heads and are few in number.
We expect these properties to give rise to two regions in the cumulative distribution of curvature values---one corresponding to points on spine heads, and one corresponding to points not on spine heads.
Indeed, we observe the complementary cumulative distribution function in Figure~\ref{SI:fig:curvature-percentiles} flattening significantly at around the $90^{\text{th}}$ percentile.
We therefore choose the $90^{\text{th}}$ curvature percentile, which corresponds to a curvature value of $12.26$ as the lower bound $c_{\min}$ of the ROI.
We note that changing the lower bound $c_{\min}=12.26$ only leads to very small changes in the resulting Hilbert-count survival curves, as discussed in \secref{SI:sec:roi-sensitivity}.

We choose the upper bound $c_{\max{}}$ of the ROI to satisfy the property that each spine head has at least one point of curvature equal to or larger than that threshold.
A principled way of choosing this upper bound would be to look at the segmentation of a subset of spines, determine the maximal curvature value on each spine, and then choose a low percentile of the maximal spine curvature values as $c_{\max{}}$.
For example, choosing the $5^{\text{th}}$ percentile would provide an upper bound where $95\%$ of spines contain at least one point with a curvature value above this threshold. 
However, such a segmentation would already provide an estimate of spine count, which is what we are trying to approximate using multiparameter persistence.
Hence, to avoid circularity, we do not use the spine segmentation from \cite{Bartol2015}.
Instead, we choose the $98^{\text{th}}$ curvature percentile among the dataset of 28 dendrite segments, yielding an absolute curvature value of $c_{\max{}}=51.47$.
This choice is heuristic and based on visual inspection of curvature values on spine heads.
However, we note again that changing the upper bound on curvature thresholds in the ROI only leads to small changes in the Hilbert-count survival curve---see \secref{SI:sec:roi-sensitivity}. 

We conclude this subsection by noting that the choice of ROI is dataset specific. 
The expected spine measurements from \cite{rat-spine-length-and-head-size}, used to derive radius bounds in the ROI, are specific to neurons of male adult rats.
Different datasets with different spine densities,
or different densities of points on different regions of meshes, can drastically change which range of curvature percentiles correspond to points on spine heads.
We therefore suggest repeating this analysis when our method is applied to other datasets.

\subsection{Hilbert matrix computations for two dendrite segments}
\begin{figure}
    \centering
    \includegraphics[width=\linewidth]{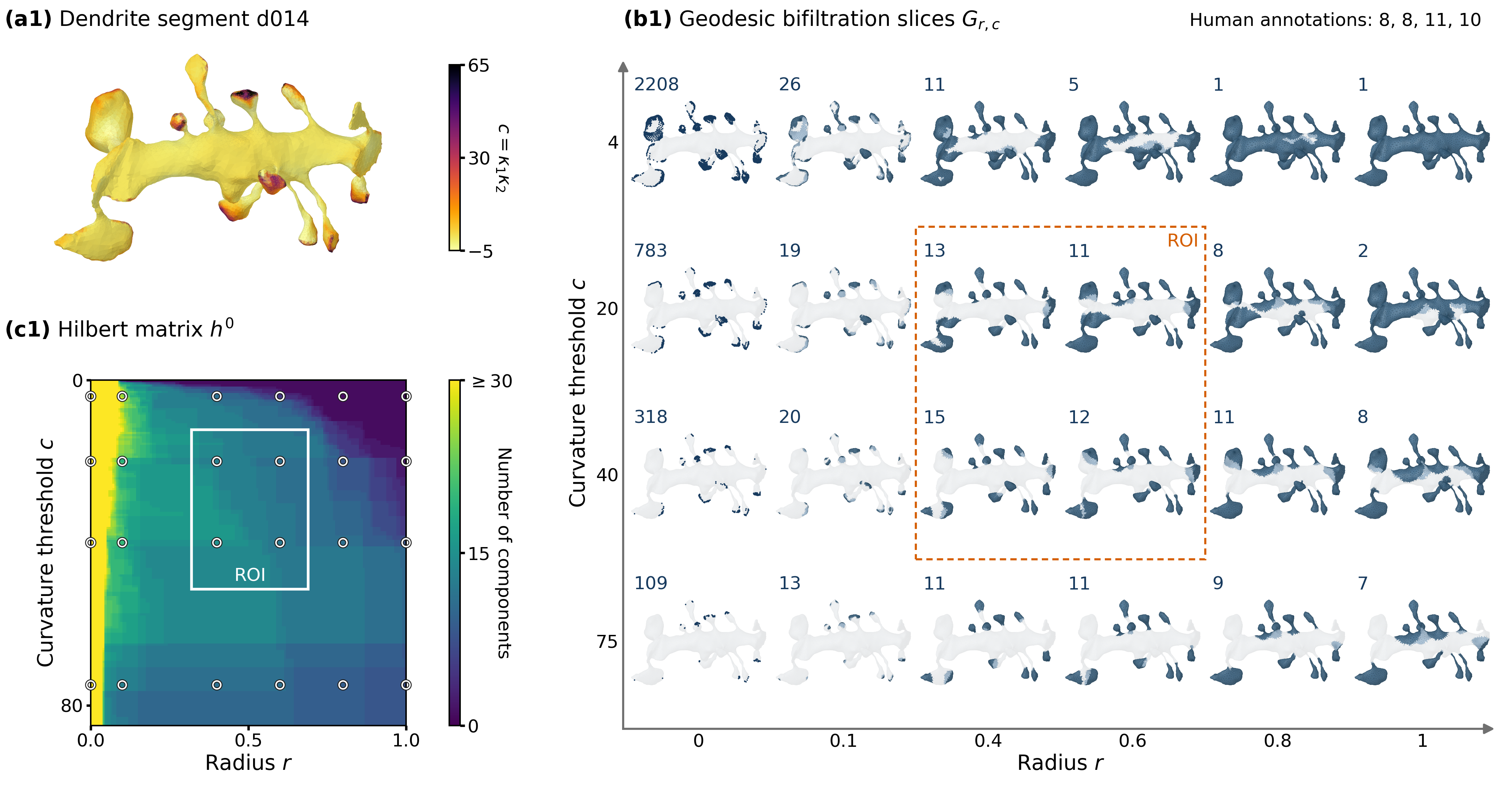}
    \par
    \vspace{0.9cm}
    \includegraphics[width=\linewidth]{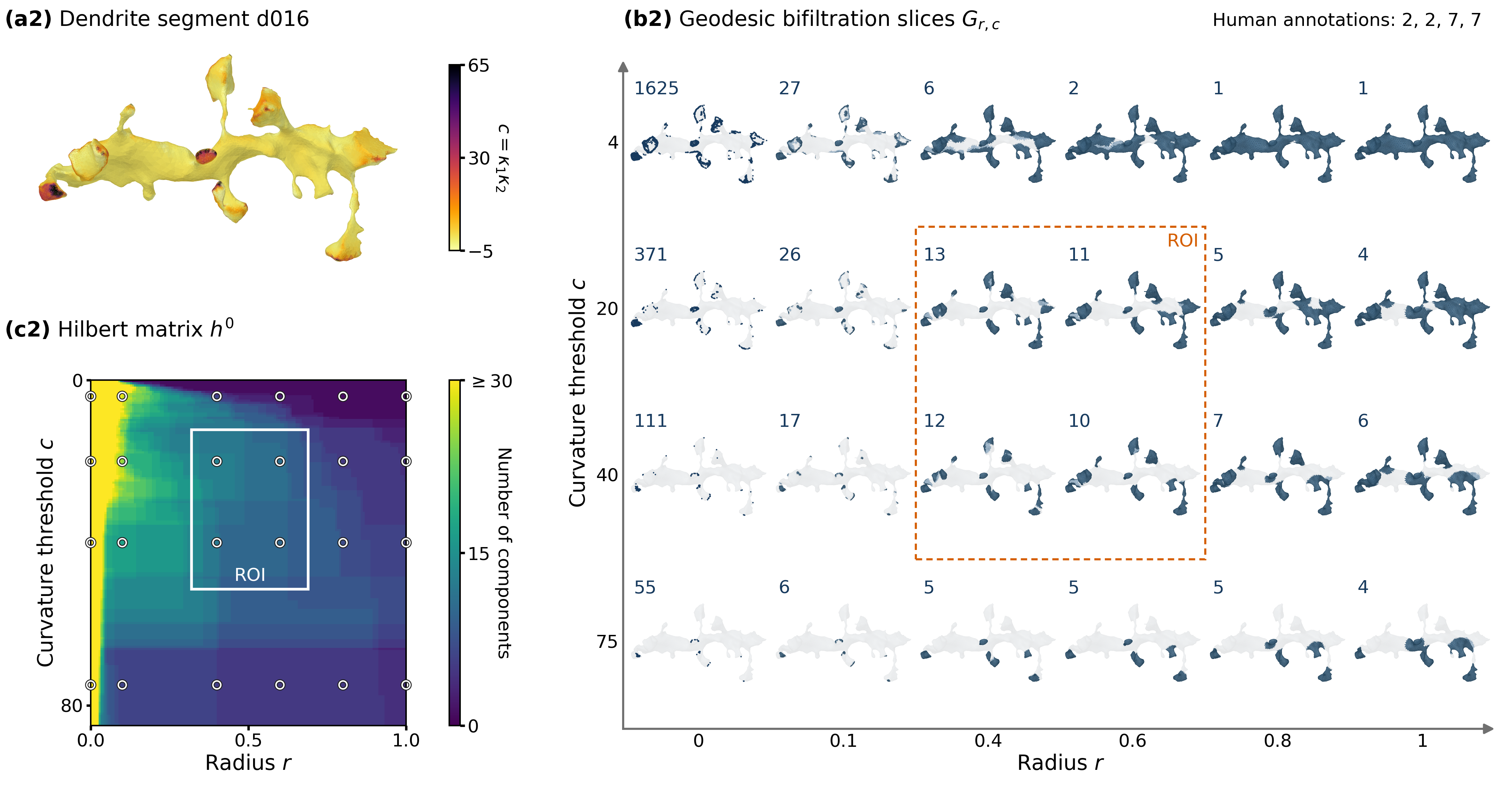}
    \caption{
    \textbf{(a1)\&(a2)}: The dendrite segments d014 and d016, colored by Gaussian product curvature.
    \textbf{(b1)\&(b2)}: The geodesic bifiltration at selected (radius, curvature threshold) parameter pairs. The number of connected components at each parameter pair is given on the top left.
    \textbf{(c1)\&(c2)}: The Hilbert matrix $h^0$ of the geodesic bifiltration. 
    Circles indicate the plotted parameter pairs in (b).
    }
    \label{SI:fig:bifiltration-ds}
\end{figure}

Figure \ref{fig:pipeline} of the main text shows an example of a Hilbert matrix for a dendrite segment. 
In Figure \ref{SI:fig:bifiltration-ds}, we present the geodesic bifiltration for two dendrite segments in more detail and show the region of interest.

\clearpage

\clearpage

\subsection{The Hilbert-count distribution and survival function}\label{sec:hilbert-count}
In the previous section, we defined the region of interest $\mathcal{R}= [r_{\min}, r_{\max}] \times [c_{\min}, c_{\max}] = [0.32,0.69]\times[12.26,51.47]$ such that for every $(r,c)\in \mathcal{R}$,
we expect the number of connected components in the geodesic superlevel bifiltration $G_{r,c}$ to provide an estimate for the number of spines.
Instead of fixing a single parameter pair in $\mathcal{R}$, we consider the entire ROI to give a probabilistic spine count estimate.
In this section, we introduce the Hilbert-count random variable, and formally define the Hilbert-count survival curve displayed in Figure \ref{fig:dendritecount} of the main text.

Let $\mathcal{I} = [a_1,b_1]\times[a_2,b_2]\subseteq\R^2$ be a region of interest and let $\mathcal{I}^\#$ be the grid of $100\times 100$ uniformly spaced curvature values and geodesic radii from $\mathcal{I}$. 
We compute the Hilbert matrix in degree $0$ of the geodesic bifiltration $G_{r,c}$ for $(r, c) \in \mathcal{I}^\#$.

\begin{figure}[h]
    \centering
    \includegraphics[]{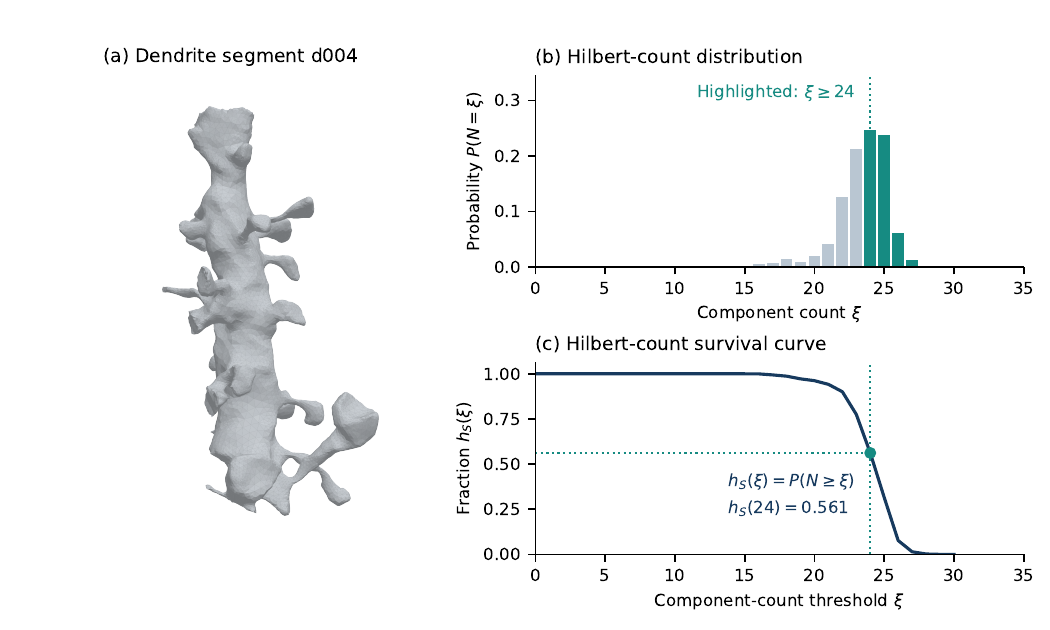}
    \caption{The distribution and survival curve of the Hilbert-count random variable $N$ for the dendrite segment d004. 
    The plotted graph of $\HilSurv(\xi)$ is extended to non-integer inputs $\xi$ by linear interpolation.
    }
    \label{SI:fig:Hilbert-count-distribution}
\end{figure}

We define the \textit{Hilbert-count} as the random variable $N_\mathcal{I}$, which assigns to uniformly randomly sampled $(r,c)\in \mathcal{I}^\#$ the number of connected components in the geodesic bifiltration $G_{r,c}$.
Sampling from $\mathcal{I}^\#$ is intended to approximate sampling from the true uniform distribution on $\mathcal{I}$.
The number of connected components in $G_{r,c}$ is equal to $h^0(r,c)$, where $h^0$ is the Hilbert function of the persistence module $H_0(G_{r,c})$.
Thus, we write
\[P(N_\mathcal{I}=\HilSurvParameter)=\frac{1}{|\mathcal{I}^\#|}\sum_{(r,c)\in \mathcal{I}^\#}\indicatorone_{\{\HilSurvParameter\}}(h^0(r,c) )\quad \text{ and }\quad
\HilSurv^\mathcal{I}(\HilSurvParameter)=P(N_\mathcal{I}\geq \HilSurvParameter)=\frac{1}{|\mathcal{I}^\#|}\sum_{(r,c)\in \mathcal{I}^\#}\indicatorone_{[\HilSurvParameter,\infty)}(h^0(r,c) ),\]
where $\indicatorone_{A}$ is the indicator function with $\indicatorone_{A}(x)=1$ if $x\in A$ and $\indicatorone_{A}(x)=0$ otherwise.
The Hilbert matrix with respect to the grid $\mathcal{I}^\#$ has entries $h^0(r,c)$ for $(r,c)\in \mathcal{I}^\#$.
Therefore, the Hilbert-count survival curve $\HilSurv^\mathcal{I}(\HilSurvParameter)=P(N_\mathcal{I} \geq \HilSurvParameter)$ at threshold $\HilSurvParameter\in\N$ is equal to the fraction of Hilbert matrix entries that are greater than or equal to $\HilSurvParameter$. 
For the Hilbert-count survival curves plotted in the main text, we use $\mathcal{I} = \mathcal{R}=[0.32,0.69]\times[12.26,51.47]$, and write $N$ and $\HilSurv$ instead of $N_\mathcal{I}$ and $\HilSurv^\mathcal{I}$ when referring to the ROI computed in the previous subsection.
The distribution of $N$ together with the corresponding survival function $\HilSurv$ of the dendrite segment d004 is shown in Figure~\ref{SI:fig:Hilbert-count-distribution}.

\clearpage

\subsection{Sensitivity of Hilbert-count survival curves to ROI parameter ranges}\label{SI:sec:roi-sensitivity}

\begin{figure}[h!]
    \centering
    \includegraphics{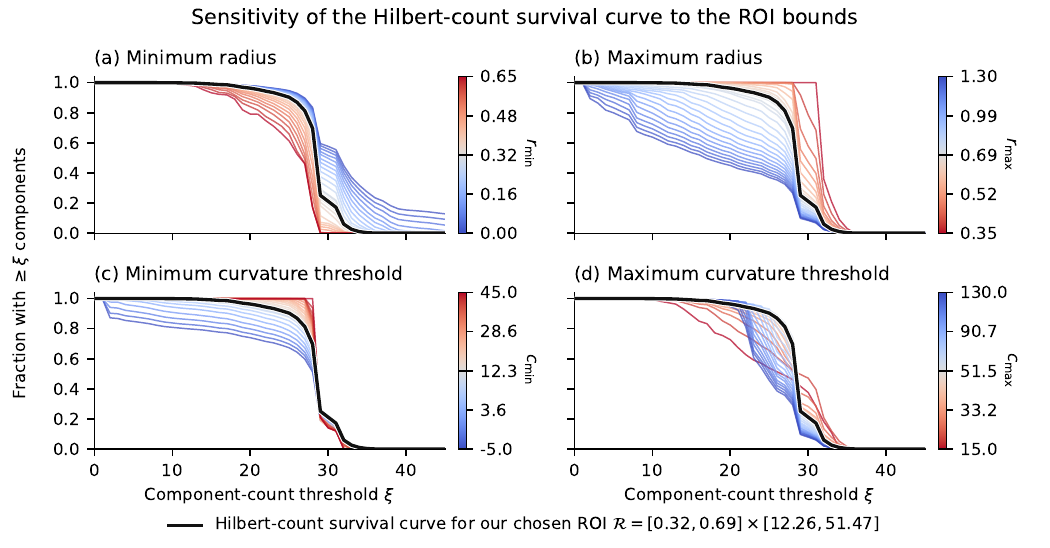}
    \caption{
    Effects of changing individual bounds of the region of interest (ROI) in the dendrite segment d009.
    The Hilbert-count survival curve of the ROI with radius range $[0.32,0.69]$ and curvature range $[12.26,51.47]$ is shown in black.
    Each plot varies one of the four range bounds, and leaves the other three fixed.
    Changes which increase the area of the ROI are colored blue, and changes which decrease the area of the ROI are shown in red.}
    \label{SI:fig:d009-roi-boundary-variations}
    \end{figure}

In this section, we investigate how Hilbert-count survival curves are affected by changing the radius or curvature threshold ranges in the ROI.
Figure \ref{SI:fig:d009-roi-boundary-variations} shows the effect on the Hilbert-count survival curve of increasing and decreasing each of the four bounds $r_{\min}$, $r_{\max}$, $c_{\min}$, and $c_{\max}$ which define the ROI.
Recall (\secref{SI:sec:roi-definition}) that we chose the radius bounds from known measurements of spine length and head diameter, while the curvature bounds were a more heuristic choice based on curvature percentiles. 
Figure~\ref{SI:fig:d009-roi-boundary-variations} suggests that small changes in the geodesic radius range have a comparatively larger effect on the Hilbert-count survival curves than small changes in the curvature range. 
It is therefore more important to choose a good geodesic radius range in the ROI, while the definition of the curvature range can be less precise.

We now give a quantitative analysis of the effect of changing the bounds of the ROI.
Let $\mathcal{I}=[a_1,b_1]\times[a_2,b_2]\subseteq\R^2$ be any region within geodesic radius-curvature parameter space.
The $L_1$-distance: 
\begin{equation}
    \|\HilSurv-\HilSurv^\mathcal{I}\|_1=\sum_{\xi\in \N}|\HilSurv(\xi)-\HilSurv^\mathcal{I}(\xi)|,
\label{SI:eq:l1error}
\end{equation}

\noindent may be used to compare the Hilbert-count survival curve $\HilSurv$ computed using the ROI $\mathcal{R} = [0.32,0.69]\times[12.26,51.47]$ to a Hilbert-count survival curve $\HilSurv^\mathcal{I}$ computed using the region $\mathcal{I}$.
We note that the $L_1$-norm of a Hilbert-count survival curve $\HilSurv^\mathcal{I}$ equals the expected value of the underlying random variable $N_\mathcal{I}$, i.e., $\mathbb{E}[N_\mathcal{I}]=\|\HilSurv^\mathcal{I}\|_1=\sum_{\xi\in \N}\HilSurv^\mathcal{I}(\xi)$, and can thus be viewed as a spine count point estimate. 

\begin{figure}[h]    
    \includegraphics{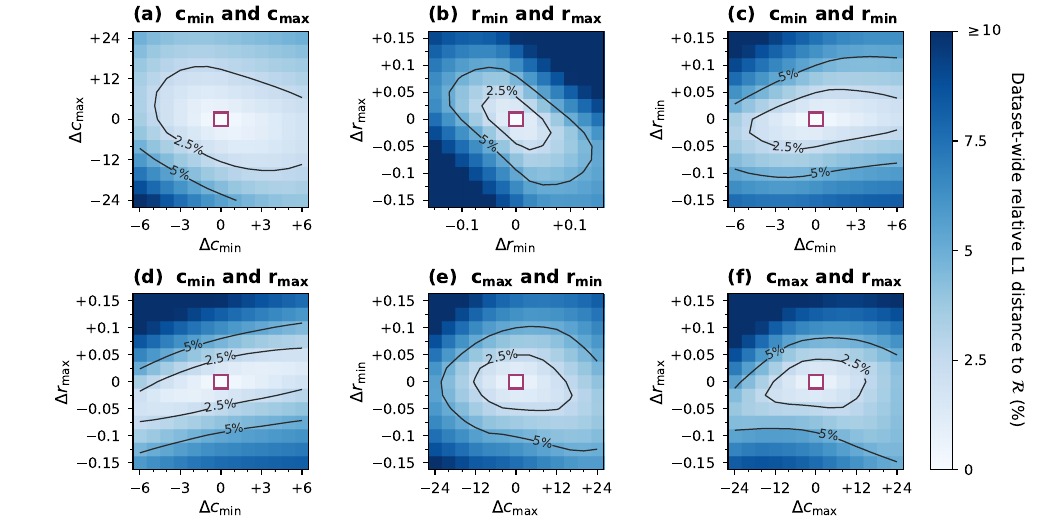}
    \caption{The effect of changing the ROI $\mathcal{R}=[r_{\min},r_{\max}]\times[c_{\min},c_{\max}]=[0.32,0.69]\times[12.26,51.47]$ on the Hilbert-count survival curve.
    Each subplot varies $2$ of the $4$ range bounds.
    The square in the center corresponds to the ROI $\mathcal{R}$ (hence the relative error is $0$).
    The other squares are colored based on the dataset-wide relative L1-distance to the Hilbert-count survival curve computed using $\mathcal{R}$.
    }
    \label{SI:fig:roi-boundary-variations-relative-L1-error}
\end{figure}

We define the \emph{dataset-wide relative $L_1$-distance} $\text{dist}(\mathcal{I}, \mathcal{R})$ of a candidate ROI $\mathcal{I}$ to the ROI $\mathcal{R}$ that we use in our analysis to be the sum over all 28 dendrite segments of the $L_1$-distances \eqref{SI:eq:l1error} between the two curves, divided by the sum over all 28 dendrite segments of the $L_1$-norm of the Hilbert-count survival curve $\HilSurv$:
\begin{equation}
\label{SI:def:distIR}
  \text{dist}(\mathcal{I}, \mathcal{R}) = \frac{\sum_{\text{all 28 dendrites}} \|\HilSurv-\HilSurv^\mathcal{I}\|_1}{\sum_{\text{all 28 dendrites}} \|\HilSurv\|_1}.
\end{equation}
The dataset-wide relative $L_1$-distance \eqref{SI:def:distIR} quantifies how much the count estimates induced by $\mathcal{I}$ differ from the counts induced by $\mathcal{R}$, normalized by a point estimate of spine count.
In Figure \ref{SI:fig:roi-boundary-variations-relative-L1-error}, we vary $2$ out of the $4$ bounds of the ROI $\mathcal{R} = [0.32,0.69]\times[12.26,51.47]$ at a time, and plot the dataset-wide relative $L_1$-distance for different ROIs $\mathcal{I}$. 

Changing the bound $c_{\min}=12.26$ by $\pm3$ only leads to a $1.4\%$ change in the Hilbert-count survival curve, see Table~\ref{tab:roi-bound-sensitivity}.
Similarly, changing $c_{\max}=51.47$ by $\pm 8$ only leads to a relative $L_1$-distance of $1.5\%$.
Even if we change $c_{\max}$ by $\pm 20$, which corresponds to adding or removing roughly $50\%$ of the area in the ROI, the relative error is only $4.3\%$.
This analysis indicates the empirical stability of the Hilbert-count survival curve with respect to small changes in the curvature threshold range.

Changing the radius range in the ROI appears to have a larger impact on the resulting Hilbert-count survival curves, see Figure \ref{SI:fig:roi-boundary-variations-relative-L1-error} and Table~\ref{tab:roi-bound-sensitivity}.
Nonetheless, small changes in the ROI radius ranges lead to small relative changes in the count functions.

\begin{table}[!ht]
\caption{Dataset-wide relative L1-distance of Hilbert-count survival curves for varying a single bound of the region of interest $\text{ROI}=[r_{\min},r_{\max}]\times[c_{\min},c_{\max}]=[0.32,0.69]\times[12.26,51.47]$.
For a bound $b\in\{r_{\min},r_{\max},c_{\min},c_{\max}\}$, the value in the $\%$-column gives the maximum of the relative $L_1$-distances for the two bounds $b\pm \Delta $.}\label{tab:roi-bound-sensitivity}
\begin{ruledtabular}
\begin{tabular}{rrrrrrrr}
\multicolumn{2}{c}{$c_{\min}$} & \multicolumn{2}{c}{$c_{\max}$} & \multicolumn{2}{c}{$r_{\min}$} & \multicolumn{2}{c}{$r_{\max}$} \\
\cline{1-2}\cline{3-4}\cline{5-6}\cline{7-8}
$\pm \Delta$ & \% & $\pm \Delta$ & \% & $\pm \Delta$ & \% & $\pm \Delta$ & \% \\
\hline
1 & 0.4 & 4 & 0.8 & 0.025 & 1.2 & 0.025 & 1.5 \\
2 & 0.9 & 8 & 1.5 & 0.05 & 2.5 & 0.05 & 3.0 \\
3 & 1.4 & 12 & 2.4 & 0.075 & 3.8 & 0.075 & 4.7 \\
4 & 2.0 & 16 & 3.3 & 0.1 & 5.0 & 0.1 & 6.4 \\
5 & 2.7 & 20 & 4.3 & 0.125 & 6.2 & 0.125 & 8.1 \\
6 & 3.5 & 24 & 5.6 & 0.15 & 7.6 & 0.15 & 9.9 \\
\end{tabular}
\end{ruledtabular}
\end{table}

\clearpage

\subsection{Overcounting and undercounting due to non-spine protrusions and mesh artifacts}
\label{SI:sec:overcounting}
\begin{figure}[h]
    \centering
    \includegraphics[width=1\linewidth]{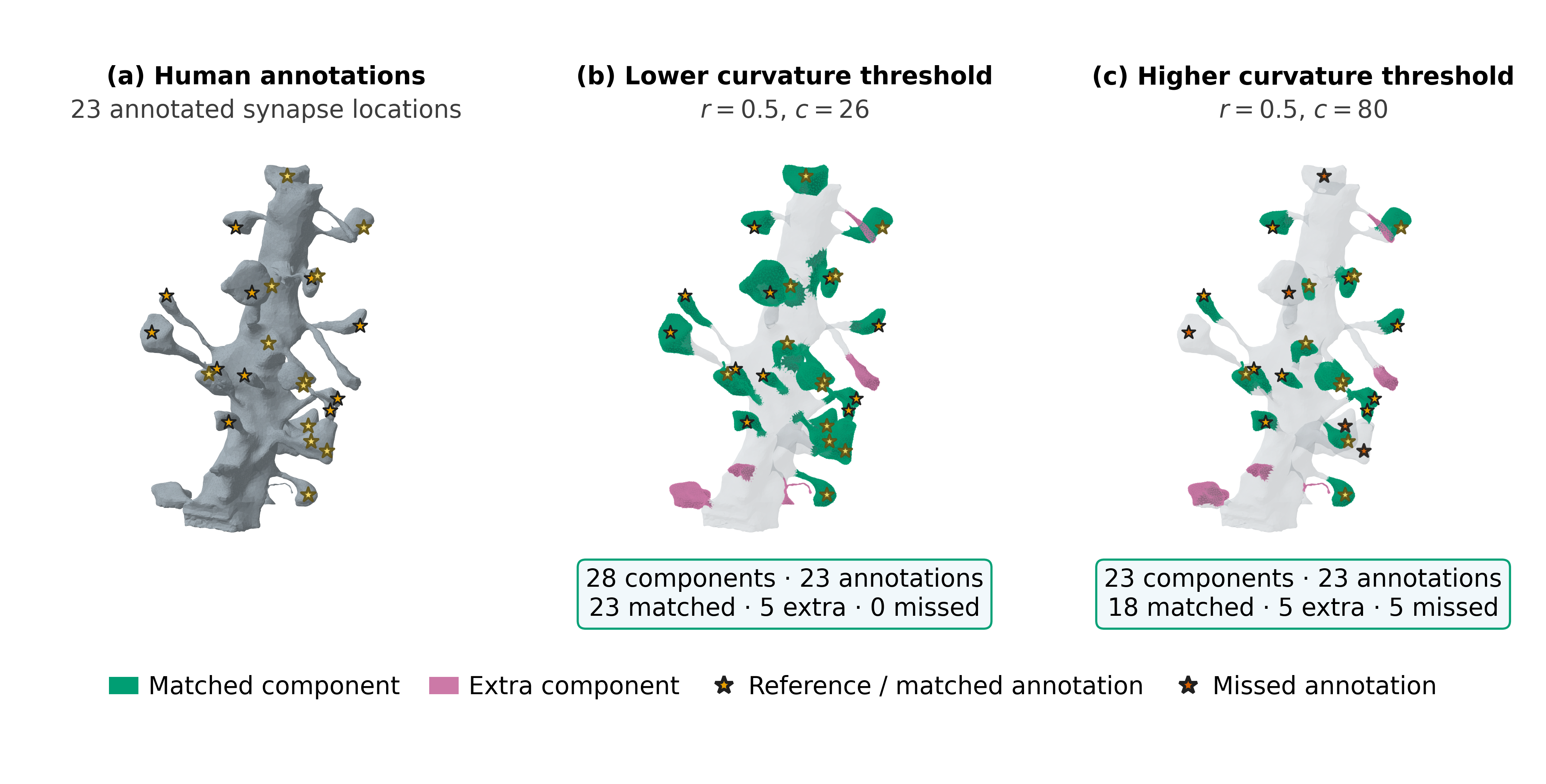}
    \caption{
    Example of a dendrite segment which contains convex spine-like protrusions, and hence connected components in the geodesic bifiltration, which do not correspond to dendritic spines.
    \textbf{Left:} The dendrite segment d009 with the human annotations of dendritic spine synapses.
    \textbf{Middle:}
    Connected components of the bifiltration at radius $0.5$ and curvature threshold $c=26$. 
    The connected components are colored in green if they contain an annotated spine-synapse location, and pink otherwise. 
    The bifiltration picks up all geometric spine-like protrusions, but its connected components overcount by 5 since 5 of these protrusions do not contain a spine-synapse annotation.
    \textbf{Right:} 
    For a larger curvature threshold, the number of connected components agrees with the number of spines, but 5 connected components do not correspond to annotated spines, and 5 annotated spines are missed. 
    }
    \label{SI:fig:overcounting}
\end{figure}

Our method may overcount or undercount spines on the dendrite, for reasons we outline in this subsection.
The geodesic bifiltration detects convex protrusions from the dendrite shaft using surface geometry, without considering the presence of a synaptic contact. 
Such protrusions include dendritic spines, but they also include spine-like protrusions lacking a synapse. 
The presence of a synapse can not in general be inferred from the spine geometry alone \cite{spine-ambiguities}.
Our method thus counts morphological dendritic spines, which can be larger in number than the synaptic dendritic spines annotated in \cite{Bartol2015}.
An example of overcounting due to non-synaptic protrusions is given in Figure~\ref{SI:fig:overcounting}.

\begin{figure}
    \centering
    \includegraphics{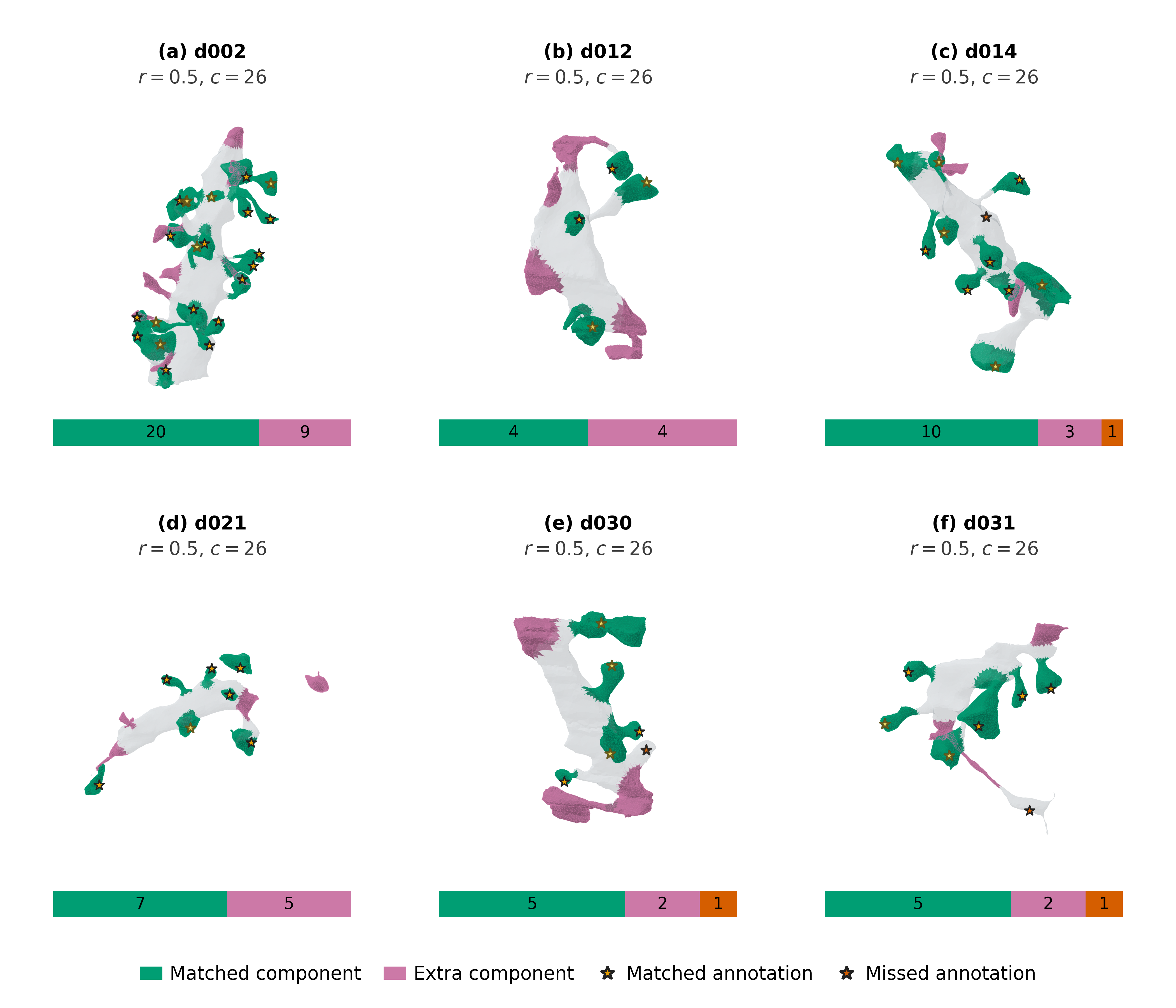}
    \caption{Example dendrite segments which contain convex protrusions, and hence connected components in the geodesic bifiltration, which do not correspond to dendritic spines.
    The plots show the connected components of the geodesic bifiltration at radius $0.5$ and Gaussian product curvature threshold $26$.
    The connected components are colored based on agreement with spine-synapse annotations.
    \textbf{(a)}: The tip of the dendrite shaft has high curvature and appears as a connected component in the bifiltration.
    \textbf{(b),(d),(e)}: The boundary of the dendrite segment has a flat cap, which can lead to points of high curvature at the segmentation boundaries and extra connected components in the bifiltration.
    \textbf{(c)}:
    An annotated spine-synapse located on a stubby spine on the dendrite shaft does not appear in connected components in the bifiltration because it does not contain points of high curvature.
    \textbf{(d)}: The mesh is not connected, so the two small connected components which are not part of the main dendrite segment contain points of high curvature and thus appear as connected components in the bifiltration.
    \textbf{(f)}: A spine head with a long synapse which is missed due to mesh artifacts at head and neck.
    }
    \label{SI:fig:failure-examples}
\end{figure}

Furthermore, some connected components appear in the geodesic bifiltration which correspond to neither spines nor spine-like protrusions from the dendrite shaft.
For example, the distal end of a dendrite,
i.e., the tip at the end of a dendrite,
contains points of high curvature, which can induce a connected component in the geodesic bifiltration that does not correspond to a spine head.
Additionally, the dendrite segments we analyze are flat at the segmentation boundary, which we assume is due to cropping.
The transition from the dendrite shaft to the flat segmentation boundary can also lead to points of high curvature, which result in additional connected components in the geodesic bifiltration.
We did not correct for such boundary artifacts in our analysis, since doing so would require additional preprocessing of the data presented in \cite{harris_2015}.
A selection of examples in which some connected components in the geodesic bifiltration do not correspond to spine-like protrusions is presented in Figure~\ref{SI:fig:failure-examples}.

\clearpage

\subsection{Evaluating the accuracy of spine counts}

We considered taking an `optimization' approach to choosing hyperparameters (such as region of interest and curvature type) for counting dendritic spines.
We determined that such an approach was not appropriate for the dendritic spine dataset, which only has 28 dendrite segments, each of which has four different human-annotated spine counts which occasionally vary significantly.
Optimizing hyperparameters for this data would risk over-fitting.
Furthermore, our method tends to overcount spine-like protrusions geometrically similar to spines, which are not recorded in the human-annotated spine count (see \secref{SI:sec:overcounting}).
It is for this reason that we chose a more heuristic approach to specializing our method to dendrite data.

However, we would suggest the following method for evaluating Hilbert-count survival curves in future work in which more data is available. 
Given human-annotated spine counts $n_1,\dots, n_l$, define the annotation count random variable $M$ as the uniform distribution on the human counts (assigning equal probability $1/l$ to each count).
The annotation count survival curve is then:
\[A_S(\HilSurvParameter)=\frac{1}{l}\sum_{i=1}^l\indicatorone_{[\HilSurvParameter,\infty)}(n_i).\]

\begin{figure}[b]
    \centering
    \includegraphics{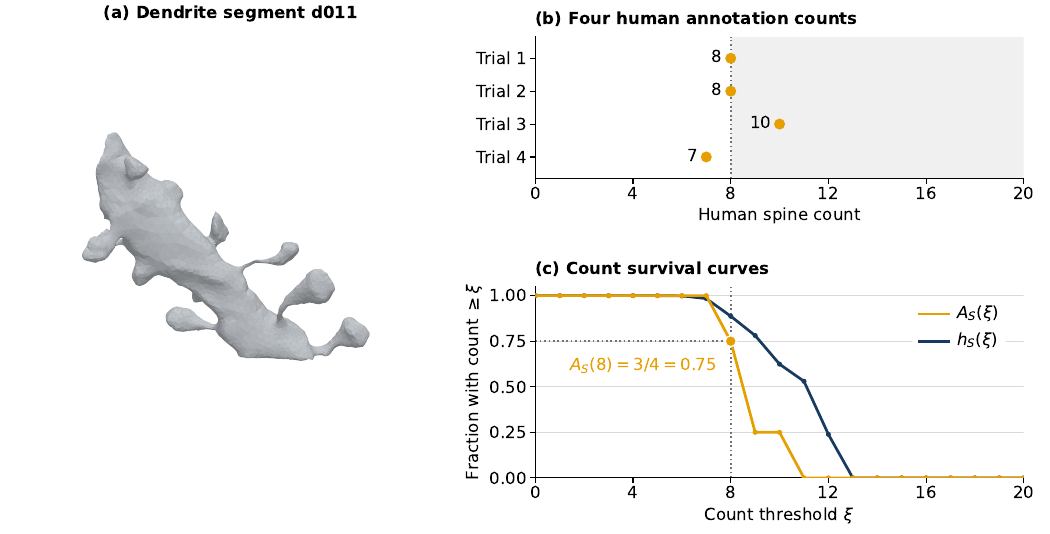}
    \caption{Construction of the annotation count survival function $A_S(\HilSurvParameter)$. 
    \textbf{(a)} The dendrite segment d011. 
    \textbf{(b)} The human annotation counts from the four different trials for the dendrite segment d011.
    \textbf{(c)} Comparison of the annotation count survival function to the Hilbert-count survival curve.
    The plotted graphs of $\HilSurv(\xi)$ and $A_S(\xi)$ are extended to non-integer inputs $\xi$ by linear interpolation.
    }
    \label{SI:fig:annotation-count-function}
\end{figure}

The $l_1$-distance $\|\HilSurv - A_S\|_1=\sum_{\HilSurvParameter\geq 1}|\HilSurv(\HilSurvParameter)-A_S(\HilSurvParameter)|$ then measures the difference between the Hilbert-count survival curve computed by our method and the collection of human-annotated spine counts. 
This distance could be minimized under different hyperparameters (such as curvature type and region of interest) to determine which best reproduce the human-annotated spine counts. 
An example of the annotation count survival curve, plotted against a Hilbert-count survival curve, is shown in Figure \ref{SI:fig:annotation-count-function}.
The Hilbert-count survival curve is slightly larger than the annotation count survival curve, due to our method counting 1--2 spine-like protrusions not recorded by the human annotations.

\clearpage

\subsection{Comparing the Euclidean and the geodesic bifiltration}

\begin{figure}[h]
    \centering
\includegraphics{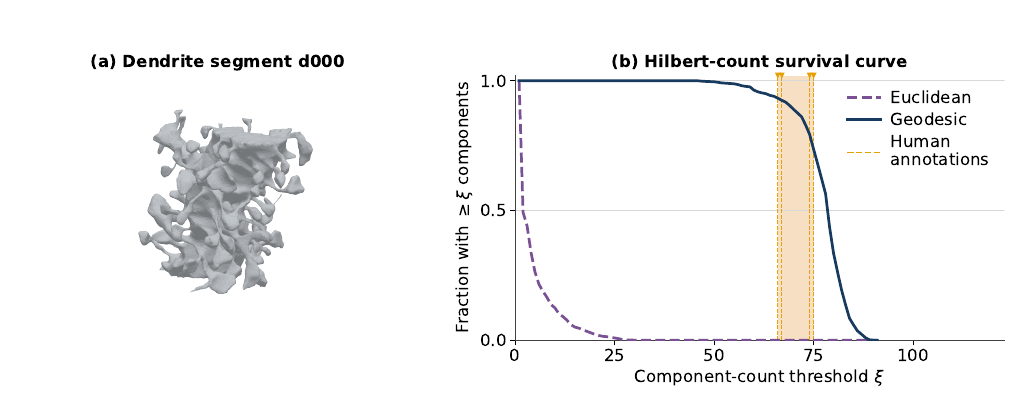}
    \caption{The Euclidean bifiltration does not count spines. (b) shows the Hilbert-count survival curve of the Euclidean superlevel bifiltration and its geodesic counterpart of the dendrite segment (a). Both filtrations use Gaussian product curvature.
    }
    \label{SI:fig:euclidean-vs-geodesic-d000}
\end{figure}

The Euclidean bifiltration is not suitable for counting spines.
Different spine heads are close to each other with respect to the Euclidean distance---much closer than they are to the dendrite shaft.
Indeed, those connected components in the Euclidean bifiltration which belong to different spine heads get connected to neighboring spines for small radius values, which means that the number of connected components does not provide an accurate estimate for the number of spines.
The geodesic distance avoids this problem by taking into account the distance between spine heads on the mesh, which is large.
Figure~\ref{SI:fig:euclidean-vs-geodesic-d000} presents the Hilbert-count survival curve for a dendrite with over 50 spines, which does not give a spine-count estimate.

\clearpage
\subsection{Comparing curvature types}

\begin{figure}
    \centering
\includegraphics[width=\linewidth,height=0.9\textheight,keepaspectratio]{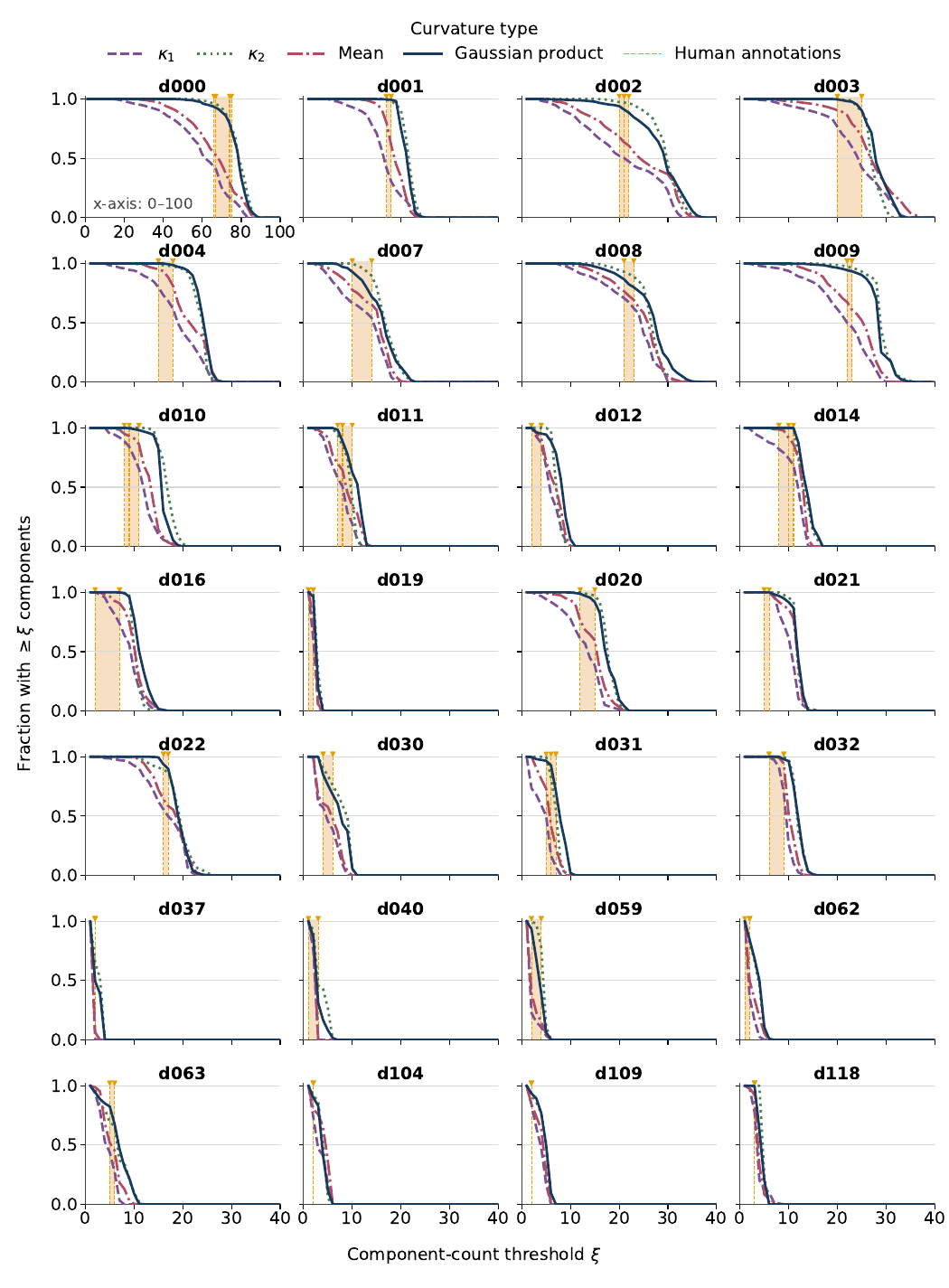}

    \caption{Comparison of Hilbert-count survival curves between curvature types for all 28 dendrite segments.
    Gaussian product curvature and $\kappa_2$ curvature yield similar results, whereas mean curvature and $\kappa_1$ curvature miss spines.
    }
    \label{SI:fig:hilbert-count-curvature-comparions-all-spines}
\end{figure}

We compare the Hilbert-count survival curves produced using maximum $\kappa_1$, minimum $\kappa_2$, mean $(\kappa_1 + \kappa_2)/2$ and Gaussian product $(\kappa_1 \cdot \kappa_2)$ curvature in Figure~\ref{SI:fig:hilbert-count-curvature-comparions-all-spines}.
We use the same curvature percentile bounds to determine the region of interest for each curvature type, but since the raw ranges of curvature values are different for each type, this step yields different curvature ranges for different curvature types.

Gaussian product curvature and minimum $\kappa_2$ curvature yield similar Hilbert-count survival curves. 
Both maximum $\kappa_1$ curvature and mean $(\kappa_1 + \kappa_2)/2$ tend to undercount spines.
Undercounting by these curvature types is most visible in the largest dendrite segment d000 in Figure~\ref{SI:fig:hilbert-count-curvature-comparions-all-spines}.
This plot confirms our intuition that only minimum and Gaussian product curvature will distinguish spine heads as separate connected components in the geodesic bifiltration.

\subsection{Smoothing and downsizing of surface meshes}

\begin{figure}
    \centering
\includegraphics[width=\linewidth,height=0.9\textheight,keepaspectratio]{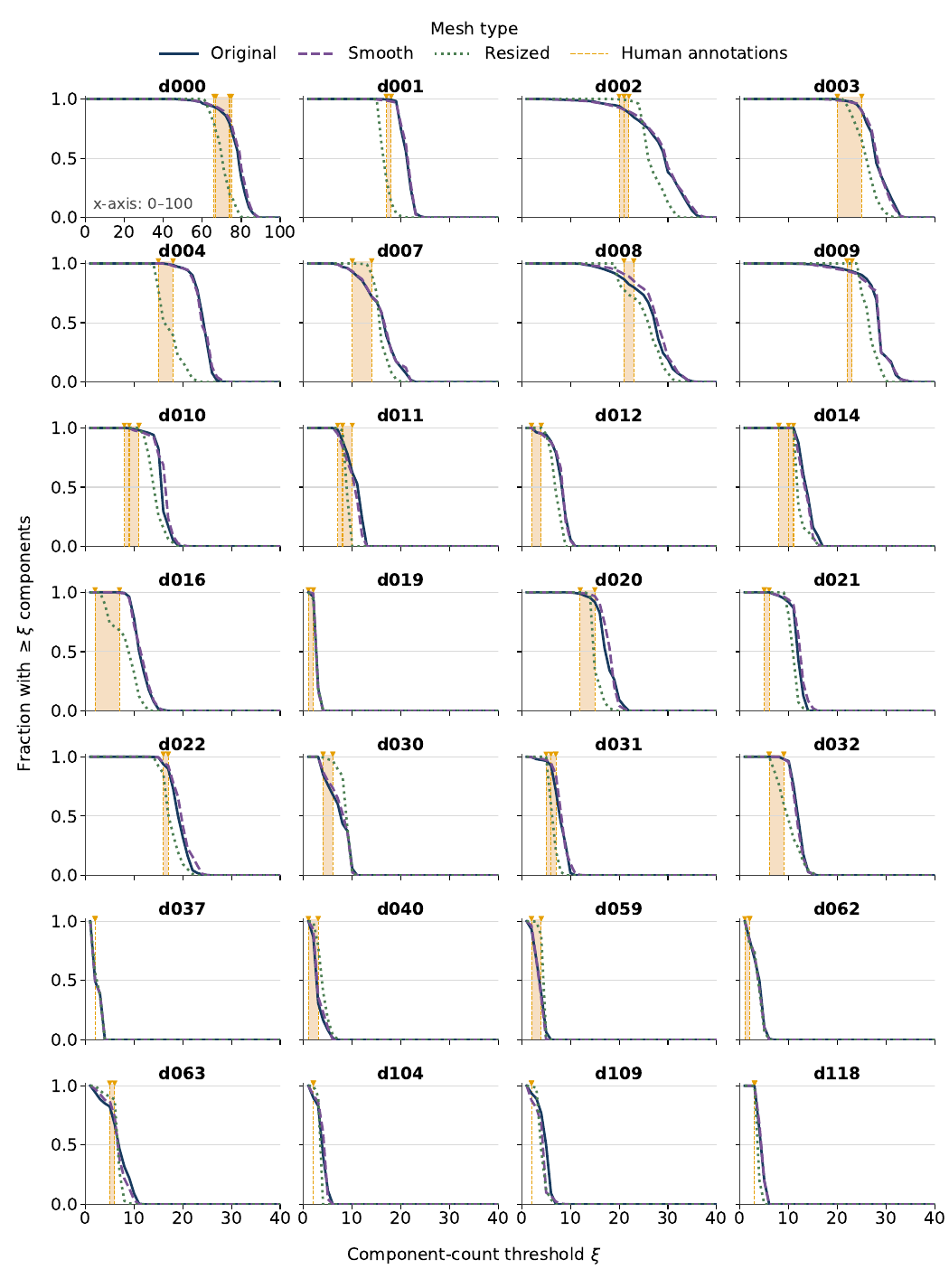}
    \caption{Effects of mesh postprocessing on Hilbert-count survival curves for all 28 dendrite segments.
    We compare the original meshes, smoothed meshes, and smoothed-and-resized meshes.
    The count curves of the original and smoothed meshes are almost identical across all dendrite segments.
    The resized smoothed meshes yield different curves in some cases.}
    \label{SI:fig:mesh_comparison_all_spines}
\end{figure}

The surface meshes from~\cite{harris_2015} were smoothed and downsized in~\cite{Geraldo2025}. 
Here, we compare the Hilbert-count survival curves of the original meshes from~\cite{harris_2015} to the smoothed and the resized meshes in Figure~\ref{SI:fig:mesh_comparison_all_spines}.
To smooth the meshes, the authors used Willmore force and a gradient-descent step.
For the resized meshes, the number of vertices was downsampled to $1/8$ of the original number of vertices by quadric decimation.

We refer the reader to \cite[page 3606]{Geraldo2025} and \cite[Supplementary Document, Section S6.2]{Geraldo2025} for further details.

A principal radius of 14 was used for the curvature computations of the original meshes, leading to an average neighborhood diameter of graph distance 1.358\microm\ for the curvature computation.
As the smoothed meshes contain the same number of vertices, we also use a principal radius of 14, which gives an average neighborhood diameter of 1.355\microm.
The downsampled meshes contain fewer vertices which are further apart.
We therefore use a principal radius of 5 for the downsampled meshes to yield a similar average neighborhood diameter of 1.335\microm.

The Hilbert-count survival curves of the original and smoothed meshes are almost identical across all dendrite segments.
This indicates that, given a densely triangulated mesh surface and a sufficiently large principal radius for the curvature computation, the Hilbert-count survival curve is not strongly affected by mesh smoothing.
It therefore appears that mesh smoothing is not necessary as a preprocessing step for our method of spine counting.
The resized meshes do yield slightly different survival curves in some cases, but the results remain similar in most cases---see Figure~\ref{SI:fig:mesh_comparison_all_spines}.

\clearpage

\bibliography{biblio}

\end{document}%
  \endgroup
  \twocolumngrid
}

\begin{document}
\let\printbibliography\bibliography   
\renewcommand{\bibliography}[1]{}     

\documentclass[
 reprint,
 amsmath,amssymb,
 aps,
 superscriptaddress,
]{revtex4-2}

\newif\ifisarxivversion

\begin{document}
\def\SIname{\ifisarxivversion Appendix\else \si \fi}

\bibliographystyle{apsrev4-2}

\title{Curvature topological data analysis distinguishes morphological transitions in biology}

\begin{abstract}
We propose curvature combined with topological data analysis to quantify morphological features on the surface of biological structures.
Specifically, we deploy multiparameter persistence to analyze biological surfaces of two cellular structures, red blood cells and neuronal dendritic spines.
Our method provides a simple classification of red blood cells which distinguishes six common morphologies, and we obtain a segmentation-free and probabilistic count of neuronal dendritic spines.
\end{abstract}

\maketitle

\section{Introduction}
\label{sec:introduction}

The geometry and curvature of surfaces strongly influences their physical and biological function \cite{Curvature-Lou2023Curvature,Curvature-Blanc2013Capillary,Curvature-Idema2010Sorting}.
Given spatial data measured on a biological surface,
pointwise curvature values 
characterize local morphological features. 
However, curvature is an inherently local quantity and does not, by itself, provide information about global spatial features.
As a result, deriving global summaries of surface morphology remains challenging. 
We address this challenge by leveraging topological data analysis (TDA), a field of computational mathematics that provides robust, multiscale 
quantification of the shape of data. 
Our pipeline combines information about local curvature with wider geometric properties of the surface to generate interpretable descriptors of surface morphology across spatial scales.

To demonstrate its versatility, 
we apply the framework to two distinct biological problems concerning: the classification of red blood cell (RBC) morphology and the quantification of neuronal dendritic spines. 

\begin{figure*}[ht!]
  \includegraphics[width=\textwidth]{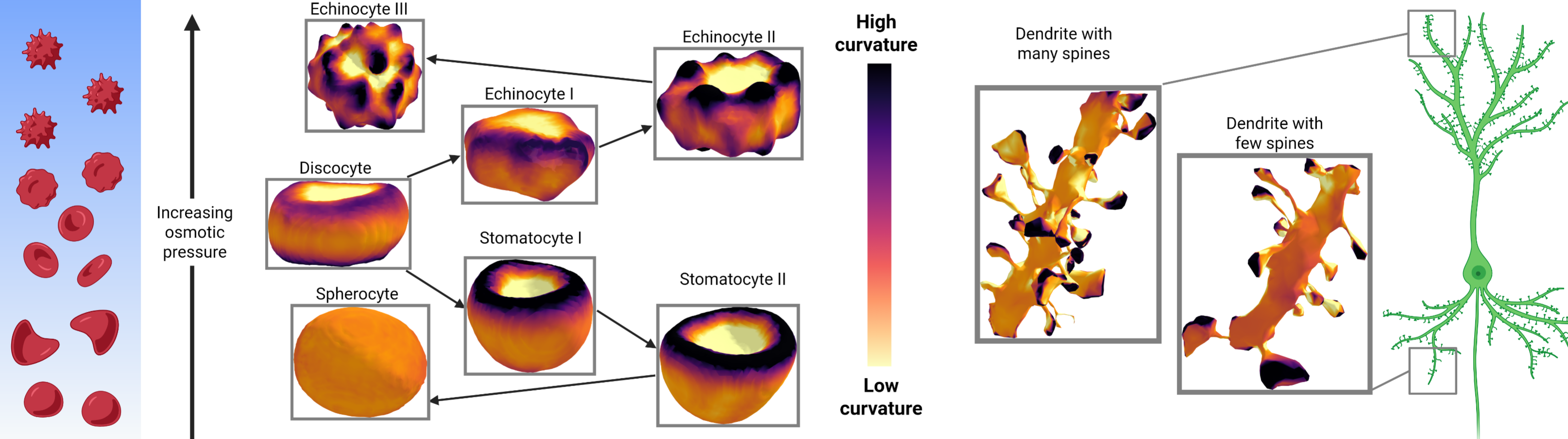}
  \caption{\label{fig:motivation}
Topological features appear in regions of similar curvature on the surface of biological structures. 
Loops in regions of high curvature surround one concavity in the stomatocyte or two in the discocyte, while connected components in regions of high curvature characterize spikes in echinocytes.
 In neuronal dendrites, a central cylindrical structure hosts thin protruding spines with thin necks and rounded heads.
 Similar to the spikes on the surface of an echinocyte, the bulbous heads of the dendritic spines are connected components in regions of high curvature which are separated by large distances along the surface of the dendrite.
  }
\end{figure*}

Intuitively, the curvature of a surface is a measure of how much it differs from a flat plane (which has zero curvature) at each point on the surface. 
Convex protrusions such as spikes give rise to regions of positive curvature,
whereas concave indentations are regions of negative curvature surrounded by a ring of points with high curvature; see Fig.~\ref{fig:motivation}.
Structural features on a surface can thus be viewed as topological features (such as connected components and loops) within regions of similar curvature. 

We quantify topological features within curvature level sets of a surface using the primary tool from TDA, persistent homology (PH).
PH is a flexible method for summarizing topological and geometric properties of data \cite{EdelsbrunnerLetscherZomorodian:2002,Ghrist:2007,Carlsson:2009}.
The standard PH pipeline converts input data into a nested sequence of topological spaces known as a filtration, and tracks the appearance and disappearance of $p$-dimensional topological features across the filtration.
Filtrations are commonly indexed by a single spatial parameter, and quantify connected components ($p=0$), loops ($p=1$), and voids ($p\geq2)$ as that parameter varies. 
However, the geometry of complex datasets is often governed by multiple interacting processes which cannot be adequately described with a single filtration parameter. 
Multi-parameter persistent homology (MPH) addresses this limitation by 
extending the standard PH pipeline to filtrations indexed by two or more parameters \cite{carlsson_theory_2009, Botnan2023}. 
This enables the simultaneous quantification of topological structure across multiple scales, 
providing a richer description of the data geometry. 

We introduce a two-parameter filtration based on curvature and geodesic distance to describe spikes, indentations, and ridges on biological surfaces.
Applied to mesh data from RBCs and neuronal dendrites 
\cite{Simionato2021,harris_2015}, the framework computes MPH and uses
two vectorization methods to extract interpretable topological summaries. These descriptors enable both classification of  RBC morphology and probabilistic estimation of dendritic spine numbers. 
Beyond these specific applications, the framework provides a flexible and generalizable approach for the quantitative analysis of biological surfaces. 

\section{Biological data}
\label{sec:data}

Healthy red blood cells (RBCs) are highly deformable~\cite{rbc_shapes}.
As they circulate through the vasculature, transporting oxygen around the body, small capillaries and variable flow conditions cause them to transiently deform from their characteristic biconcave disc shape~\cite{rbc_flow, rbc_flow_2}.
For example, when RBCs are suspended in solutions of varying osmotic pressure, they adopt a spectrum of shapes known as the Stomatocyte-Discocyte-Echinocyte (SDE) pathway.
At low osmotic pressures, RBCs expand and one or both of their concave surfaces may invert, forming one or two spherical caps.
By contrast, at high osmotic pressures, RBCs shrink and their surfaces exhibit thin spikes.
RBC morphology influences their ability to transport oxygen and also affects blood flow \cite{volume_rbcs, morphology_shear}.
Changes in RBC shape are associated with a range of blood diseases and pathological conditions \cite{rbc_disease, mohandas2008}, including sickle cell disease \cite{kato2018}, malaria \cite{maier2009}, and type 2 diabetes \cite{buys2013, chang2017}. 
RBCs may be classified into discrete categories using qualitative descriptors of human-observed properties known as Bessis' criteria \cite{original_bessis}. 
In practice, RBCs exhibit a continuum of ridges, concavities and protrusions, making quantification of the possible range of features computationally challenging.

In a previous study, confocal microscopy was used to image 601 RBCs from five healthy donors. Exposure of the RBCs to different osmotic pressures induced shape changes along the SDE pathway \cite{Simionato2021}.
Surface meshes were reconstructed from the image stacks, and each cell was manually classified into one of the seven categories shown in Figure~\ref{fig:motivation} using Bessis' criteria. 
We analyze these data directly, merging the two stomatocyte classes to obtain six classes, each containing between 41 and 176 RBCs.

Dendritic spines are small membrane protrusions from a neuron's dendrite which are involved in the transmission of electrical signals.
Spine morphology---including shape, size, and density---is highly variable and closely associated with learning, memory, and synaptic plasticity \cite{DSref07, DSref12, DSref14, DSref25,DSref32}.
Alterations in spine morphology have been linked to drug abuse, environmental influences, and numerous neurodevelopmental, neurodegenerative, and psychiatric disorders \cite{DSref09,DSref17,DSref31}.
The gold standard for dendritic spine segmentation is manual annotation by expert neuroanatomists.
However, such manual spine counts  
often differ \cite{Fernholz2024}.
Spines exhibit a continuum of lengths, sizes, and spatial distributions which may change over time \cite{DSref02, DSref04,DSref19, DSref22,DSref33}.
Further, the absence of a precise definition of a spine makes automatic identification and segmentation challenging \cite{spine-ambiguities,Tamada2020}.
Early methods for automated segmentation used classical image-processing techniques 
\cite{DSref26,DSref03,DSref24,DSref21,DSref27}.
More recently, 
deep learning methods have become the predominant approach for segmenting dendritic spines from volumetric microscopy images \cite{DSref08,DSref16,DSref30,DSref28,DSref29,DSref05,Geraldo2025}.

A dataset of dendrite segments of the stratum radiatum in hippocampal area CA1 of an adult male rat was presented in \cite{harris_2015}. 
Each dendrite segment was annotated with spine-synapse counts generated by two experts who each provided two counts per segment~\cite{Bartol2015}.
We analyze the 28 dendrite segments for which all four counts agree on the presence of at least one spine.

\section{Curvature and Topology}
\label{sec:topology}

\begin{figure*}[t]
    \centering
    \includegraphics{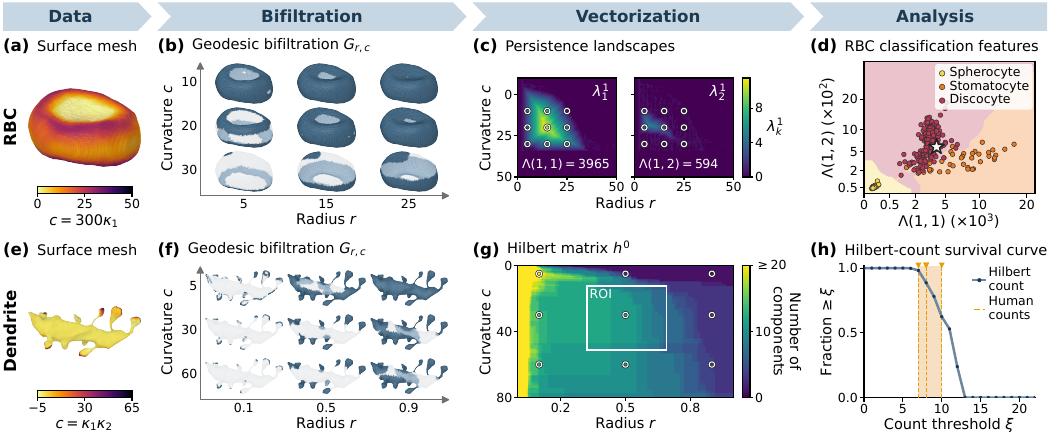}
    \caption{Our pipeline quantifies the topology of curvature superlevel sets across scales to gain insight into input data. 
    \textbf{(a)}: A discocyte RBC colored by its maximum ($\kappa_1$) curvature.
    \textbf{(b)}: The geodesic bifiltration $G_{r,c}$ at $9$ radius-curvature pairs $(r,c)$.
    One loop is present across many parameter pairs, and there are two loops at $r=5$ and $c=20$.
    \textbf{(c)} Persistence landscapes. 
    The first landscape $\lambda_1^1$ quantifies the most persistent loop at each parameter pair $(r,c)$.
    The second landscape $\lambda_2^1$ quantifies the presence of two or more loops as at $r=5$ and $c=20$.
    \textbf{(d)} Integrals of persistence landscapes are used as features for RBC classification.
    The starred point corresponds to the example RBC shown in (a)--(c).
    \textbf{(e)} A dendrite segment colored by Gaussian product curvature $\kappa_1\cdot\kappa_2$. 
    Points of high curvature are located on the spine heads.
    \textbf{(f)} Connected components in the geodesic bifiltration first appear at spine heads.
    \textbf{(g)} The Hilbert matrix $h^0$ counts connected components,
    and the region of interest (ROI) in parameter space is used for spine counting.
    \textbf{(h)} A probabilistic estimate of spine count is obtained by the fraction of parameter pairs $(r,c)$ in the ROI with at least $\xi$ connected components.
       }
    \label{fig:pipeline}
\end{figure*}

We propose a novel bifiltration which combines local geometric information with multiscale connectivity on a biological surface. 
Let $X \subseteq \mathbb{R}^3$ be a point cloud on a surface $S$. 
Suppose that each point $x \in X$ is assigned a curvature value $\kappa(x)$ and let 
$d: X \times X \to \mathbb{R}$ denote the geodesic distance between points on the surface.

We define the \textit{geodesic bifiltration} as the collection of topological spaces $G_{r,c}:=\bigcup_{\kappa(x)\geq c}B^g_r(x),$
where $B^g_r(x)\subseteq S$ is the $r$-ball centered at $x\in X$ with respect to geodesic distance.

In practice, we approximate geodesic distances by graph distances on the triangulation of the surface, which serve as a computationally efficient proxy for the true geodesic distance; see \SIref{SI:sec:bifiltrations} for details.

The homology group $H_p(G_{r_i,c_j})$ captures topological features of degree $p$ which are present in the geodesic bifiltration at radius $r_i$ and curvature threshold $c_j$.
We compute MPH of the geodesic bifiltration to generate the collection of homology groups $H_p(G_{r_i,c_j})$. 
Inclusion maps between spaces in the geodesic bifiltration induce maps between homology groups,
which allow MPH to track topological features through the geodesic bifiltration.
Several methods can be used to extract vector representations from MPH.
One such vectorization method is the multiparameter persistence landscape $\lambda^p_k: \mathbb{R} \times \mathbb{R} \to \mathbb{R}$, first introduced in \cite{Vipond2021}.
For each $p$-dimensional topological feature detected in $G_{r,c}$, persistence landscapes assign a `persistence score' at $(r, c)$ equal to the minimum value by which either $r$ or $c$ can change before that feature is no longer present in the bifiltration.
The $k$th landscape level $\lambda^p_k(r, c)$ is then the $k$th largest persistence score of $p$-dimensional topological features in~$G_{r,c}$.
After fixing distance and curvature ranges $R,C\subseteq\mathbb{R}$, 
the integrals $\Lambda(p, k) = \int_{R, C} \lambda_k^p(r, c)\text{d}r\text{d}c$ of each persistence landscape provide a measure of the $k$th largest feature in dimension $p$, where persistence is measured in terms of both bifiltration parameters.

An alternate vectorization is the Hilbert matrix $h^p \in \R^{I\times J}$ \cite{hilbert_matrix}, where  $h^p_{i, j}$ simply counts the number of dimension-$p$ topological features present in $G_{r_i, c_j}$ for a grid $(r_i,c_j)_{i,j=1}^{I,J}\subseteq \R^2$.
See Figure \ref{fig:pipeline} for an example computation of persistence landscapes from an RBC and a Hilbert matrix from a dendritic spine. 
Formal definitions of each vectorization are detailed in the \si, alongside example applications to other RBC morphologies and dendritic spines.

\section{Red Blood Cell Classification}
\label{sec:RBC_results}

\begin{figure*}[th!]
  \includegraphics[width=\linewidth]{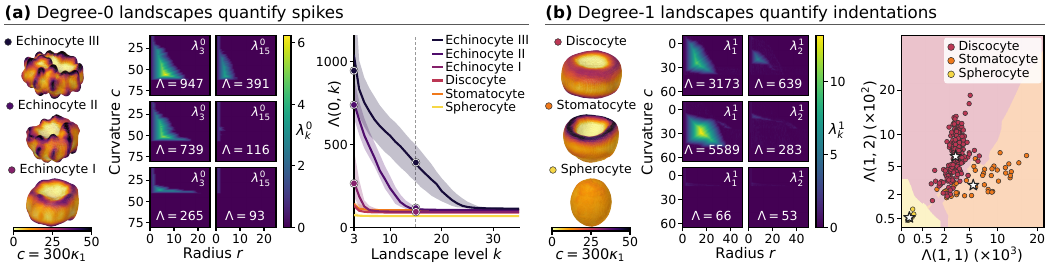}
 \caption{
The geodesic bifiltration captures the surface morphology of RBCs. \textbf{(a):} degree-0 landscapes measure the persistence of spikes on the surface of echinocytes, and the integral curve $\Lambda(0, k)$ distinguishes RBCs with different numbers of spikes. 
The plot of $\Lambda(0, k)$ shows class medians, and interquartile ranges ($25^{\text{th}}-75^{\text{th}}$ percentiles) in the shaded regions.
The markers and dashed lines on the integral plot correspond to the landscapes at levels $k = 3$ and $k = 15$, which are plotted for 3 example echinocytes.
\textbf{(b):} degree-1 landscapes measure the persistence of loops on the surfaces of discocytes, stomatocytes and spherocytes. 
The integrals $\Lambda(1, 1)$ and $\Lambda(1, 2)$ are plotted and colored according to their RBC type.
The background of the plot is colored according to the RBC type of the nearest RBCs. 
The starred points correspond to the landscapes that are plotted for the 3 example non-echinocyte RBCs. 
}
\label{fig:rbc_classifier}
\end{figure*}
We seek topologically derived statistics which distinguish red blood cells on the SDE spectrum. 
To construct the geodesic bifiltration, we compute an approximate version of the \textit{maximum curvature} $\kappa_1$ on each RBC mesh, which measures the largest extent to which the surface mesh bends away from an outward pointing normal vector at each point.
Curvature types and approximation are discussed in \SIref{SI:sec:curvature}.
We use persistence landscapes $\lambda^p_k$ (and their integrals) in dimensions $p=0, 1$ to distinguish each RBC type.

Spikes on the surface of RBCs are represented as connected components in $G_{r, c}$.
Therefore, dimension $0$ landscapes $\lambda^0_k$ quantify the ranges of curvature and geodesic radius values for which spikes are present in the bifiltration.
We exclude the landscapes $\lambda^0_k$ for $k=1$ and $k=2$ from our analysis, since each RBC has at least one connected component in the geodesic bifiltration (and the two ridges in the discocytes give two connected components). 
The landscapes $\lambda^0_k$ for $k \geq 3$ therefore quantify the morphology and the total number of surface spikes.

Figure \ref{fig:rbc_classifier}(a) shows two landscapes, $\lambda^0_3$ and $\lambda^0_{15}$, which distinguish one example of each echinocyte type. 
Echinocytes III and II have sharp and pointed spikes which contain a wide range of curvature values, while echinocytes I have shallower spikes containing a smaller range of curvature values. 
The landscape $\lambda^0_3$ is therefore positive for a large range of curvature values for echinocytes III and II, and a smaller range of curvature values for echinocytes I. 
Spikes are more closely packed together on the surface of the echinocyte III, so connected components in the bifiltration are separated for a smaller range of geodesic radii when compared to those on the echinocytes I.
As such, the landscape $\lambda^0_3$ for the echinocyte III is positive for a smaller range of radius values than for the echinocyte I. 
Since the echinocyte III has many more spikes than the others, its landscape $\lambda^0_{15}$ has a positive integral, while the others' have reached a baseline noise level. 

The integrals $\Lambda(0, k)$ quantify the persistence of the $k$th most persistent connected component in the bifiltration, where persistence is measured in terms of the two bifiltration parameters.
Since echinocytes III have many spikes, their integrals $\Lambda(0, k)$ are positive for more levels $k$ than for the echinocytes II and I, as shown in the curve plotted in Figure \ref{fig:rbc_classifier}(a). 
The other RBC types---spherocytes, stomatocytes, and discocytes---have no spikes, so their dimension $p=0$ landscape integrals are at a baseline noise level close to $0$ for $k\geq 3$. 

Circular ridges of positive curvature which surround concave indentations are represented as loops in the geodesic bifiltration.
The dimension $1$ landscapes $\lambda^1_k$ for $k=1$ and $k=2$ quantify the two most persistent such loops, where persistence is again measured in terms of the curvature and radius parameters.
Figure \ref{fig:rbc_classifier}(b) shows landscapes $\lambda^1_1$ and $\lambda^1_2$ as well as the integrals $\Lambda(1, 1)$ and $\Lambda(1, 2)$ for three example non-echinocytes.
The discocyte has two distinct loops in regions of medium positive curvature, which are connected by a small geodesic distance. 
The stomatocyte has one loop in a region of large positive curvature. 
Hence, discocytes have moderate integrals $\Lambda(1, 1)$ and $\Lambda(1, 2)$, while stomatocytes have a large integral $\Lambda(1, 1)$ and small integral $\Lambda(1, 2)$. 
The integrals of the dimension $1$ landscapes demonstrate variation within the discocyte and stomatocyte classes, while both integrals are close to zero for all spherocytes, since these RBCs have no persistent loops.

Together, the four landscape integrals $\Lambda(0, 3)$, $\Lambda(0, 15)$, $\Lambda(1, 1)$ and $\Lambda(1, 2)$ provide topological statistics which distinguish RBC types. 
To verify this, we split the RBC dataset 70:30 into training and test data, and use a simple nearest-neighbors model to predict the SDE type of the test data.
We note that scaling the integrals is important for such classification tasks, since loops and spikes occupy different ranges in bifiltration parameter space.
We choose a logarithmic scaling followed by standardization, with which the nearest-neighbors model achieves an accuracy of 92.2\%
on the test data.
See the \si \ for more detail on this computation, as well as full persistence landscape plots for each RBC type and a comparison of the classification provided by different curvature types.

\section{Dendritic Spine counting}
\label{sec:DS_results}
We use the geodesic bifiltration to count spines on neuronal dendrites. 
To do so, we compute an approximation of the \textit{Gaussian product curvature} $\kappa_1 \cdot \kappa_2$ on each dendrite mesh 
and use it to construct the geodesic bifiltration.
Gaussian product curvature is positive on dome-like spine heads, 
zero on cylindrical dendrite shafts and spine necks,
and negative on saddle-like intersections between spine neck and dendrite shaft.
Hence, for high curvature thresholds and small geodesic radii, 
spine heads are represented as separate connected components in the geodesic bifiltration. 
The dimension~$0$ Hilbert matrix counts the number of connected components in different spaces in the bifiltration, 
and we use it to estimate the number of spines on a given dendrite.

We restrict the ranges of geodesic radii and curvature to values where we expect separate spine heads to correspond to different connected components in the geodesic bifiltration,
such as $c=30$ and $r=0.5$ in Fig.~\ref{fig:pipeline}(f).
Namely, we define a `region of interest' (ROI) in parameter space using known or principled measurements of spine morphology. 
The radius range is based on spine head diameter and length of dendritic spines~\cite{rat-spine-length-and-head-size}. 
The minimum radius ensures that any two points on the same spine head are connected, 
and the maximum radius prevents distinct spine heads from being connected.
The curvature range is determined by considering curvature percentiles and an elbow rule.
Heuristically, it is chosen so that for any $c$ in the curvature range, 
every spine head contains at least one point of curvature bigger than~$c$, 
and every point on the dendrite shaft has curvature less than~$c$. 
We refer to \SIref{SI:sec:ds_results} for further details. 

Within the region of interest, each radius-curvature parameter pair $(r_i,c_j)$ generates a different space $G_{r_i,c_j}$, with a different number of connected components $h^0_{i, j}$.
However, no single parameter pair will accurately represent all spine heads as separate connected components.
Since neuronal dendrites possess spines of varying size, shape, and spatial distribution, connected components gradually appear and merge within the bifiltration as $r$ and $c$ are varied.  
We therefore compute a distribution of spine count estimates which uses all entries within the Hilbert matrix (restricted to the ROI).

Let $N$ be the number of connected components in $G_{r_i,c_j}$ for uniformly random $(r_i,c_j)$ on the grid of our ROI.
We propose the \emph{Hilbert-count survival curve} $\HilSurv(\HilSurvParameter)=P(N\geq \HilSurvParameter)$
as the proportion of parameter pairs in the region of interest which generate at least $\HilSurvParameter$ connected components in the bifiltration.
Intuitively, $\HilSurv(\HilSurvParameter)$ assigns a likelihood to the presence of at least $\HilSurvParameter$ spines,
which is induced by a probability distribution on radii and curvature thresholds.
$\HilSurv(\HilSurvParameter)$ therefore describes a distribution of spine count estimates, which accounts for heterogeneity in spine length and curvature.

\begin{figure}[ht]
\includegraphics[width=\columnwidth,height=0.7\textheight,keepaspectratio]{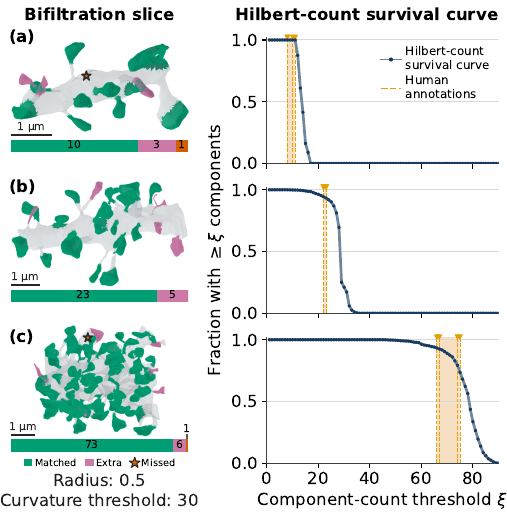}
  \caption{\label{fig:dendritecount} Hilbert-count survival curves provide spine count estimates which incorporate uncertainty of spine morphology.
  \textbf{Left:} Connected components of the geodesic bifiltration are located at spine heads.
  Each slice contains geodesic neighborhoods of points with Gaussian product curvature $\geq30$.  Connected components are green if they contain a spine-synapse annotation, and pink otherwise.
  Spine-synapse annotations which are not contained in any connected component are marked with a star.
  \textbf{Right:} The value at Hilbert threshold $\HilSurvParameter$ shows the fraction of (radius, curvature threshold) pairs in our ROI with at least $\HilSurvParameter$ connected components. 
  Four spine-synapse counts from human annotators are shown in orange.}
\end{figure}

Three Hilbert-count survival curves for three different dendrite segments are presented in Figure \ref{fig:dendritecount}.
While each curve reproduces the corresponding human-annotated spine count, it also gives a distribution of spine count estimates that reflects uncertainty in spine classification.
Since the human annotations are restricted to synapse-associated spines \cite{Bartol2015}, the Hilbert-count survival curve can identify additional spine-like protrusions not captured by the manual labels.
This is illustrated in Fig. \ref{fig:dendritecount}(b), where several pink spine-like protrusions were not annotated as synaptic spines, yet they are represented as connected components in the geodesic bifiltration within the region of interest.

\section{Conclusions and Discussion}
\label{sec:discussion}

We have presented a first use case of curvature as a spatial parameter in multiparameter persistent homology, building on the theoretical framework in~\cite{carlsson_theory_2009}.
Our pipeline introduces a novel geodesic bifiltration for biological surfaces, computes multiparameter persistence, and applies interpretable topological summaries to classify red blood cells and count dendritic spines.

The pipeline requires choices of methodological hyperparameters, 
which are specific to the dataset being studied.
The bifiltration, for example, requires a choice of curvature type.
We employed maximum and Gaussian product curvature,
but minimum or mean curvature may be better suited for other applications, 
depending on the type of features being measured. 
A user-defined \textit{principal radius} parameter is required to approximate curvature on a mesh. We discuss curvature computation in \SIref{SI:sec:curvature}.

Each vectorization of MPH also requires hyperparameter choices.
For persistence landscapes, the contribution of each parameter to the two-dimensional landscape depends on the parameters' scaling.
We chose to scale curvature values such that they span a similar range to that of the geodesic radii, to ensure that the contributions of each parameter to the persistence landscape are approximately equal. 
We also note that integrating persistence landscapes is a coarse method of featurization, which obscures 
the location (in parameter space) at which topological features are found.
Integrating different regions of parameter space may provide richer summaries of the topological features they quantify.
Hilbert matrices do not require parameter scaling as a preprocessing step.
However, the definition of the `region of interest' used to compute the Hilbert-count survival curve is dataset-specific.
We discuss hyperparameter choices in more detail in {\ifisarxivversion Appendices~\ref{SI:sec:rbc_results} and~\ref{SI:sec:ds_results}\else \si\fi}.

The pipeline of computing MPH on the geodesic bifiltration and choosing a suitable vectorization for analysis is applicable to other biological structures.
Viruses, fungal spores, and mitochondria, for example, exhibit protrusions and circular ridges on their surface, which could be quantified using MPH.
Topological quantities such as landscape integrals and Hilbert-count survival curves provide robust and interpretable summaries of complex surface morphology.
Future work could compare the performance of these summaries to alternative shape descriptor and machine learning methods on three-dimensional mesh benchmarking datasets.

\begin{acknowledgments}
R.A.M., L.R., H.M.B., and H.A.H. are members of the EPSRC International Centre to Centre Collaboration grant EP/Z531224/1, which supported exchanges between Oxford and Dresden researchers.
We thank the Max Planck CSBD ELBE visiting faculty program that supported T.G.F. during his visit at the CSBD.
A.K.A.G. and T.G.F. thank the NIH grant T32 NS007292.
R.A.M. thanks the Kennedy Memorial Trust for funding a visiting fellowship in the CSE lab at the School of Engineering and Applied Sciences (SEAS) at Harvard University.
\end{acknowledgments}

 \section*{Data Availability}
Code to reproduce all results and figures is available at
\url{https://github.com/rmcdomaths/mph_curvature}.
The computation of multiparameter persistence, persistence landscapes and Hilbert matrices is based on the multipers Python package~\cite{multipers}, which makes use of algorithms from \cite{MMA,DelaunayBifiltrations,mpfree, one-criticalify}.
Figure \ref{fig:motivation} was created in BioRender.

\section*{AI Declaration }

The project was conceived by humans in May 2025. 
The manuscript was fully written by humans.
The core code has been implemented by humans with AI assistance in autumn 2025.
The code for plots and figures was generated by AI with human supervision.

\bibliography{biblio}

\end{document}
  \clearpage
  \onecolumngrid
  \appendix
  \renewcommand{\thesubsection}{\thesection.\arabic{subsection}}%
  \begingroup

    \def\maketitle{}%
    \renewcommand{\tableofcontents}{}%
    \renewcommand{\title}[2][]{}%
    \renewcommand{\author}[2][]{}%
    \renewcommand{\affiliation}[2][]{}%
    \renewcommand{\altaffiliation}[2][]{}%
    \renewcommand{\email}[2][]{}%
    \renewcommand{\homepage}[2][]{}%
    \renewcommand{\bibliography}[1]{}%
    \documentclass[
  aps,
  prl,
  reprint,
  onecolumn,
  superscriptaddress
]{revtex4-2}
\setcounter{secnumdepth}{2}
\makeatletter\def\p@subsection{}\makeatother
\renewcommand{\thesection}{S\arabic{section}}
\renewcommand{\thesubsection}{\thesection.\arabic{subsection}}
\renewcommand{\thefigure}{S\arabic{figure}}
\renewcommand{\thetable}{S\arabic{table}}
\renewcommand{\theequation}{S\arabic{equation}}
\usepackage{amsmath, amssymb}
\usepackage{amsthm}
\usepackage{graphicx}
\usepackage{dcolumn}
\usepackage{bm}
\usepackage{xcolor}
\usepackage{tikz-cd}
\usepackage{comment}
\usepackage{booktabs, makecell}
\usepackage{hyperref}
\hypersetup{
  colorlinks=true,
  linkcolor=blue,
  citecolor=blue,
  urlcolor=black
}
\usepackage{dsfont}

\newcommand{\HilSurv}{h_s}
\newcommand{\HilSurvParameter}{\xi}
\newcommand{\one}{\mathbbm{1}}
\newcommand{\N}{\mathbb{N}}
\newcommand{\Z}{\mathbb{Z}}
\newcommand{\R}{\mathbb{R}}
\newcommand{\field}{\mathbb{F}}
\newcommand{\OO}{\mathcal{O}}
\newcommand{\Offset}{\mathcal{O}}
\newcommand{\Cech}{\mathcal{C}}
\newcommand{\Geo}{\mathcal{G}}
\newcommand{\EuDist}{\dist_\mathrm{euc}}
\newcommand{\GeoDist}{\dist_\mathrm{geo}}
\newcommand{\GraphDist}{\dist_\mathrm{gra}}

\newcommand{\microm}{{\textmu}m}
\newcommand{\original}{\textsc{original}}
\newcommand{\smooth}{\textsc{smooth}}
\newcommand{\smoothresized}{\textsc{smooth\_resized}}

\DeclareMathOperator{\Prob}{P}

\DeclareMathOperator{\len}{L}
\DeclareMathOperator{\id}{id}
\DeclareMathOperator{\dist}{\mathnormal{d}}
\DeclareMathOperator{\rk}{rk}

\newcommand{\cse}[1]{\textcolor{red}{\textbf{CSElab:} #1}}
\newcommand{\dendrites}[1]{\textcolor{blue}{\textbf{Brandeis:} #1}}
\newcommand{\robtodo}[1]{\textcolor{orange}{\textbf{RobToDo:} #1}}
\newcommand{\leontodo}[1]{\textcolor{magenta}{\textbf{LeonToDo:} #1}}

\newcommand{\si}{\ifisarxivversion \textit{Appendices}\else\textit{Supplementary Material}\fi}
\newcommand{\indicatorone}{\mathds{1}}

\newcommand{\SIref}[1]{\ifisarxivversion Appendix~\ref{#1}\else the \si\fi}
\newcommand{\secref}[1]{\ifisarxivversion Appendix~\ref{#1}\else Section~\ref{#1}\fi}


\newtheorem{theorem}{Theorem}
\newtheorem{example}[theorem]{Example}
\newtheorem{remark}[theorem]{Remark}
\newtheorem{corollary}[theorem]{Corollary}
\newtheorem{definition}[theorem]{Definition}
\newtheorem{lemma}[theorem]{Lemma}
\newtheorem{proposition}[theorem]{Proposition}

\newif\ifisarxivversion

\makeatletter
\newcommand*{\addFileDependency}[1]{%
  \typeout{(#1)}%
  \@addtofilelist{#1}%
  \IfFileExists{#1}{}{\typeout{No file #1.}}%
}
\makeatother
\usepackage{xr}
\newcommand*{\myexternaldocument}[1]{%
  \externaldocument{#1}%
  \addFileDependency{#1.tex}%
  \addFileDependency{#1.aux}%
}

\myexternaldocument{main}

\begin{document}
\providecommand{\SIname}{\ifisarxivversion Appendix\else \si \fi}

\title{Supplementary Material for: \\Curvature topological data analysis distinguishes morphological transitions in biology}

\author{Robert A. McDonald}
\altaffiliation{These authors contributed equally to this work.}
\affiliation{Mathematical Institute, University of Oxford, Radcliffe Observatory Quarter, Oxford OX2 6GG, United Kingdom}

\author{Leon Renkin}
\altaffiliation{These authors contributed equally to this work.}
\affiliation{Max Planck Institute of Molecular Cell Biology and Genetics, 01307 Dresden, Germany}
\affiliation{Center for Systems Biology Dresden, 01307 Dresden, Germany}
\affiliation{Faculty of Mathematics, Technische Universit{\"a}t Dresden,
  01062 Dresden, Germany}

\author{Abdel Kader A. Geraldo} 
\affiliation{Department of Mathematics, Brandeis University, Waltham, MA 02453, USA}

\author{Lucas Amoudruz} 
\affiliation{School of Engineering and Applied Sciences, Harvard University, Cambridge, MA 02138, USA}

\author{Petros Koumoutsakos} 
\affiliation{School of Engineering and Applied Sciences, Harvard University, Cambridge, MA 02138, USA}

\author{Helen M. Byrne}
\affiliation{Mathematical Institute, University of Oxford, Radcliffe Observatory Quarter, Oxford OX2 6GG, United Kingdom}
\affiliation{Ludwig Institute for Cancer Research, Nuffield Department of Medicine,
University of Oxford, Oxford OX3 7DQ, United Kingdom}

\author{Thomas G. Fai} 
\affiliation{Department of Mathematics, Brandeis University, Waltham, MA 02453, USA}

\author{Heather A. Harrington}
\affiliation{Max Planck Institute of Molecular Cell Biology and Genetics, 01307 Dresden, Germany}
\affiliation{Center for Systems Biology Dresden, 01307 Dresden, Germany}
\affiliation{Faculty of Mathematics, Technische Universit{\"a}t Dresden,
  01062 Dresden, Germany}
\affiliation{Mathematical Institute, University of Oxford, Radcliffe Observatory Quarter, Oxford OX2 6GG, United Kingdom}

\maketitle
\tableofcontents
\clearpage

\section{Overview}

In this \SIname, we provide additional details about the methodology used in the main text{\ifisarxivversion \else \ of \textit{Curvature topological data analysis distinguishes morphological transitions in biology}\fi}.

We review well-known notions of surface curvature and discuss how to approximate curvature on biological surface mesh data in \secref{SI:sec:curvature}.
We plot curvature approximations for four curvature types for different red blood cells and segments of neuronal dendrites.

In \secref{SI:sec:bifiltrations} we present a rigorous introduction to bifiltrations, multiparameter persistent homology (MPH), and the two vectorization methods of MPH we use (the Hilbert matrix and persistence landscapes).
In particular, we give a full definition of the geodesic bifiltration and explain the combinatorial approximation, based on graph distance, that we use in our computations.

\secref{SI:sec:rbc_results} provides additional information on the red blood cell (RBC) classification results presented in the main text.
We show an example geodesic bifiltration and the corresponding persistence landscapes for each RBC type. 
We discuss our choice of each hyperparameter used in our pipeline
and compare different curvature types.

The Hilbert-count survival curve, which approximates the number of spines on a neuronal dendrite, is constructed in \secref{SI:sec:ds_results}.
In particular, we show how to define the region of interest (ROI) in parameter space, which is required to define the Hilbert-count survival curve. 
We present count results for the full dendrite dataset analyzed in this study, giving 28 examples in total.
We also provide a gallery of some examples where our spine count estimate differs from expert annotations and discuss why this happens.
We show that the counts obtained by our novel geodesic bifiltration strongly outperform counting results yielded by standard filtrations based on Euclidean distance.
Additionally, we compare different curvature types and investigate the effects of mesh smoothing and downsampling on the spine counts.

\clearpage

\section{Curvature}
\label{SI:sec:curvature}
\subsection{Types of curvature on surfaces}
There are four standard measures of curvature on surfaces: maximum principal curvature, minimum principal curvature, mean curvature and Gaussian curvature.
We give brief and intuitive descriptions of these curvature types below, and refer the reader to \cite{panozzo2010curvature} and \cite{rbc_curvature} for a more thorough treatment.

Curvatures $\kappa: S \to \R$ may be defined on a surface $S \subseteq \R^3$ which is `smooth', in the sense that a tangent plane may be defined at each point on the surface, which varies differentiably between nearby points. 
To compute curvature, a normal vector, which is orthogonal to the tangent plane, must be defined at each point on the surface.
We adopt the convention that the normal vector points outward from the interior of each RBC or dendritic spine.

At each point, the surface may bend away from the normal vector in some directions and towards it in others. 
The principal curvatures $\kappa_1$ and $\kappa_2$ are called maximum and minimum curvatures respectively, and they measure the maximum and minimum extents to which the surface bends away from the normal vector at each point.
In locally convex regions, the surface bends away from the (outward pointing) normal vector in all directions, meaning that $\kappa_1, \kappa_2 >0$.
In locally concave regions, the surface bends towards the normal vector in all directions, meaning that $\kappa_1, \kappa_2 <0$. 
In saddle-like regions, the surface bends away from the normal in some directions and towards the normal in others, meaning that $\kappa_1>0>\kappa_2$.
On a flat plane, for example, both principal curvatures are zero at every point.
On a sphere, however, the principal curvatures are positive and equal at every point.
The two principal curvatures may be summarized as the mean curvature $(\kappa_1 + \kappa_2)/2$ or the Gaussian product curvature $\kappa_1 \cdot \kappa_2$.

\subsection{Approximating curvature on mesh data}

The RBC and dendrite data are triangulated meshes rather than smooth surfaces.
We therefore compute an approximate analogue of principal curvature at each vertex using the \texttt{libigl} Python package~\cite{libigl}.
Each vertex in the mesh corresponds to a point on the underlying biological surface. 
The \texttt{libigl} package considers all vertices within a predefined `principal radius' \cite{panozzo2010curvature} of this point, and fits a smooth surface to those vertices.
The principal curvatures $\kappa_1$ and $\kappa_2$ of this fitted surface may be computed analytically, and these serve as approximations to the principal curvatures of the underlying surface at that point.
The principal radius parameter is measured in number of edges on the mesh.
A small value of the principal radius parameter results in the approximated curvature being sensitive to noise and local mesh variations.
Larger values of the principal radius give approximations which are more robust with respect to mesh vertex perturbations, but may obscure small-scale geometric features. 
We make a heuristic choice of principal radius for RBC and dendritic spine datasets, which we discuss in \secref{SI:sec:rbc_results} and \secref{SI:sec:ds_results}.

Each of the four curvature types would generate a different geodesic bifiltration on an RBC or dendritic spine mesh.
Figures \ref{SI:fig:rbc_curvature_types} and \ref{SI:fig:ds_curvature_types} show four copies of several RBC and dendritic spine meshes, each colored according to a different curvature type. 

\subsection{Curvature of red blood cells}
\begin{figure}[b]
    \centering
    \includegraphics[width=.65\linewidth]{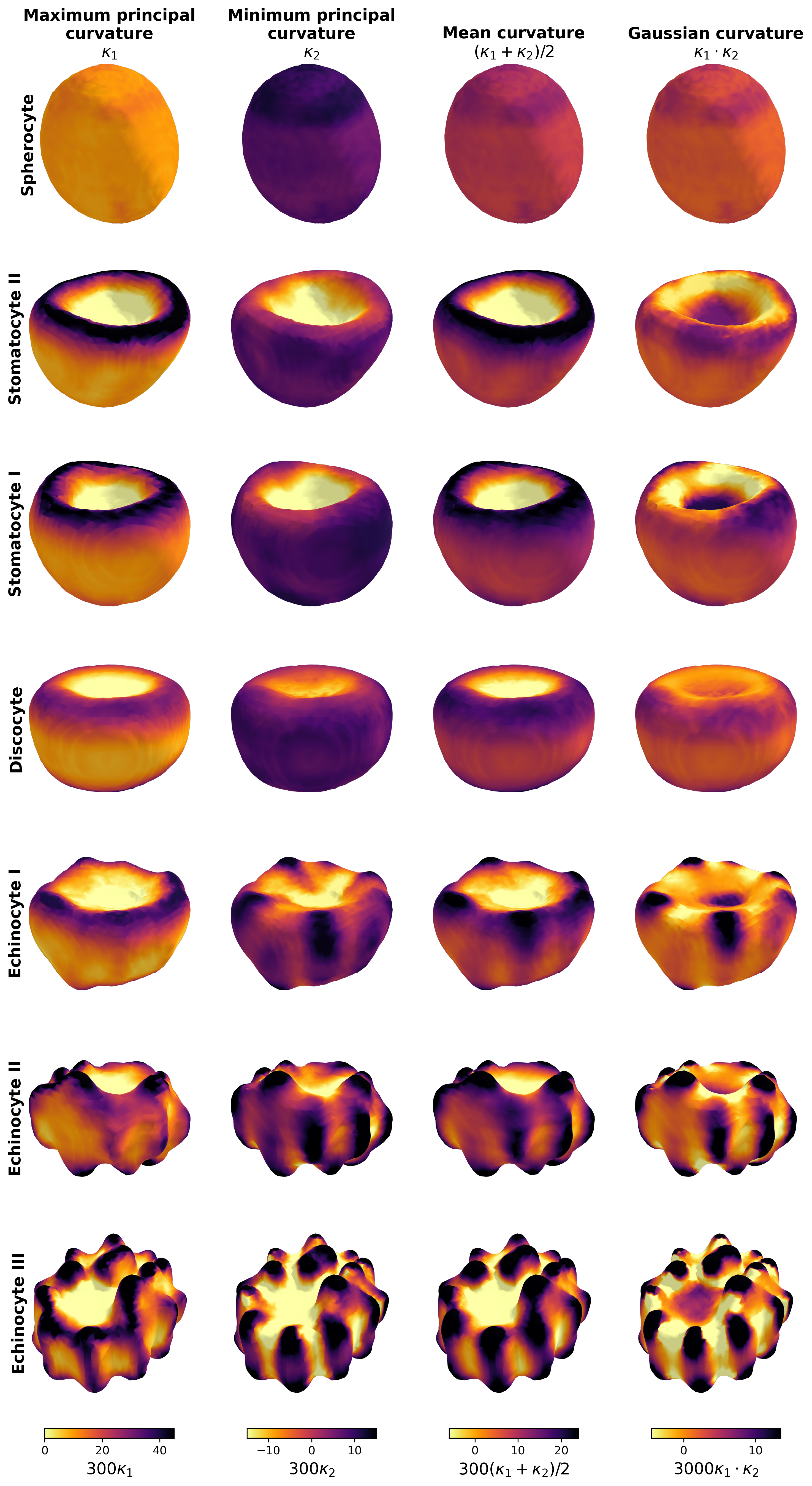}
    \caption{Red blood cells on the SDE pathway, each colored according to one of the four curvature types: maximum $\kappa_1$, minimum $\kappa_2$, mean $(\kappa_1 + \kappa_2)/2$, and Gaussian product $\kappa_1 \cdot \kappa_2$.
}\label{SI:fig:rbc_curvature_types}
\end{figure}

 To choose which curvature type to use when analyzing the RBCs, we consider Figure \ref{SI:fig:rbc_curvature_types}.
We seek a curvature type which will distinguish the characteristic features of each RBC type as topological features in the geodesic bifiltration.
Echinocyte spikes have positive curvature for all curvature types, and any choice of curvature would represent these as connected components in the geodesic bifiltration. 
However, the ridges which surround the concave indentations in the stomatocytes and discocytes are only represented as loops when using either maximum $\kappa_1$ or mean $(\kappa_1 + \kappa_2)/2$ curvature. 
In \secref{SI:sec:rbc_results}, we perform an empirical analysis of the RBC dataset to determine which of these two curvatures provides a stronger classification of SDE type. 
The maximum $\kappa_1$ curvature provides the better classification, which is why it is used in Figure \ref{fig:rbc_classifier} of the main text. 

\clearpage

\subsection{Curvature of dendritic spines}

\begin{figure}[h!]
    \centering
    \includegraphics[width=.65\linewidth]{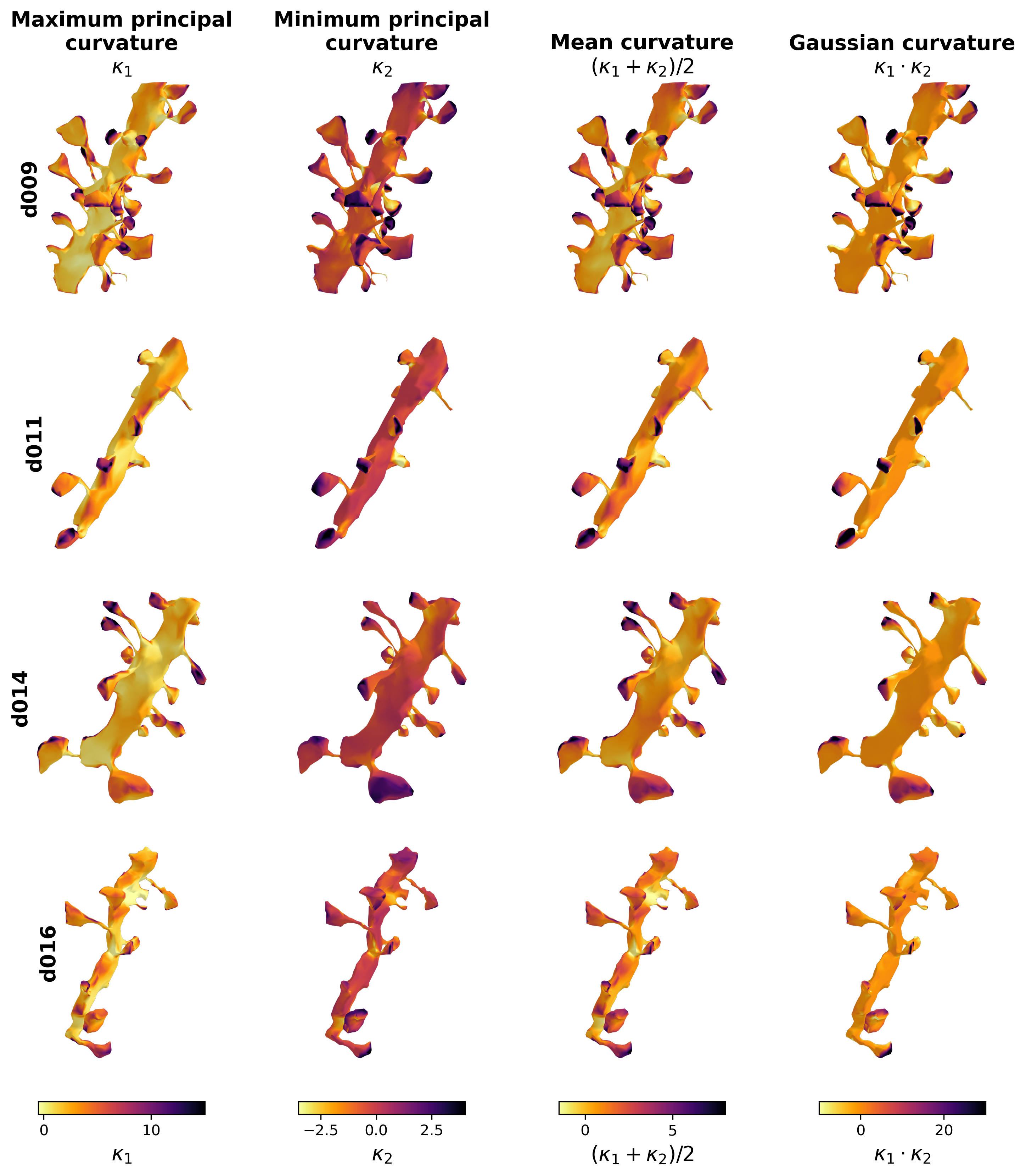}
    \caption{Four dendrite segments, each colored according to one of the four curvature types: maximum $\kappa_1$, minimum $\kappa_2$, mean $(\kappa_1 + \kappa_2)/2$, and Gaussian product $\kappa_1 \cdot \kappa_2$.
    }
    \label{SI:fig:ds_curvature_types}
\end{figure}

To analyze the dendrite datasets, we seek a curvature type which will enable us to count spines.
Gaussian product curvature is positive on dome-like regions ($\kappa_1,\kappa_2>0$), zero on cylindrical regions ($\kappa_2=0$) and negative on saddle-like regions ($\kappa_1>0>\kappa_2$).
On dendritic spines, therefore, Gaussian product curvature will be positive on spine heads, zero on the dendrite shaft and spine necks, and negative at the intersection of spine necks with the dendrite shaft; see Figure~\ref{SI:fig:ds_curvature_types}.
Positive Gaussian product curvature will hence represent points on different spine heads as separate connected components in the geodesic bifiltration, which is why we use it to compute the Hilbert-count survival curves in Figure \ref{fig:dendritecount} of the main text.
We note that the same reasoning holds for minimum $\kappa_2$ curvature, 
making it another suitable choice of curvature type for spine counting. 
\vspace{2em}
\clearpage

\section{Bifiltrations and 2-parameter persistent homology}
\label{SI:sec:bifiltrations}
In the main text, we present the geodesic bifiltration which we use to compute multiparameter persistent homology (MPH) on RBCs and dendrite segments.
Here, we give a formal definition of a bifiltration and show how the geodesic bifiltration compares to the more conventional `Euclidean bifiltration', which is a 2-parameter variant of the offset filtration for level sets.
We also formally define the combinatorial approximation of the geodesic bifiltration based on the graph distance which we use to compute MPH in this work.  
We refer the reader to \cite{Botnan2023} for a more thorough introduction to bifiltrations and multiparameter persistent homology.

\subsection{Euclidean and geodesic bifiltrations}

\begin{definition}[Bifiltrations]
    A \emph{sublevel bifiltration} is a family of topological spaces $X_{s,t}$ for $(s,t)\in \R^2$ 
    such that $X_{s_1,t_1}\subseteq X_{s_2,t_2}$ whenever $s_1\leq s_2$ and $t_1\leq t_2$.
    A sublevel bifiltration of simplicial complexes $K_{\bullet}$ is a family of simplicial complexes $K_{s,t}$ for $(s,t)\in \R^2$ 
    such that $K_{s_1,t_1}\subseteq K_{s_2,t_2}$ whenever $(s_1,t_1)\leq(s_2,t_2)$.

    Similarly, a \emph{superlevel bifiltration} is a family of topological spaces $X_{s,t}$ for $(s,t)\in \R^2$ 
    such that $X_{s_1,t_1}\subseteq X_{s_2,t_2}$ whenever $s_1\leq s_2$ and $t_1\geq t_2$. 
    Superlevel bifiltrations of simplicial complexes are defined analogously.

\end{definition}

A bifiltration, also called a 2-parameter filtration, can be viewed as a 2-parameter grid of increasing topological spaces. 
Diagram \ref{SI:eq:bifiltration} provides an illustration of a general sublevel bifiltration in which the arrows represent inclusion maps between topological spaces.

\begin{equation}
\begin{tikzcd}[column sep=.75em, row sep=1em]
X_{s_0,t_J} \arrow[r, hook]
& \cdots \arrow[r, hook]
& X_{s_i,t_J} \arrow[r, hook]
& \cdots \arrow[r, hook]
& X_{s_I,t_J} \\
\vdots\arrow[u, hook] & & \vdots\arrow[u, hook] & & \vdots\arrow[u, hook] \\
X_{s_0,t_j} \arrow[r, hook] \arrow[u, hook]
& \cdots \arrow[r, hook]
& X_{s_i,t_j} \arrow[r, hook] \arrow[u, hook]
& \cdots \arrow[r, hook]
& X_{s_I,t_j} \arrow[u, hook] \\
\vdots \arrow[u, hook]& & \vdots \arrow[u, hook]& & \vdots\arrow[u, hook] \\
X_{s_0,t_0} \arrow[r, hook] \arrow[u, hook]
& \cdots \arrow[r, hook]
& X_{s_i,t_0} \arrow[r, hook] \arrow[u, hook]
& \cdots \arrow[r, hook]
& X_{s_I,t_0} \arrow[u, hook]
\end{tikzcd}
\label{SI:eq:bifiltration}
\end{equation}

If $X_{s,t}$ is a superlevel bifiltration, then $X_{s,-t}$ is a sublevel bifiltration. 
The study of superlevel and sublevel bifiltrations is thus equivalent.
Literature on multiparameter persistence and software implementations often only use sublevel bifiltrations, and simply refer to them as bifiltrations.

For a metric $\dist$ on a metric space, we denote the $r$-ball at $v$ with respect to $\dist$ by $B_r(v,{\dist})=\{x:d(v,x)\leq r\}$.
We denote the Euclidean distance on $\R^n$ by $\EuDist$.

\begin{definition}[Euclidean bifiltration]\label{def:euclidean-bifilt}
    Let $X\subseteq\R^n$ and $f:X\to \R$ be a function defined on points in $X$.
    The Euclidean sublevel and superlevel bifiltrations of $X$ with respect to $f$ are defined as 
    \[
    E^{\leq f}_{r,c}:=\bigcup_{v\in f^{-1}((-\infty, c])}B_r(v,{\EuDist})\quad \text{ and } 
    \quad E^{\geq f}_{r,c}:=\bigcup_{v\in f^{-1}([c,\infty))}B_r(v,{\EuDist}).
    \]
\end{definition}

The Delaunay bifiltration, which was introduced in~\cite{DelaunayBifiltrations}, is a filtered simplicial complex which has isomorphic persistent homology to the Euclidean bifiltration.
The Delaunay bifiltration is therefore commonly used to enable efficient computation of persistent homology of the Euclidean bifiltration.

\begin{definition}[Geodesic bifiltration]\label{def:geodesic-bifilt}
    Let $S\subseteq\R^3$ be a surface and let $\GeoDist$ be the geodesic distance on $S$.
    Let $X\subseteq S$ and $f:X\to \R$.
    The geodesic sublevel and superlevel bifiltrations of $X$ with respect to $f$ are given by 
    \[
    G^{\leq f}_{r,c}:=\bigcup_{v\in f^{-1}((-\infty, c])}B_r(v,{\GeoDist})\quad \text{ and } 
    \quad G^{\geq f}_{r,c}:=\bigcup_{v\in f^{-1}([c,\infty))}B_r(v,{\GeoDist}).
    \]
\end{definition}

Since the geodesic distance is expensive to compute on a triangulated mesh surface, we instead construct a combinatorial proxy for the true geodesic bifiltration.
Let $K$ be a triangulation of a surface in $\R^3$. 
Denote the set of vertices by $K^{(0)}$, the set of edges by $K^{(1)}$ and the set of triangles by $K^{(2)}$.
We use the shortest-path distance on the $1$-skeleton of $K$ in place of the true geodesic distance of the underlying surface.
Specifically, for vertices $v_1,v_2\in K^{(0)}$, 
we define the \emph{graph-geodesic distance} $\GraphDist(v_1,v_2)$ as the length of the minimal path from $v_1$ to $v_2$ consisting of edges in $K^{(1)}$.
Here, the length of a path refers to the sum of the Euclidean lengths of its edges.
The graph-geodesic distance is a computationally inexpensive and discrete proxy for the geodesic distance on the triangulated surface.

For subsets of vertices $W\subseteq K^{(0)}$ and a vertex $v\in K^{(0)}$, we set $\GraphDist(v,W)=\inf_{v'\in W}\GraphDist(v,v')$, and given an edge $e\in K^{(1)}$, we denote its length by $L(e)$.
These definitions allow us to define our approximation of the geodesic bifiltration.

\begin{definition}[Combinatorial geodesic bifiltration]
    Let $K$ be a triangulation of a surface in $\R^3$ and $f:K^{(0)}\to \R$.
    The \emph{combinatorial geodesic sublevel bifiltration} $K^{\leq f}_{r,c}$ is constructed as follows:
    \begin{enumerate}
        \item For a vertex $v\in K^{(0)}$, $v$ is in $K^{\leq f}_{r,c}$ if and only if $\GraphDist\big(v,f^{-1}\big((-\infty,c]\big)\big)\leq r$.
        \item An edge $e\in K^{(1)}$ with faces $v_1,v_2\in K^{(0)}$ is in $K^{\leq f}_{r,c}$ if and only if $\exists i\in\{1,2\}$ such that $v_i\in K^{\leq f}_{r-\len(e),c}$.
        \item A triangle $t\in K^{(2)}$ is in $K^{\leq f}_{r,c}$ if and only if all its facets $e_1,e_2,e_3\in K^{(1)}$ are in $K^{\leq f}_{r,c}$.
    \end{enumerate}
    The \emph{combinatorial geodesic superlevel bifiltration} $K^{\geq f}_{r,c}$ is constructed analogously, with the only difference being that a vertex $v\in K^{(0)}$ gets added to $K^{\geq f}_{r,c}$ if and only if $\GraphDist\big(v,f^{-1}\big([c,\infty)\big)\big)\leq r$.
\end{definition}

The constructive nature of this definition enables us to utilize a multi-source Dijkstra algorithm \cite{introtoalgorithms} to efficiently compute the combinatorial geodesic bifiltration.
We use the combinatorial geodesic bifiltration as a proxy for the geodesic bifiltration in all our computations. 
We note that the combinatorial geodesic bifiltration is a multicritical filtration (see \cite{Botnan2023} for a definition of multicriticality). 
 
\subsection{Bipersistence modules}

For $s_1,s_2,t_1,t_2\in \R$, we write $(s_1,t_1)\leq(s_2,t_2)$ if $s_1\leq s_2$ and $t_1\leq t_2$.
This yields a partial order on $\R\times\R$.
For the remainder of this section, we fix a field $\field$, and all vector spaces in this section are defined over this field.
The multipers Python package \cite{multipers}, which we utilize to compute multiparameter persistent homology, uses the $2$-element finite field $\field=\field_2$ because $\field_2$ enables efficient algebraic computations. 

\begin{definition}[Persistence modules]\label{def:pers-module}
    A \emph{sublevel bipersistence module} $(V_\bullet,\phi)$, also called a 2-parameter persistence module, consists of a family of finite-dimensional vector spaces $V_{s,t}$ for $(s,t)\in \R^2$ together with maps $\phi((s_1,t_1)\leq(s_2,t_2)):V_{s_1,t_1}\to V_{s_2,t_2}$ for $(s_1,t_1)\leq(s_2,t_2)$ which satisfy
    \begin{enumerate}
        \item $\phi((s,t)\leq(s,t))=\id_{V_{s,t}}$ for $s,t\in \R$
        \item $\phi((s_2,t_2)\leq(s_3,t_3)) \circ \phi((s_1,t_1)\leq(s_2,t_2))= \phi((s_1,t_1)\leq(s_3,t_3))$ for $(s_1,t_1)\leq(s_2,t_2)\leq(s_3,t_3)\in \R^2$.
    \end{enumerate}
\end{definition}

Equivalently, a sublevel persistence module is a functor from the poset category $(\R\times\R,\leq)$ into the category of finite-dimensional vector spaces.
A superlevel persistence module is defined similarly, as a functor from the poset category $(\R\times\R,\leq_{\text{sup}})$ into the category of finite-dimensional vector spaces, where $(s_1,t_1)\leq_{\text{sup}}(s_2,t_2)$ if $s_1\leq s_2$ and $t_1\geq t_2$.
This definition of superlevel persistence module corresponds to Definition~\ref{def:pers-module} with the partial order $\leq_{\text{sup}}$ instead of $\leq$.

The homology functor in degree $p$ assigns to a topological space $X$ a vector space $H_p(X)$ such that $\dim H_p(X)$ is equal to the number of $p$-dimensional topological features in $X$.
Topological features in degree $0$ are connected components, features in degree $1$ are loops, and features in degree $2$ are spherical voids.

Given a sublevel bifiltration $(X_{s,t})_{s,t\in \R}$, we can apply the degree $p$ homology functor to obtain the sublevel bipersistence module $H_p(X_{s,t})$ for $s,t\in \R$. 
The map $\phi((s_1,t_1)\leq(s_2,t_2))$ is given by the map $H_p(X_{s_1,t_1})\to H_p(X_{s_2,t_2})$ induced by the inclusion $X_{s_1,t_1}\hookrightarrow X_{s_2,t_2}$. 
We can visualize the bipersistence module $(H_p(X_\bullet),\phi)$ obtained by this construction as a diagram of vector spaces as in equation \ref{eq:bipersmod}.
Here, the arrows represent the maps given by $\phi$.
A superlevel persistence module can be obtained from a superlevel bifiltration in the same way.
Persistent homology in degree $p$ of a bifiltration refers to this bipersistence module.
Persistent homology of a bifiltration of simplicial complexes is defined analogously.\\

\begin{equation}
\begin{tikzcd}[column sep=.75em, row sep=1em]
H_p(X_{s_0,t_J}) \arrow[r]
& \cdots \arrow[r]
& H_p(X_{s_i,t_J}) \arrow[r]
& \cdots \arrow[r]
& H_p(X_{s_I,t_J}) \\
\vdots\arrow[u] & & \vdots\arrow[u] & & \vdots\arrow[u] \\
H_p(X_{s_0,t_j}) \arrow[r] \arrow[u]
& \cdots \arrow[r]
& H_p(X_{s_i,t_j}) \arrow[r] \arrow[u]
& \cdots \arrow[r]
& H_p(X_{s_I,t_j}) \arrow[u] \\
\vdots \arrow[u]& & \vdots\arrow[u] & & \vdots\arrow[u] \\
H_p(X_{s_0,t_0}) \arrow[r] \arrow[u]
& \cdots \arrow[r]
& H_p(X_{s_i,t_0}) \arrow[r] \arrow[u]
& \cdots \arrow[r]
& H_p(X_{s_I,t_0}) \arrow[u]
\end{tikzcd}
\label{eq:bipersmod}
\end{equation}

\subsection{Vectorizations of bipersistence modules}

In this work, we use two common vectorizations of the bipersistence module.
We denote the dimension of a vector space $V$ by $\dim V$.

\begin{definition}[Hilbert function]
    Let $(V_\bullet,\phi)$ be a sub- or superlevel bipersistence module. 
    The \emph{Hilbert function} $h:\R\times\R\to \R$ is defined as $h^{V_\bullet}(s,t):=\dim V_{s,t}$.
    We obtain a \emph{Hilbert matrix} by evaluating the Hilbert function on a grid.
\end{definition}

If $V_\bullet$ is of the form $H_p(X_\bullet)$ for a bifiltration $X_\bullet$, we write $h^{X,p}(s,t)$, or just $h^{p}(s,t)$ if the bifiltration is clear from context.
In this setting, the Hilbert function simply counts the number of topological features in degree $p$ at every parameter pair.

We note that the Hilbert function is equivariant with respect to rescaling of filtration values.
Namely, let $X_\bullet$ be a sub- or superlevel bifiltration, let $a,b>0$ and define the bifiltration $Y_{s,t}=X_{as,bt}$.
Then for any degree $p$, the Hilbert function of $Y$ is given by
$h^{Y_\bullet,p}(s,t)=h^{X_\bullet,p}(as,bt)$.

The Hilbert function captures the topology of a bifiltration at each fixed parameter pair, 
but it does not track features across the bifiltration.
Persistence landscapes assign a score to each topological feature 
based on the size of the parameter range in the bifiltration for which this feature exists.
To avoid infinite persistence scores and ensure that persistence landscapes are well-defined, 
we restrict our analysis to persistence modules which are the constant vector space $0$ for sufficiently small parameter pairs $(s,t)$.

We call a sublevel persistence module $(V_\bullet,\phi)$ bounded from below if there exists $(s',t')\in \R^2$ such that $V_{s,t}=0$ for all $s\leq s'$ and $t\leq t'$.
We analogously call a superlevel persistence module $(V_\bullet,\phi)$ bounded from below if there exists $(s',t')\in \R^2$ such that $V_{s,t}=0$ for all $s\leq s'$ and $t\geq t'$. 

All persistence modules induced by the Euclidean and geodesic sublevel and superlevel filtrations (Definitions \ref{def:euclidean-bifilt} and \ref{def:geodesic-bifilt}) with respect to $f:X\to\R$ are bounded from below if $f$ is bounded, i.e., $\|f\|_\infty:=\sup_{x\in X}|f(x)|< \infty$.
Indeed, we have $E^{\leq f}_{r,c}=G^{\leq f}_{r,c}=\emptyset$ for all $c< -\|f\|_\infty$, and $E^{\geq f}_{r,c}=G^{\geq f}_{r,c}=\emptyset$ for all $c> \|f\|_\infty$.
It immediately follows that for any homology degree $p$, $H_p(E^{\leq f}_{r,c})=H_p(G^{\leq f}_{r,c})=0$ for all $c< -\|f\|_\infty$, and $H_p(E^{\geq f}_{r,c})=H_p(G^{\geq f}_{r,c})=0$ for all $c> \|f\|_\infty$.

If $X$ is a finite set and $f:X\to \R$, then $f$ is bounded.
In our applications, $X$ is the vertex set of a finite triangulation of a surface and $f:X\to \R$ is a curvature function. 
The Euclidean and geodesic bifiltrations in this setting induce persistence modules which are bounded from below.
We can therefore use persistence landscapes to compute well-defined and finite statistics from RBC and dendrite data.

Denote the rank of a linear map $L$ by $\rk L$.

\begin{definition}[2-parameter persistence landscapes \cite{Vipond2021}]
\label{SI:def:PL}
    For a sublevel bipersistence module $(V_\bullet,\phi)$ which is bounded from below, the $k$th persistence landscape is defined as 
    \[\lambda^{V_\bullet}_k(s,t):=\sup\{h\geq0: \rk\phi((s-h,t-h)\leq(s+h,t+h))\geq k\}.\]
    Symmetrically, for a superlevel bipersistence module $(V_\bullet,\phi)$ which is bounded from below, the $k$th persistence landscape is defined as 
    \[\lambda^{V_\bullet}_k(s,t):=\sup\{h\geq0: \rk\phi((s-h,t+h)\leq(s+h,t-h))\geq k\}.\]
\end{definition}

If $V_\bullet$ is of the form $H_p(X_\bullet)$ for a bifiltration $X_\bullet$, we write $\lambda^{X,p}_k(s,t)$, or just $\lambda^{p}_k(s,t)$ if the filtration is clear from context.
We obtain topological statistics from persistence landscapes by evaluating a fixed number of landscape layers on a grid.
Integrating over a fixed rectangle $I$ yields a real number $\int_I \lambda_k(s, t) \textnormal{d}s\textnormal{d}t$ for each landscape layer $k$. 

The Hilbert function is related to persistence landscapes as follows. 
For finitely presented persistence modules \cite{Botnan2023}, the Hilbert function $h^{V_\bullet}(s,t)$ equals the number of non-zero landscape layers at $(s,t)$, i.e. $h^{V_\bullet}(s,t)=\max\{k:\lambda_k(s,t)\ne 0\}$.
(We note that both the Euclidean and geodesic bifiltrations on finite vertex sets $X$ are finitely generated.)
In particular, persistence landscapes contain strictly more information than the Hilbert function for finitely presented persistence modules. 
The choice of which vectorization to use must be made according to the task being studied. For dendrites, we sought a method of counting dendritic spines, which took into account spines of different sizes and curvature ranges (and hence persistences) so the Hilbert function was most suitable. 
For the RBCs, we wished to quantify loops and spikes of different persistences, therefore persistence landscapes were more appropriate.

\subsection{Stability and scaling of persistence landscapes}

Persistence landscapes are stable with respect to the interleaving of filtrations. 
Specifically, if two sublevel bifiltrations $X_\bullet,Y_\bullet$ are $\epsilon$-interleaved, meaning that $X_{r,s}\subseteq Y_{r+\epsilon,s+\epsilon}\subseteq X_{r+2\epsilon,s+2\epsilon}$ for every $r,s\in \R$, then the persistence modules $H_p(X_\bullet), H_p(Y_\bullet)$ are also $\epsilon$-interleaved \cite{Botnan2023},
and their persistence landscapes satisfy (see \cite{Vipond2021}) \[\|\lambda^{X,p}_k-\lambda^{Y,p}_k\|_\infty=\sup_{s,t\in \R}| \lambda^{X,p}_k(s,t)-\lambda^{Y,p}_k(s,t)|\leq \epsilon.\]
An analogous statement holds for superlevel bifiltrations. 
We note that superlevel bifiltrations $X_\bullet,Y_\bullet$ are $\epsilon$-interleaved if 
$X_{r,s}\subseteq Y_{r+\epsilon,s-\epsilon}\subseteq X_{r+2\epsilon,s-2\epsilon}$ for every $r,s\in \R$.

For the Euclidean bifiltrations with respect to the curvature function $f$, the stability of persistence landscapes ensures that if the vertices in a mesh change positions by at most $\epsilon$ and if their curvature values change by at most $\epsilon$, 
then the persistence landscapes also change by at most $\epsilon$.
More precisely, let $S\subseteq \R^3$ be a surface with triangulation~$T$ built on the finite vertex set $V=\{x_1,\dots ,x_n\}\subseteq\R^3$, and $f:V\to \R$.
Assume that we have a slightly perturbed vertex set $V'=\{y_1,\dots,y_n\}\subseteq\R^3$ such that $\|x_i-y_i\|\leq \epsilon/2$, and that we have the slightly perturbed curvature function $g:V'\to \R$ such that $|f(x_i)-g(y_i)|\leq \epsilon$.
Then the Euclidean sublevel bifiltrations $E_\bullet$ on $V$ and $E'_\bullet$ on $V'$ are $\epsilon$-interleaved, and by the stability of persistence landscapes, their landscapes differ by at most $\epsilon$, i.e., $\|\lambda^{E,p}_k-\lambda^{E',p}_k\|_\infty\leq \epsilon$ for every level $k$ and degree $p$.
The same results hold for the Euclidean superlevel bifiltration. 

The situation is more nuanced for the combinatorial geodesic bifiltration.
Once again, changing the curvature function by at most $\epsilon$ changes the landscapes by at most $\epsilon$.
However, perturbing the vertices by at most $\epsilon$ can change the graph distance between points by more than $\epsilon$.
To formulate stability for the combinatorial geodesic bifiltration, let $S\subseteq \R^3$ be a surface with triangulation $T$ built on the finite vertex set $V=\{x_1,\dots ,x_n\}\subseteq\R^3$, and $f:V\to \R$.
Let $T'$ be the triangulation on the set $V'=\{y_1,\dots,y_n\}\subseteq\R^3$ obtained from $T$ via the map $x_i\mapsto y_i$. 
Assume that the graph distances on $T$ and $T'$ differ by at most $\epsilon$, i.e., $|\GraphDist(x_i,x_j)-\GraphDist(y_i,y_j)|\leq \epsilon$ for every $i,j=1,\dots, n$.
This condition is for example satisfied if $\|x_i-y_i\|\leq \epsilon/2n$ for each $i=1,\dots, n$.
Let $g:V'\to\R$ such that $|f(x_i)-g(y_i)|\leq \epsilon$ for $i=1,\dots, n$.
Then the combinatorial geodesic sublevel bifiltrations $G_\bullet$ on $V$ and $G'_\bullet$ on $V'$ are $\epsilon$-interleaved, where we identify $x_i$ with $y_i$ for the inclusion $G_{r,c}\subseteq G'_{r+\epsilon,c+\epsilon}\subseteq G_{r+2\epsilon,c+2\epsilon}$.
Overall, it follows that $\|\lambda^{G,p}_k-\lambda^{G',p}_k\|_\infty\leq \epsilon$ for every level $k$ and degree $p$.
This stability result holds analogously for the combinatorial geodesic superlevel bifiltration.\\

Unlike the Hilbert matrix, persistence landscapes are not equivariant with respect to rescaling of filtration parameters.
Definition \ref{SI:def:PL} defines the value of a persistence landscape at parameter pair $(s, t)$ as the largest amount either parameter can be changed before the rank of the corresponding map $\phi$ decreases.
To avoid this value being dominated by either parameter, it is often appropriate to scale the parameters $s,t$ so that they span a similar range of values in the bifiltration. 
Scaling of curvature values for RBC and dendrite data is discussed in \secref{SI:sec:rbc_results} and \secref{SI:sec:ds_results}.

\clearpage

\section{Supplementary results: red blood cells}
\label{SI:sec:rbc_results}
In this section, we provide additional details on the results presented in Figure \ref{fig:rbc_classifier} of the main text.
Throughout this work, we use a principal radius value of $8$ to approximate curvature on RBCs (see \secref{SI:sec:curvature} for a discussion of curvature approximation). 
The principal radius should be large enough that the approximated curvature is stable to small defects in the mesh data, but small enough to accurately represent curvature changes between nearby structural features.
The smallest features among RBCs on the SDE pathway are the spikes on the Echinocyte III, on which curvature rapidly changes from positive to negative. 
Visual inspection suggests that these spikes are approximately 16 vertices wide, hence a principal radius of 8 will accurately represent the most curved regions of these spikes.

\subsection{Curvature and radius ranges}

Before computing persistence landscapes and their integrals, we choose the ranges of geodesic radius and curvature values used to construct the bifiltration.
For small values of $r$ and large values of $c$, the space $G_{r, c}$ is a collection of disconnected vertices corresponding to vertices in the mesh data whose curvature is greater than or equal to $c$.
For large values of $r$ and small values of $c$, $G_{r, c}$ is a collection of vertices, edges, and triangles equivalent to the full mesh.
The ranges $[c_{\min} , c_{\max}]$ and $[r_{\min} , r_{\max}]$ must therefore be large enough to represent these two extremes as spaces in the bifiltration, and fine enough to capture topological changes in $G_{r, c}$ for intermediate parameter values. 
For curvature, $c_{\min}$ and $c_{\max}$ are the smallest and largest curvature values observed across all RBC meshes in the dataset.
For geodesic radius, $r_{\min}=0$ and ${r_{\max{}}}$ is the largest `diameter', defined as the largest distance between two points, observed in the dataset.
Table \ref{SI:tab:curvature_scaling} shows these ranges for each RBC type.

We must also choose a scaling to apply to curvature values in each mesh before computing persistence landscapes.

The intuitive definition given in the main text constructs persistence landscapes from `persistence scores' of each topological feature present in the bifiltration.
The persistence score at $(r, c)$ is equal to the minimum value by which either $r$ or $c$ can change before a feature in $G_{r, c}$ is no longer present in the bifiltration.
Since curvature values are much smaller than geodesic radius values, curvature values should be scaled so that they span a range similar to that of the geodesic radii, so that the persistence score is not dominated by the geodesic radius parameter.
To determine the scaling we apply to all RBCs, we consider the observed curvature range and the observed diameters of each cell type, shown in Table \ref{SI:tab:curvature_scaling}.
The Echinocytes III have the largest range of curvature values, since their surfaces contain small concavities and convexities.
Scaling up each curvature type by a factor of \textbf{300} makes the Echinocyte III curvature range approximately equal to its geodesic radius range (which is the largest observed diameter) for all types other than Gaussian product curvature, which requires a factor of \textbf{3000}.

\begin{table}[b]
\centering
\small
\begin{tabular}{lrrcccc}
\toprule
Cell type & $n$ & \makecell{Maximum \\ diameter} & \makecell{$\kappa_1$ \\ min $\to$ max \\ range \\ \textbf{factor}} & \makecell{$\kappa_2$ \\ min
$\to$ max \\ range \\ \textbf{factor}} & \makecell{$(\kappa_1 + \kappa_2)/2$ \\ min $\to$ max \\ range \\ \textbf{factor}} & \makecell{$\kappa_1 \cdot \kappa_2$ \\ min $\to$ max \\ range \\ \textbf{factor}} \\
\midrule
Spherocyte & 93 & 104.6 & \makecell{$0.023 \to 0.057$ \\ 0.034 \\ \textbf{3088}} & \makecell{$0.011 \to 0.043$ \\
0.032 \\ \textbf{3303}} & \makecell{$0.018 \to 0.047$ \\ 0.029 \\ \textbf{3593}} & \makecell{$0.0003 \to 0.0021$ \\
0.0019 \\ \textbf{56458}} \\
\addlinespace
Stomatocyte II & 11 & 84.6 & \makecell{$-0.061 \to 0.189$ \\ 0.250 \\ \textbf{338}} & \makecell{$-0.117 \to
0.042$ \\ 0.158 \\ \textbf{534}} & \makecell{$-0.076 \to 0.098$ \\ 0.174 \\ \textbf{485}} & \makecell{$-0.0023 \to
0.0051$ \\ 0.0073 \\ \textbf{11542}} \\
\addlinespace
Stomatocyte I & 30 & 104.4 & \makecell{$-0.055 \to 0.204$ \\ 0.259 \\ \textbf{404}} & \makecell{$-0.110 \to
0.038$ \\ 0.148 \\ \textbf{706}} & \makecell{$-0.079 \to 0.104$ \\ 0.183 \\ \textbf{570}} & \makecell{$-0.0032 \to
0.0054$ \\ 0.0085 \\ \textbf{12268}} \\
\addlinespace
Discocyte & 176 & 100.1 & \makecell{$-0.044 \to 0.150$ \\ 0.194 \\ \textbf{516}} & \makecell{$-0.089 \to 0.038$ \\
0.128 \\ \textbf{785}} & \makecell{$-0.058 \to 0.084$ \\ 0.141 \\ \textbf{709}} & \makecell{$-0.0021 \to 0.0038$ \\
0.0059 \\ \textbf{17070}} \\
\addlinespace
Echinocyte I & 46 & 108.4 & \makecell{$-0.029 \to 0.178$ \\ 0.207 \\ \textbf{524}} & \makecell{$-0.104 \to 0.079$ \\
0.183 \\ \textbf{592}} & \makecell{$-0.055 \to 0.115$ \\ 0.170 \\ \textbf{638}} & \makecell{$-0.0050 \to 0.0107$ \\
0.0157 \\ \textbf{6900}} \\
\addlinespace
Echinocyte II & 77 & 99.8 & \makecell{$-0.035 \to 0.241$ \\ 0.276 \\ \textbf{362}} & \makecell{$-0.114 \to 0.094$ \\
0.208 \\ \textbf{481}} & \makecell{$-0.062 \to 0.142$ \\ 0.204 \\ \textbf{489}} & \makecell{$-0.0070 \to 0.0164$ \\
0.0234 \\ \textbf{4260}} \\
\addlinespace
Echinocyte III & 168 & 106.9 & \makecell{$-0.172 \to 0.233$ \\ 0.406 \\ \textbf{264}} & \makecell{$-0.229 \to 0.096$
\\ 0.325 \\ \textbf{329}} & \makecell{$-0.193 \to 0.150$ \\ 0.343 \\ \textbf{311}} & \makecell{$-0.0095 \to 0.0373$ \\
0.0467 \\ \textbf{2286}} \\
\midrule
\textbf{All SDE} & 601 & 108.4 & \makecell{$-0.172 \to 0.241$ \\ 0.413 \\ \textbf{262}} & \makecell{$-0.229 \to 0.096$ \\
0.325 \\ \textbf{333}} & \makecell{$-0.193 \to 0.150$ \\ 0.343 \\ \textbf{316}} & \makecell{$-0.0095 \to 0.0373$ \\
0.0467 \\ \textbf{2319}} \\
\bottomrule
\end{tabular}
\caption{Curvature ranges and maximum diameter per SDE cell type. \textbf{Factor} = max diameter / curvature range.
A scaling of $300$ is applied to all curvature types in our analysis apart from Gaussian product curvature, which requires a scaling of $3000$.}
\label{SI:tab:curvature_scaling}
\end{table}
\subsection{Persistence landscape computations for each SDE type}

\begin{figure}
    \centering
    \includegraphics[width=\linewidth]{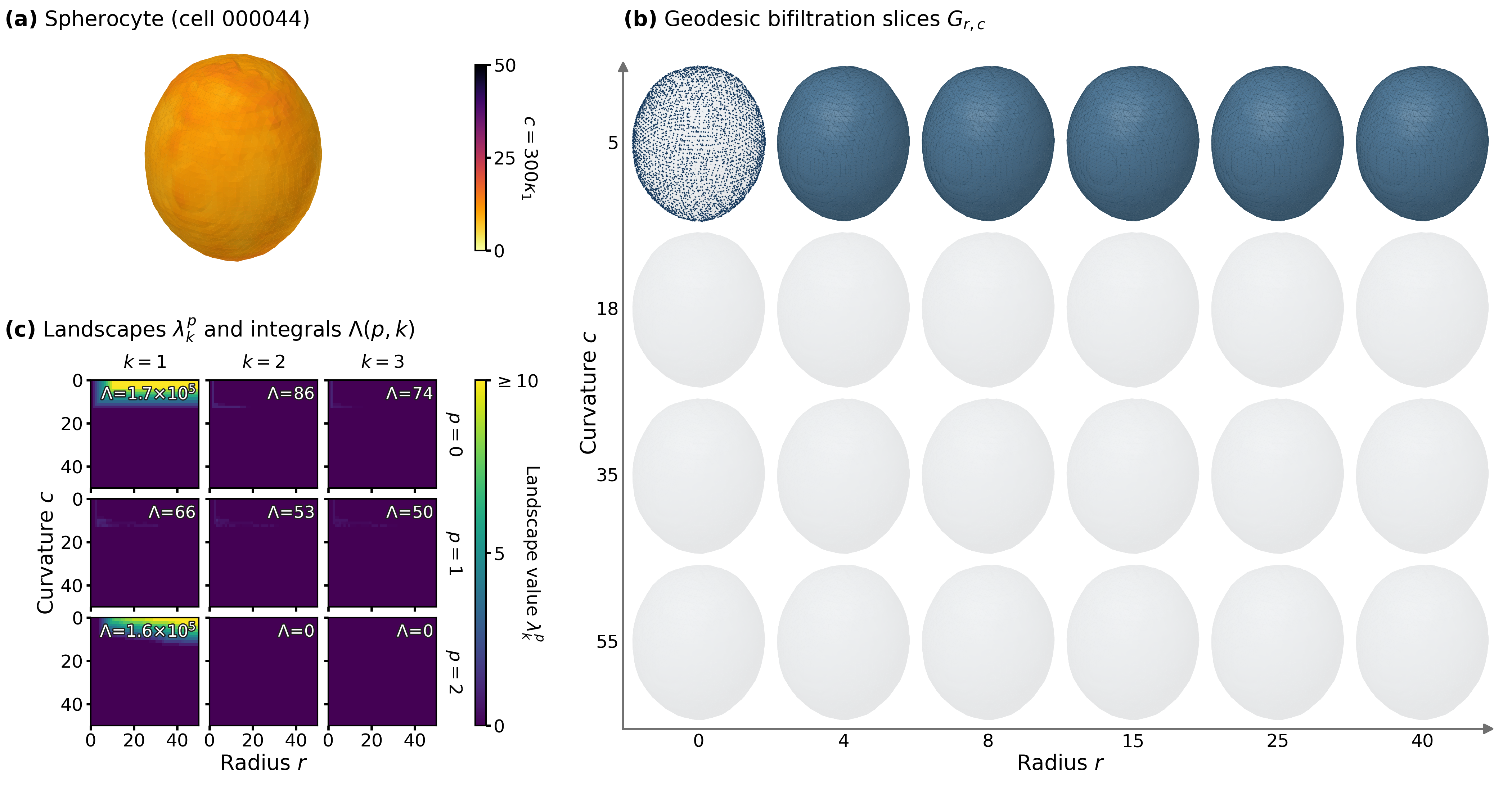}

    \caption{Persistence landscapes for the spherocyte. Since all vertices have approximately equal curvature, all vertices appear in $G_{r, c}$ at a similar value of $c$, and all edges and triangles appear for small $r$. As such, the spherocyte has no persistent features (other than those in $\lambda^0_1$ and $\lambda^2_1$, which are present in all RBCs).}
    \label{SI:fig:landscapes_spherocyte}
    
    \vspace{2em}
    \includegraphics[width=\linewidth]{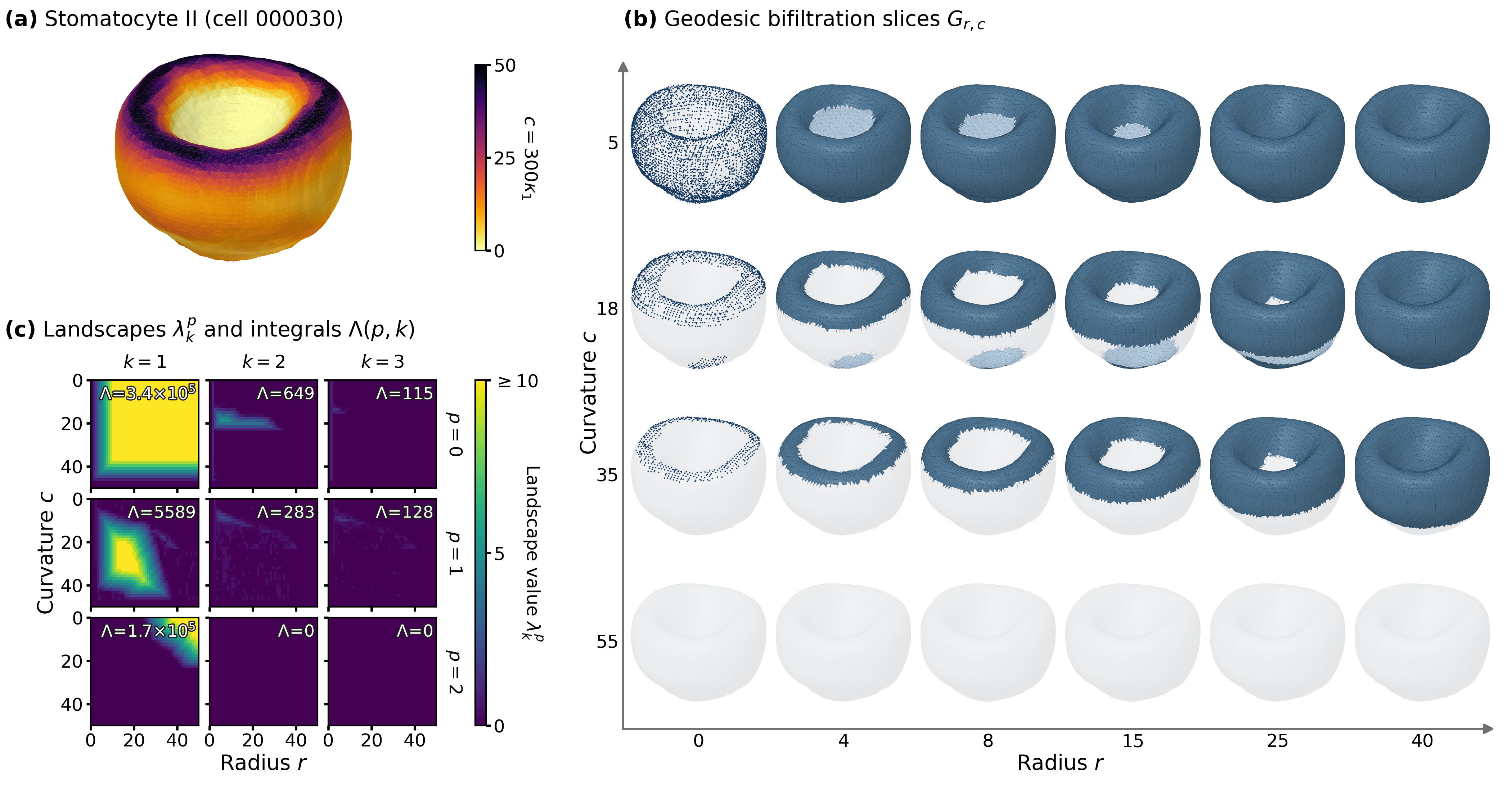}

    \caption{Persistence landscapes for the stomatocyte II. There is a single persistent loop which appears in $G_{r, c}$ for a large range of parameter values $r$ and $c$.
    The persistence of this loop is measured in the landscape $\lambda^1_1$.
    There is also an additional connected component which appears in $G_{r, c}$ for a small range of values $(r, c)$. 
    The persistence of this component is small, and it is measured in the landscape $\lambda^0_2$.
    }
    \label{SI:fig:landscapes_stomatocyte_II}
\end{figure}

\begin{figure}
    \centering
    \includegraphics[width=\linewidth]{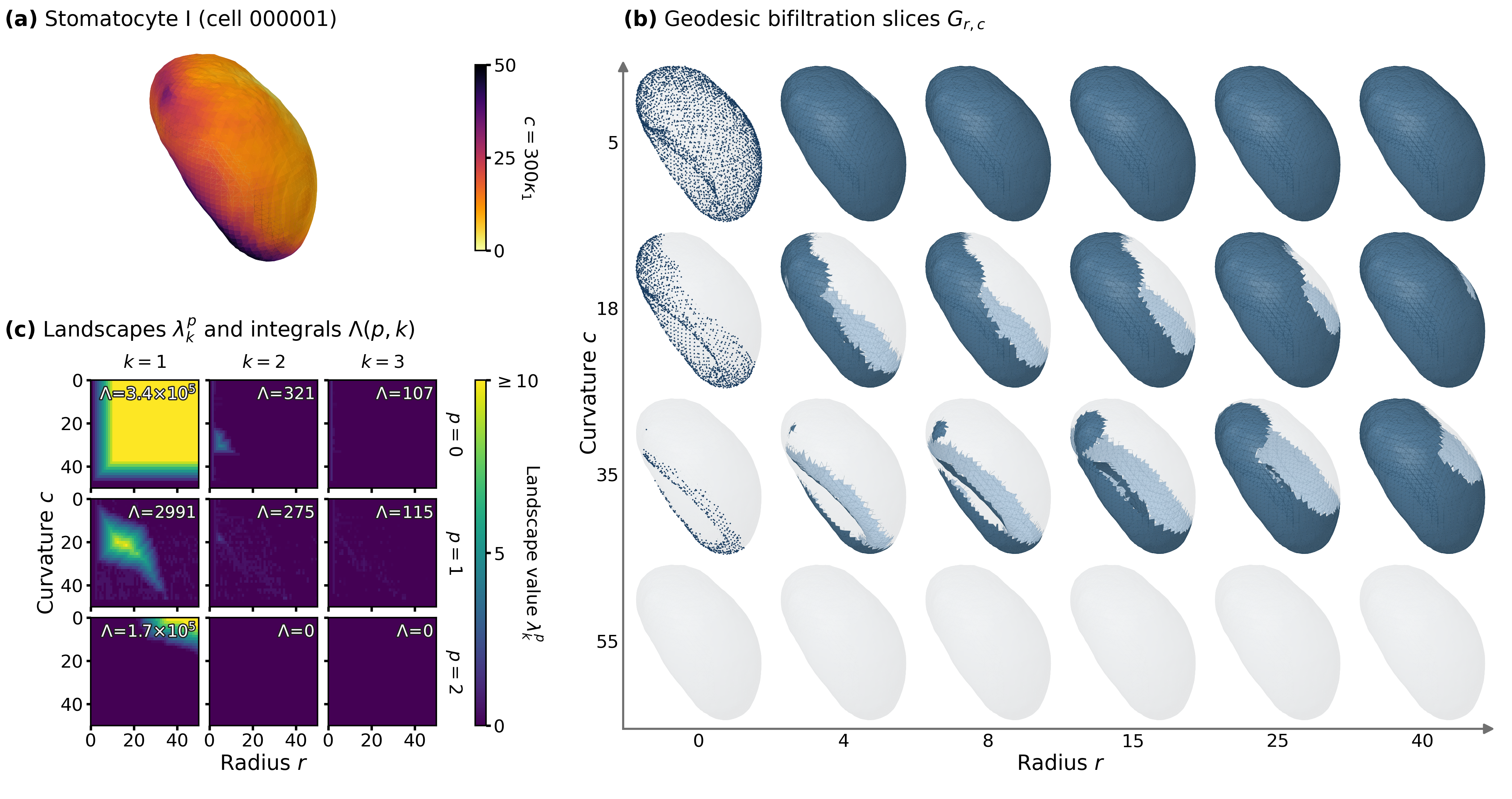}

    \caption{Persistence landscapes for the stomatocyte I. There is a single persistent loop which appears in $G_{r, c}$ for a large range of parameter values $r$ and $c$.
    The persistence of this loop is measured by the landscape $\lambda^1_1$.
    Although the landscape $\lambda^0_2$ has a smaller integral than for the stomatocyte II, this difference is not significant across the dataset, and more data would be needed to distinguish the stomatocytes I and II, which is why we merged them in our analysis in the main text. 
    }    \label{SI:fig:landscapes_stomatocyte_I}
    
    \vspace{2em}
    \includegraphics[width=\linewidth]{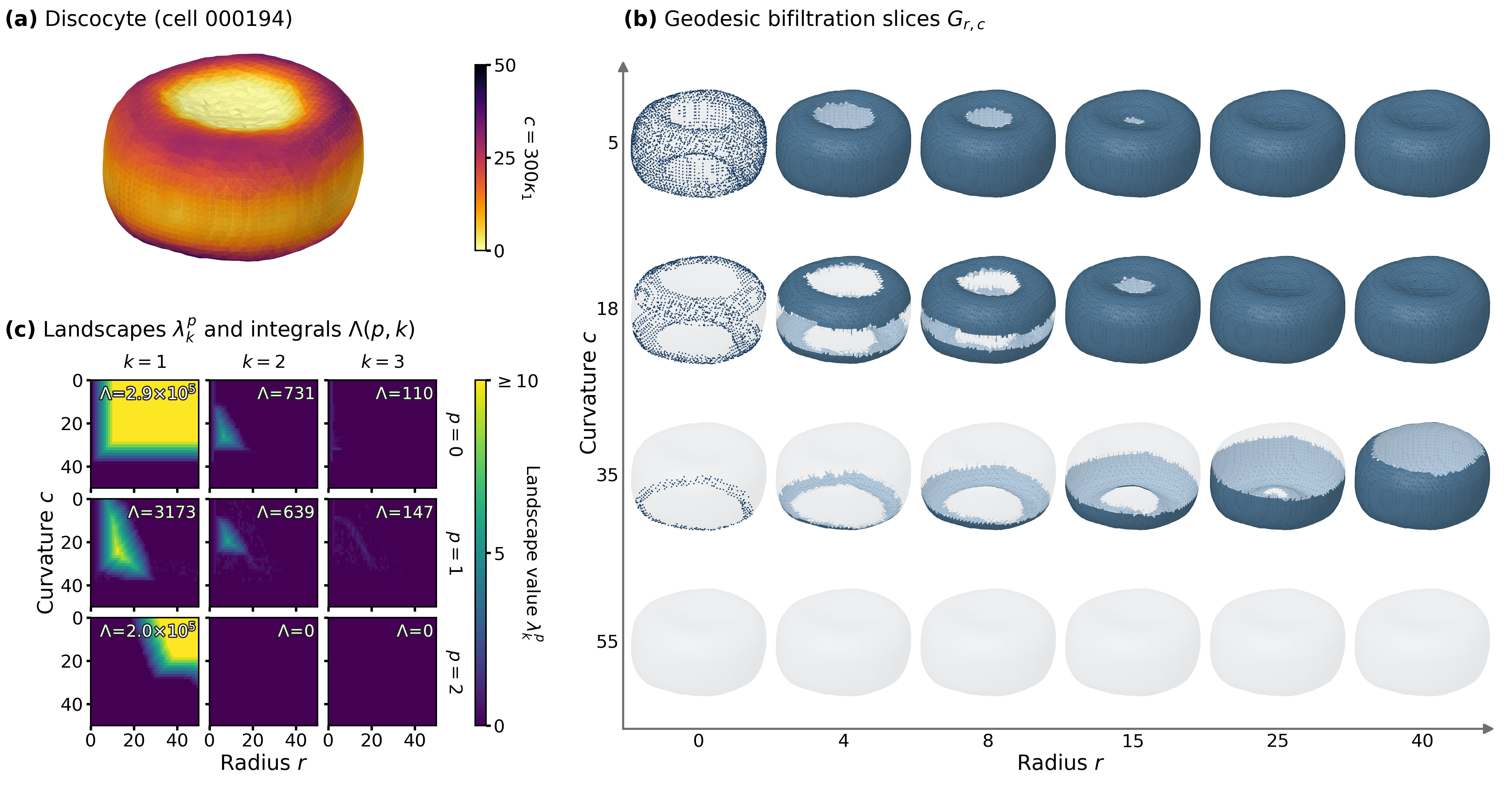}

    \caption{Persistence landscapes for the discocyte. There are two persistent loops which appear in $G_{r, c}$ for different parameter values $r$ and $c$.
    The persistence of these loops is measured by the landscapes $\lambda^1_1$ and $\lambda^1_2$.
    The second loop also appears as an extra connected component in $G_{r, c}$, whose persistence is measured by $\lambda^0_2$. }    \label{SI:fig:landscapes_discocyte}
\end{figure}

\begin{figure}
    \centering
    \includegraphics[width=\linewidth]{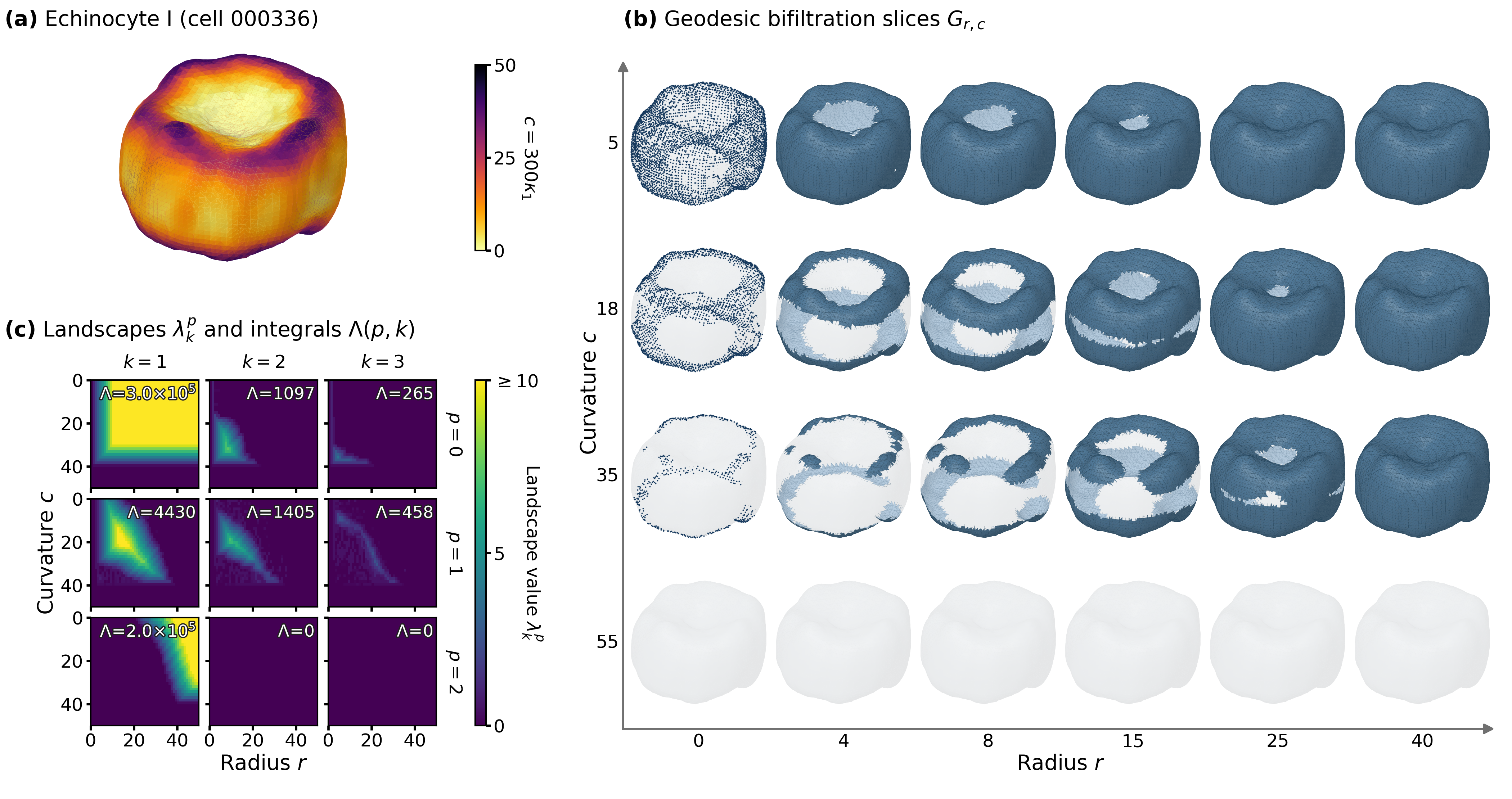}

    \caption{Persistence landscapes for the echinocyte I. There are two persistent loops in the bifiltration, just as there are for the discocyte.
    The parameter values for which these loops are present are measured by the landscapes $\lambda^1_1$ and $\lambda^1_2$.
    The echinocyte I is distinguished from the discocyte by the degree $p=0$ landscapes, which have positive integral for several values of $k\geq 2$, and which represent small spikes on the RBC surface which give connected components in $G_{r, c}$.}    \label{SI:fig:landscapes_echinocyte_I}

    \vspace{.5em}
    \includegraphics[width=\linewidth]{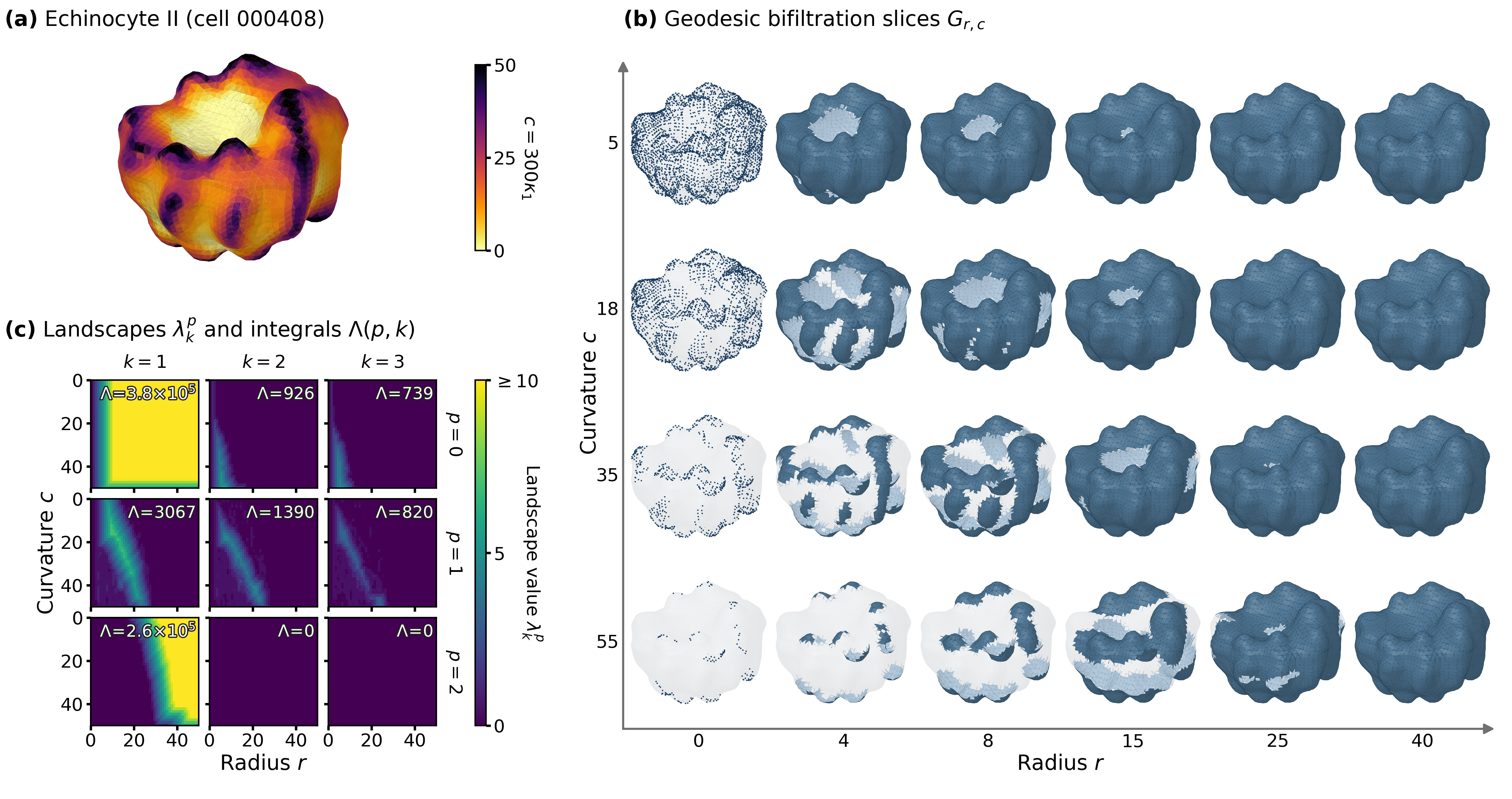}

    \caption{Persistence landscapes for the echinocyte II. 
    The spikes on the surface of this RBC appear as connected components in $G_{r, c}$ for a range of parameter values $r$ and $c$, which are measured in the landscapes $\lambda^0_k$ for $k\geq 2$.
    The echinocyte II still mildly resembles a biconcave disc, and the landscape $\lambda^1_1$ measures the persistence of the horizontal (but spiky) loop going around the equator of the RBC.
    Additionally, several loops form between the spikes for small ranges of parameter values.
    These loops have small persistence, and are measured in the landscapes $\lambda^1_k$ for $k\geq 2$. 
    }    \label{SI:fig:landscapes_echinocyte_II}
\end{figure}

\begin{figure}
    \centering
    \includegraphics[width=\linewidth]{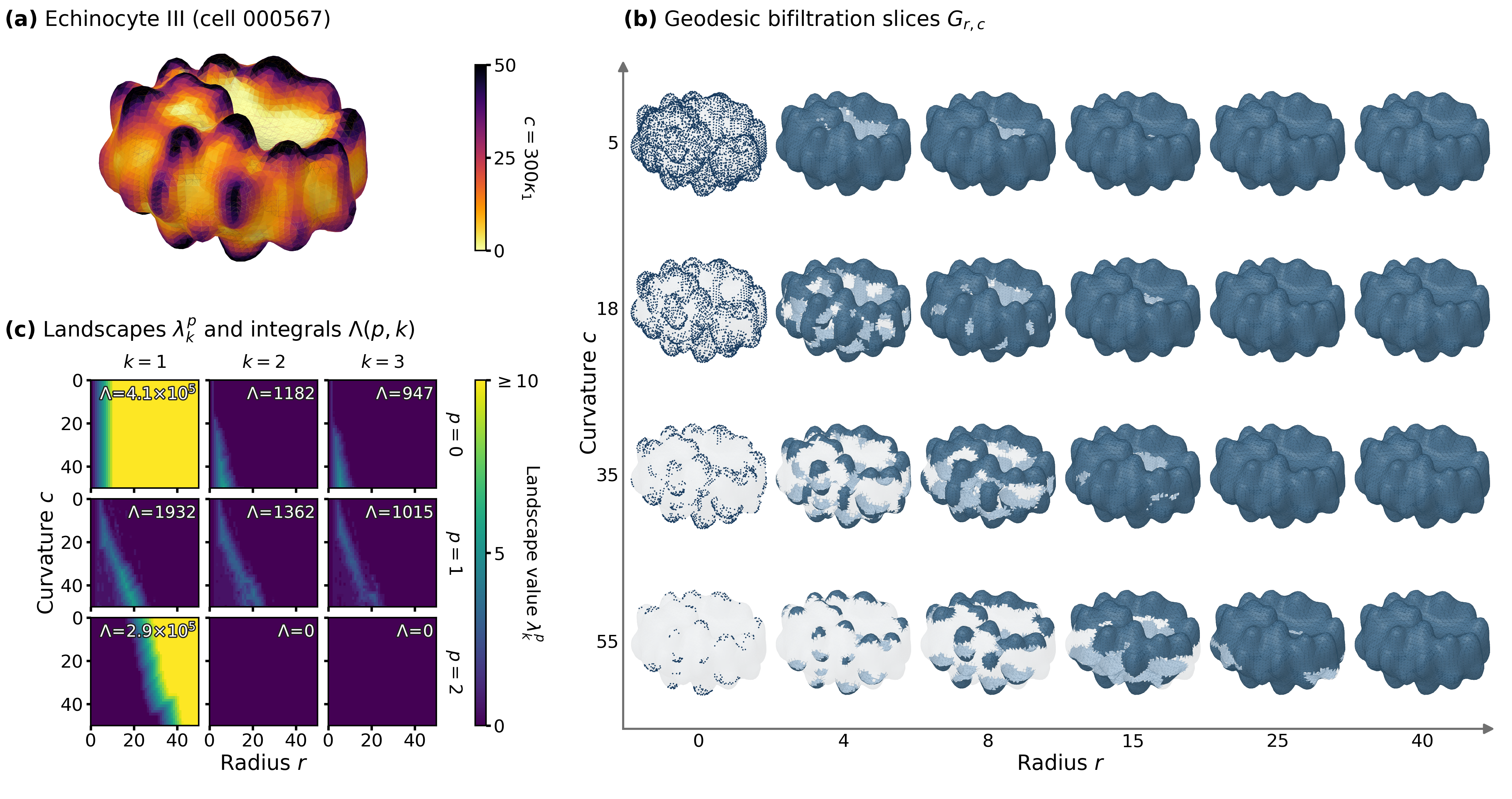}

    \caption{Persistence landscapes for the echinocyte III. 
    The many spikes on the surface of this RBC appear as connected components in $G_{r, c}$ for a range of parameter values $r$ and $c$, which are measured in the landscapes $\lambda^0_k$ for $k\geq 2$.
    The echinocyte III has such a spiked surface that it no longer has the two indentations of the discocyte. 
    However, many small loops form between the spikes for small ranges of parameter values.
    These loops have small persistences, which are measured in the landscapes $\lambda^1_k$ for $k\geq 1$. 
    }     \label{SI:fig:landscapes_echinocyte_III}
\end{figure}

Figure \ref{fig:pipeline} of the main text shows a computation of persistence landscapes for the discocyte RBC. Here, we present persistence landscapes for all RBC types on the SDE pathway to illustrate how they differ for different morphologies. 
Figures \ref{SI:fig:landscapes_spherocyte}--\ref{SI:fig:landscapes_echinocyte_III} show (a): an image of the RBC, (b): the geodesic bifiltration, and (c): the persistence landscapes.
For $r=0$, $G_{r, c}$ is simply the vertices in the mesh with curvature greater than or equal to $c$.
As $r$ is increased, points within a geodesic radius $r$ of these vertices are included in $G_{r, c}$, as well as any connecting edges and triangles.
All cell types have a single persistent feature in dimensions 0 and 2, representing the single connected component and single void present in each RBC.
The landscapes $\lambda^0_k$ for $k\geq2$ and $\lambda^1_k$ for $k\geq1$ distinguish the morphology of different RBCs.
Note that, while we separate the stomatocytes II and I in these figures, we merge these classes when doing our analysis, since these classes have only $11$ and $30$ examples respectively.
\clearpage

\clearpage

\clearpage

\clearpage

\subsection{Comparison of different curvature types}
As discussed in \secref{SI:sec:curvature}, all curvature types distinguish echinocyte spikes as different connected components in the geodesic bifiltration. 
However, only the maximum $\kappa_1$ and mean $(\kappa_1 + \kappa_2)/2$ curvatures represent the ridges surrounding the indentation(s) on the stomatocytes/discocytes as loops in the geodesic bifiltration.
Here, we compare the classification accuracy of the maximum and mean curvature on the RBC dataset.
We also test the classification accuracy of the Euclidean bifiltration defined in \secref{SI:sec:bifiltrations} against the geodesic bifiltration.
As discussed in \secref{SI:sec:bifiltrations}, this more conventional bifiltration construction uses the Euclidean distance rather than geodesic distance. 
In the Euclidean bifiltration, the persistence of loops and components is quantified by their distance apart in space, rather than on the surface $S$.

\begin{figure}[t]
    \centering
    \includegraphics{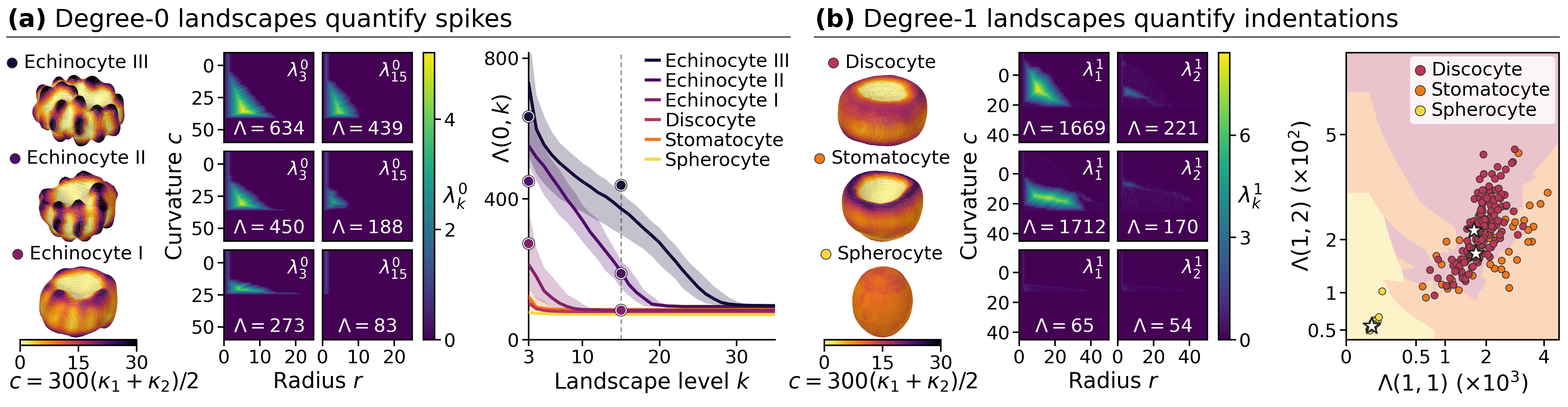}
    \caption{
The geodesic bifiltration captures spikes and indentations on the surface of different RBCs. The methodology for this figure is the same as for Figure \ref{fig:rbc_classifier} of the main text, but with mean curvature used in place of maximum curvature.   
}
    \label{SI:fig:mean_curvature_rbc_classifier}
\end{figure}

First, we repeat the analysis shown in Figure \ref{fig:rbc_classifier} of the main text, with mean curvature used in place of maximum curvature (again using the geodesic bifiltration).
Figure \ref{SI:fig:mean_curvature_rbc_classifier} shows how mean curvature distinguishes RBCs on the SDE spectrum.
Mean curvature provides broadly the same analysis as maximum curvature, except that the two ridges on the discocyte are slightly less easily distinguished, which leads to a poorer distinction between discocytes and stomatocytes in Figure \ref{SI:fig:mean_curvature_rbc_classifier}(b).

\clearpage
Next, we give an empirical analysis of which curvature and distance types provide the best classification of the RBC dataset.
Specifically, we split the RBC dataset into training/test data using a 70:30 split, and train a simple nearest-neighbors model to learn the relationship between the four landscape integrals $\Lambda(0, 3), \Lambda(0, 15), \Lambda(1, 1)$ and $\Lambda(1, 2)$ and the SDE type.
Since connected components and loops appear in different parameter ranges in the geodesic bifiltration, we must scale these features before using a nearest-neighbors model. 
To do so, we simply take the logarithm of each feature, and then standardize it, by subtracting the mean and then dividing by the standard deviation of that feature in the training dataset. 
We remove 4 RBCs in which we observed meshing artifacts, leaving a total of 597 RBCs for this analysis.
The nearest-neighbors model assigns each test cell the most common SDE type among the training cells whose scaled integrals are closest to its own, with the number of neighbors considered chosen by testing several options on subsets of the training data alone.

Table \ref{SI:tab:superlevel_comparison} shows that maximum $\kappa_1$ curvature using geodesic distance provides the best classification, but that mean curvature and Euclidean distance both provide a similar accuracy.
Since there are only $597$ usable RBCs on the SDE spectrum in the training dataset published in \cite{Simionato2021}, we would only suggest using more 
complex machine learning models, which may achieve higher accuracy, if more training data were available.

\begin{table}[ht]
\centering
\small
\setlength{\tabcolsep}{6pt}
{\normalsize\textbf{Accuracy of the nearest-neighbors model using 4 topological statistics}}\par\vspace{4pt}
\begin{tabular}{l cc}
\toprule
Distance
 & \makecell{Maximum curvature \\ $\kappa_1$}
 & \makecell{Mean curvature \\ $(\kappa_1 + \kappa_2)/2$} \\
\midrule
  Geodesic
   & \makecell{$\mathbf{0.922}$ \\ $\boldsymbol{\pm} \mathbf{0.016}$}
   & \makecell{$0.905$ \\ $\pm 0.018$} \\
\addlinespace
  Euclidean
   & \makecell{$\mathbf{0.917}$ \\ $\boldsymbol{\pm} \mathbf{0.016}$}
   & \makecell{$0.913$ \\ $\pm 0.018$} \\
\bottomrule
\end{tabular}
\caption{Accuracy of a nearest-neighbors model which uses landscape integrals arising from the curvature and distance based bifiltration to classify RBCs on the SDE spectrum. 
The columns give the curvature used for the filtration, the rows give the distance used. 
 Each cell gives the mean accuracy $\pm$ standard deviation on the held-back test data over 200 random 70:30 training/test splits. In each split, the number of neighbors considered was chosen by testing several options on the training data alone. 
 The best accuracy in each row is shown in bold.}
\label{SI:tab:superlevel_comparison}
\end{table}
\clearpage

\section{Supplementary results: dendritic spines}
\label{SI:sec:ds_results}
In this section, we provide additional details on the results presented in Figure \ref{fig:dendritecount} of the main text.
Our method seeks to count spines on dendrite segments using approximations of curvature and geodesic distance computed on their mesh. 
We analyze those dendrite segment meshes presented in \cite{harris_2015} where all four human annotations from~\cite{Bartol2015} report at least one spine, giving us 28 meshes in total.

We approximate curvature on dendritic spine segments using a principal radius of 14 (see \secref{SI:sec:curvature} for a discussion of curvature computation).
The principal radius parameter should be small enough to accurately represent regions of high curvature on the spine segment (which are the spine heads), but be large enough to be stable to small mesh defects on the dendrite shaft.
We chose the principal radius parameter to reflect this.

The expected spine length for male adult rats is $0.69\pm0.29$\microm\ (mean $\pm$ standard deviation (SD)) \cite[page 2290]{rat-spine-length-and-head-size}.
For principal radius $14$, we get an average graph distance diameter of $1.358$\microm\ for the neighborhood considered by the curvature approximation.
Dividing the diameter by $2$ yields an estimate for the average neighborhood radius $1.358/2=0.679$\microm, which is close to the expected spine length $0.69$\microm.
We note that for a point at the tip of a spine head, the graph distance to the dendrite shaft is usually larger than the true length of the spine.
This is because the geodesic distance between points on a curved surface like a spine is larger than the Euclidean distance, and because the graph distance we use in computations is larger still when compared to the true geodesic distance. 
A principal radius of $14$ therefore corresponds to neighborhoods on the dendrite mesh which are smaller than a spine, but larger than bumps and ridges on the dendrite shaft.

\subsection{Region of interest}\label{SI:sec:roi-definition}

\begin{figure}
    \centering
    \includegraphics{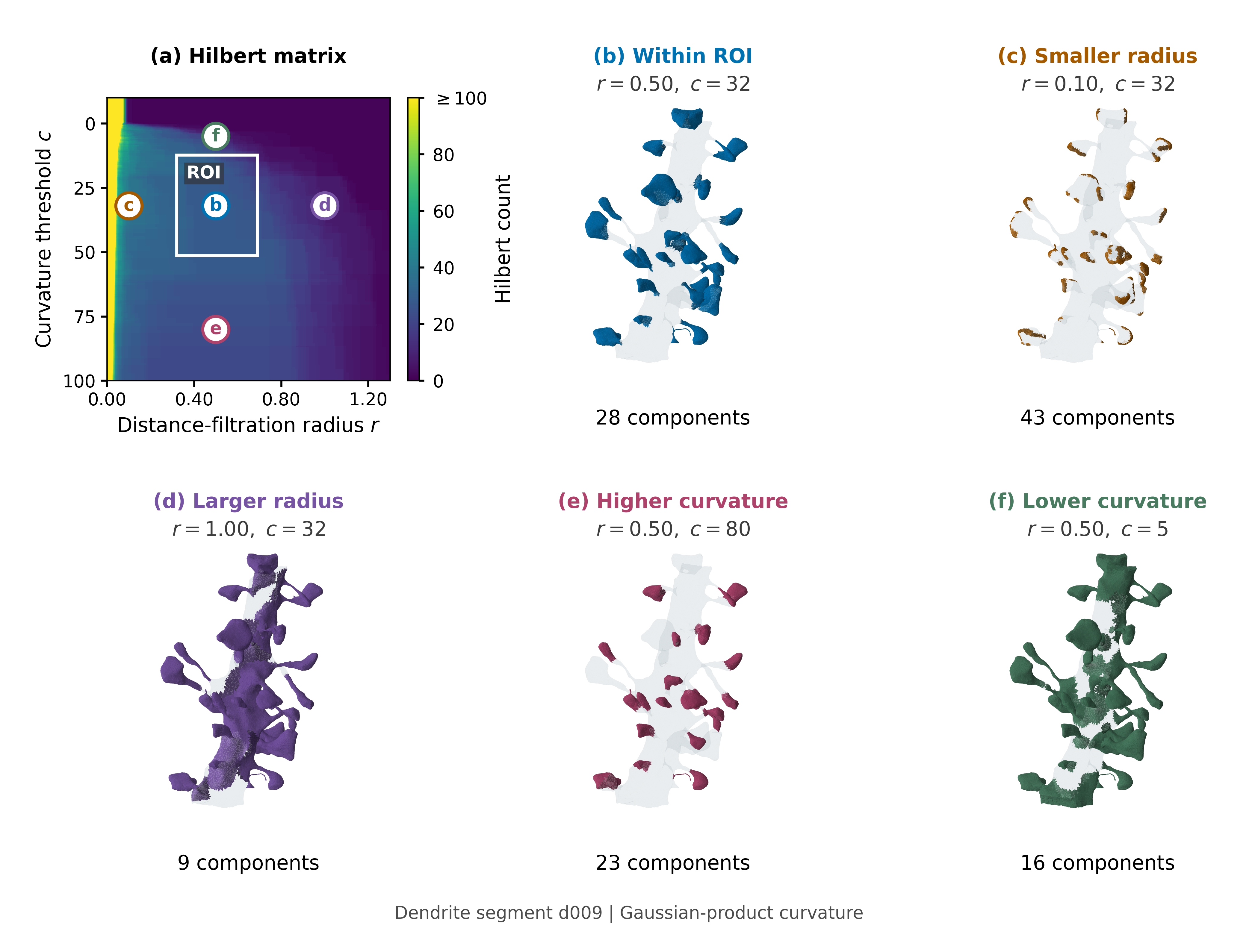}
    \caption{We define a region of interest (ROI) in radius-curvature parameter space within which we expect different connected components in the bifiltration to correspond to different dendritic spines. 
    \textbf{(a)} A Hilbert matrix in degree 0 of the dendrite segment d009.
    \textbf{(b)} The geodesic bifiltration $G_{r,c}$ for radius-curvature pair $(r,c)$ inside the region of interest, for which there is a one-to-one correspondence between connected components and spines.
    \textbf{(c)} If the radius is too small, $G_{r, c}$ contains multiple distinct connected components on the same spine head.
    \textbf{(d)} If the radius is too large, then some distinct spines are connected in $G_{r, c}$.
    \textbf{(e)} If the curvature threshold is too high, then some spines do not contain points of this curvature and thus do not give rise to a connected component in $G_{r, c}$.
    \textbf{(f)} If the curvature threshold is too low, then points on the dendrite shaft get included in $G_{r, c}$ which leads to distinct spines being connected.
    }
    \label{SI:fig:region-of-interest}
\end{figure}

We wish to count dendritic spines by studying the number of connected components in the geodesic bifiltration.
For some values of the parameters $(r, c)$, separate connected components in $G_{r, c}$ correspond to different spine heads in the dendrite. 
However, this is not the case for all radius values $r$ and curvature thresholds $c$, 
see Figure \ref{SI:fig:region-of-interest}.
Indeed, there is no one-to-one correspondence for any single parameter pair $(r, c)$, since spine heads have different lengths and curvature ranges, and they therefore merge at different rates in the geodesic bifiltration.
We therefore define a \textit{region of interest}, henceforth abbreviated as ROI, as the ranges $[c_{\min},c_{\max{}}]$ and $[r_{\min},r_{\max{}}]$ of curvature and geodesic radius values which we expect may distinguish different spine heads in the geodesic bifiltration.
The ROI is used to compute the Hilbert-count survival curve, which provides a probabilistic estimate of the number of spines on the dendrite.
We note that it is better to overestimate this range than underestimate it, since a large range decreases the impact of small perturbations of curvature values and distances on the resulting Hilbert-count survival curve.\\

\textbf{Choosing the geodesic radius range}\\

A radius value $r$ within the ROI should satisfy the following two properties.
Any two points on the same spine head should be a graph distance of less than $2r$ apart, 
and any two points on distinct spine heads should be a graph distance of more than $2r$ apart.
Note that two points in the geodesic bifiltration $G_{r,c}$ are connected if their graph distance is less than or equal to $2r$.
The first condition therefore ensures that every spine head contributes at most one connected component to $G_{r, c}$, while the second condition prevents connected components corresponding to two distinct spine heads from merging in $G_{r, c}$.

To choose the range of geodesic radii which satisfy these two properties, we consider measurements of spine morphology from the literature.
For male adult rats, \cite[page 2290]{rat-spine-length-and-head-size} gives an expected spine head diameter of $0.35\pm0.14$\microm\ (mean $\pm$ standard deviation (SD)).
Using $\text{mean}+2\cdot \text{SD}$, we obtain $0.315=\frac{1}{2}(0.35+2\cdot 0.14)$ as an estimate for the radius of a large spine head.
Rounding up, we choose $r_{\min} = 0.32$\microm\ as the minimum geodesic radius threshold for the ROI.
The threshold $0.32$ means that for any radius $r\geq 0.32$, there is at most one connected component per spine head in $G_{r, c}$.
Figure \ref{SI:fig:region-of-interest}(c) shows an example of what happens when $r$ is chosen to be smaller than this value.
The expected spine length of male adult rats is $0.69\pm0.29$\microm\ \cite[page 2290]{rat-spine-length-and-head-size}. 
We thus set $r_{\max{}}=0.69$\microm\ as the upper limit for the radius range of the ROI to prevent points on distinct spine heads from being connected as in Figure~\ref{SI:fig:region-of-interest}(d). 
The threshold $0.69$ aims to ensure that, for $r\leq 0.69$, every spine head containing a point of curvature above $c$ contributes at least one connected component to $G_{r,c}$.
We once again note that the graph distance from a point on a spine head to the dendrite shaft is larger than the spine length, meaning that even separate spines of below the average length of $0.69$ tend to be disconnected at $r=0.69$.\\
\clearpage

\textbf{Choosing the curvature range}\\

\begin{figure}[h]
    \centering
    \includegraphics{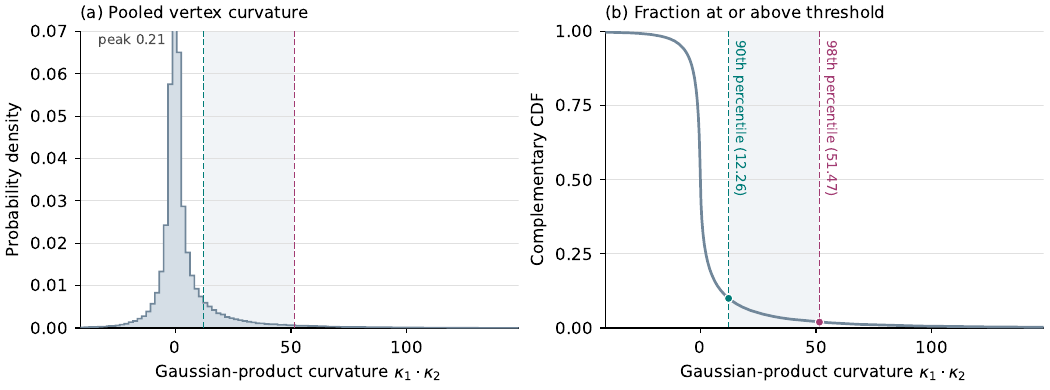}
    \caption{
    Curvature percentiles are used to determine the curvature threshold range in the ROI. 
    The curve shows the proportion of mesh vertices with Gaussian-product curvature at or above each threshold, pooled across the 28 dendrite segment meshes (324,741 vertices overall).
    Dashed lines mark the 90th and 98th percentiles, corresponding to curvature thresholds 12.26 and 51.47, respectively.
    }
    \label{SI:fig:curvature-percentiles}
\end{figure}

A curvature value $c$ within the ROI should satisfy the following two properties. 
Every spine head should contain at least one point of curvature greater than or equal to $c$, and all points of curvature greater than or equal to $c$ should be located on spine heads.
We determine a range of suitable curvature thresholds~$c$ using percentiles of the curvature values in our dataset of 28 dendrite segment meshes.
We assume that the majority of vertices in each mesh are on the dendrite shaft or on spine necks, and hence have Gaussian product curvature close to zero.
Vertices with high curvature are on spine heads and are few in number.
We expect these properties to give rise to two regions in the cumulative distribution of curvature values---one corresponding to points on spine heads, and one corresponding to points not on spine heads.
Indeed, we observe the complementary cumulative distribution function in Figure~\ref{SI:fig:curvature-percentiles} flattening significantly at around the $90^{\text{th}}$ percentile.
We therefore choose the $90^{\text{th}}$ curvature percentile, which corresponds to a curvature value of $12.26$ as the lower bound $c_{\min}$ of the ROI.
We note that changing the lower bound $c_{\min}=12.26$ only leads to very small changes in the resulting Hilbert-count survival curves, as discussed in \secref{SI:sec:roi-sensitivity}.

We choose the upper bound $c_{\max{}}$ of the ROI to satisfy the property that each spine head has at least one point of curvature equal to or larger than that threshold.
A principled way of choosing this upper bound would be to look at the segmentation of a subset of spines, determine the maximal curvature value on each spine, and then choose a low percentile of the maximal spine curvature values as $c_{\max{}}$.
For example, choosing the $5^{\text{th}}$ percentile would provide an upper bound where $95\%$ of spines contain at least one point with a curvature value above this threshold. 
However, such a segmentation would already provide an estimate of spine count, which is what we are trying to approximate using multiparameter persistence.
Hence, to avoid circularity, we do not use the spine segmentation from \cite{Bartol2015}.
Instead, we choose the $98^{\text{th}}$ curvature percentile among the dataset of 28 dendrite segments, yielding an absolute curvature value of $c_{\max{}}=51.47$.
This choice is heuristic and based on visual inspection of curvature values on spine heads.
However, we note again that changing the upper bound on curvature thresholds in the ROI only leads to small changes in the Hilbert-count survival curve---see \secref{SI:sec:roi-sensitivity}. 

We conclude this subsection by noting that the choice of ROI is dataset specific. 
The expected spine measurements from \cite{rat-spine-length-and-head-size}, used to derive radius bounds in the ROI, are specific to neurons of male adult rats.
Different datasets with different spine densities,
or different densities of points on different regions of meshes, can drastically change which range of curvature percentiles correspond to points on spine heads.
We therefore suggest repeating this analysis when our method is applied to other datasets.

\subsection{Hilbert matrix computations for two dendrite segments}
\begin{figure}
    \centering
    \includegraphics[width=\linewidth]{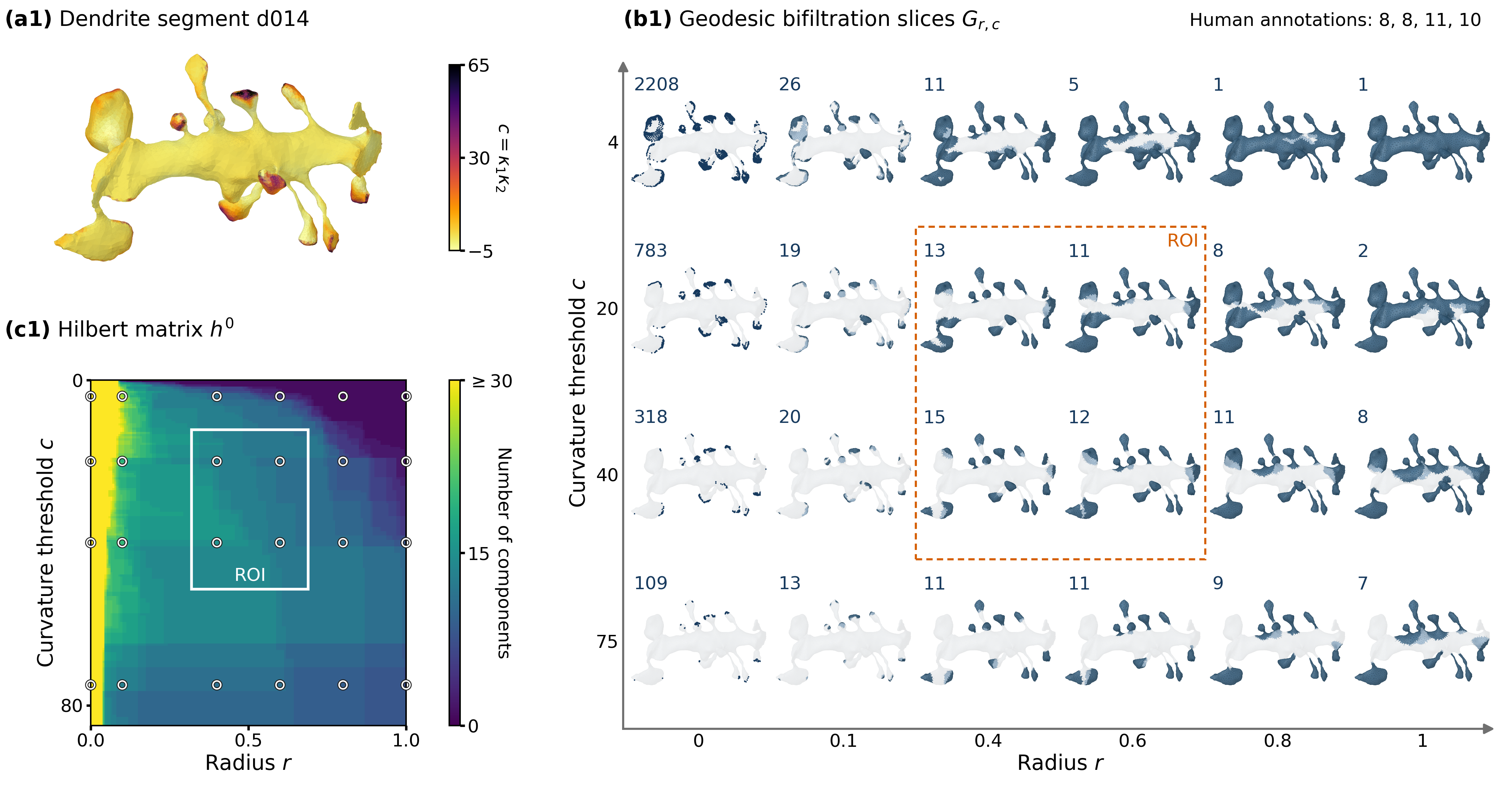}
    \par
    \vspace{0.9cm}
    \includegraphics[width=\linewidth]{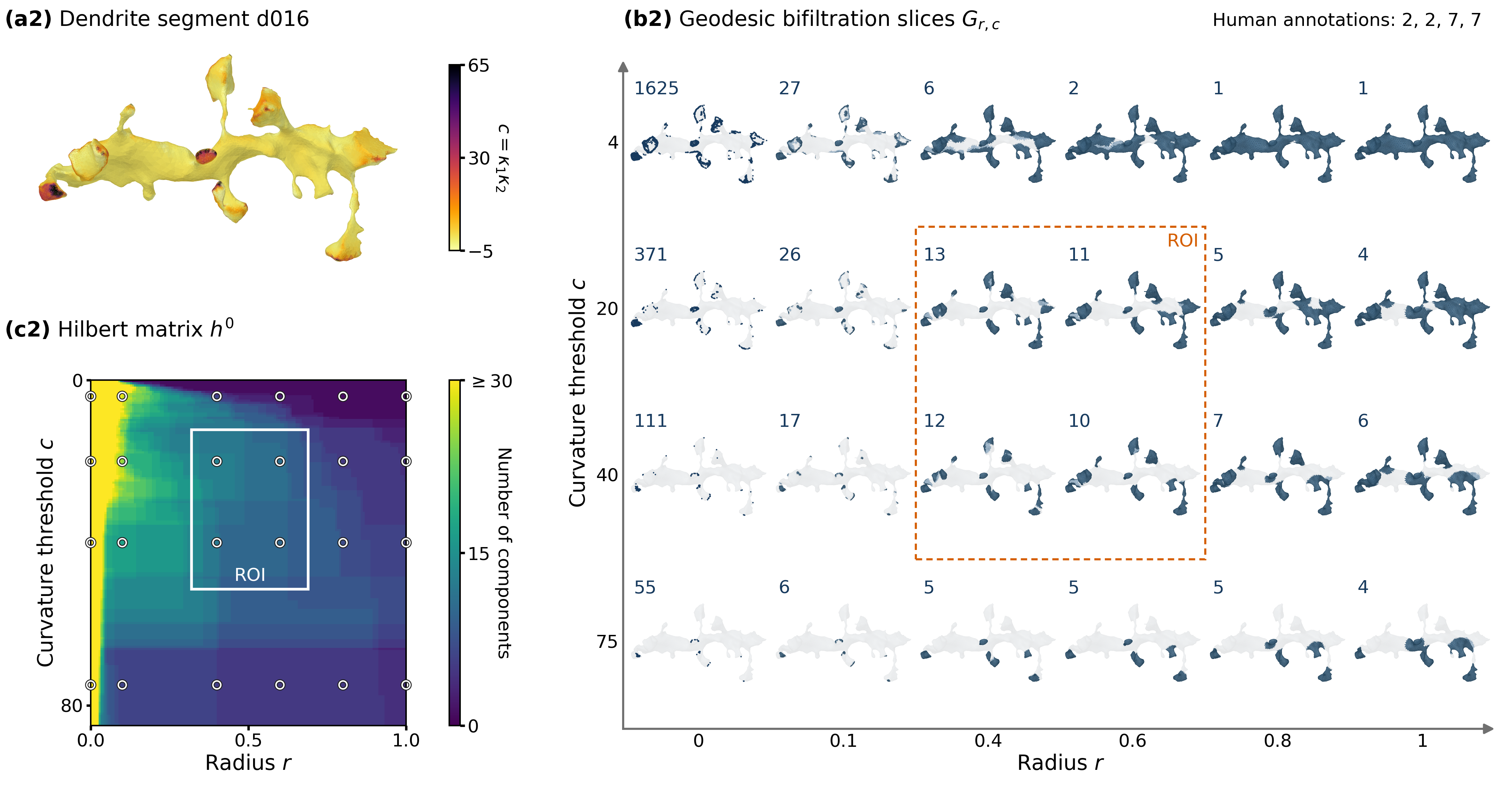}
    \caption{
    \textbf{(a1)\&(a2)}: The dendrite segments d014 and d016, colored by Gaussian product curvature.
    \textbf{(b1)\&(b2)}: The geodesic bifiltration at selected (radius, curvature threshold) parameter pairs. The number of connected components at each parameter pair is given on the top left.
    \textbf{(c1)\&(c2)}: The Hilbert matrix $h^0$ of the geodesic bifiltration. 
    Circles indicate the plotted parameter pairs in (b).
    }
    \label{SI:fig:bifiltration-ds}
\end{figure}

Figure \ref{fig:pipeline} of the main text shows an example of a Hilbert matrix for a dendrite segment. 
In Figure \ref{SI:fig:bifiltration-ds}, we present the geodesic bifiltration for two dendrite segments in more detail and show the region of interest.

\clearpage

\clearpage

\subsection{The Hilbert-count distribution and survival function}\label{sec:hilbert-count}
In the previous section, we defined the region of interest $\mathcal{R}= [r_{\min}, r_{\max}] \times [c_{\min}, c_{\max}] = [0.32,0.69]\times[12.26,51.47]$ such that for every $(r,c)\in \mathcal{R}$,
we expect the number of connected components in the geodesic superlevel bifiltration $G_{r,c}$ to provide an estimate for the number of spines.
Instead of fixing a single parameter pair in $\mathcal{R}$, we consider the entire ROI to give a probabilistic spine count estimate.
In this section, we introduce the Hilbert-count random variable, and formally define the Hilbert-count survival curve displayed in Figure \ref{fig:dendritecount} of the main text.

Let $\mathcal{I} = [a_1,b_1]\times[a_2,b_2]\subseteq\R^2$ be a region of interest and let $\mathcal{I}^\#$ be the grid of $100\times 100$ uniformly spaced curvature values and geodesic radii from $\mathcal{I}$. 
We compute the Hilbert matrix in degree $0$ of the geodesic bifiltration $G_{r,c}$ for $(r, c) \in \mathcal{I}^\#$.

\begin{figure}[h]
    \centering
    \includegraphics[]{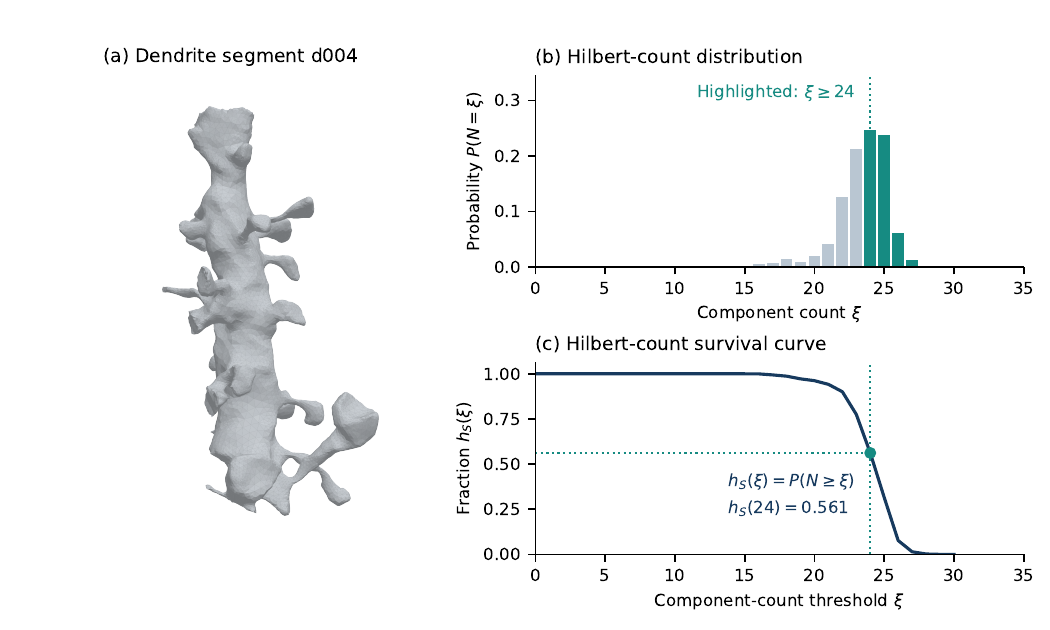}
    \caption{The distribution and survival curve of the Hilbert-count random variable $N$ for the dendrite segment d004. 
    The plotted graph of $\HilSurv(\xi)$ is extended to non-integer inputs $\xi$ by linear interpolation.
    }
    \label{SI:fig:Hilbert-count-distribution}
\end{figure}

We define the \textit{Hilbert-count} as the random variable $N_\mathcal{I}$, which assigns to uniformly randomly sampled $(r,c)\in \mathcal{I}^\#$ the number of connected components in the geodesic bifiltration $G_{r,c}$.
Sampling from $\mathcal{I}^\#$ is intended to approximate sampling from the true uniform distribution on $\mathcal{I}$.
The number of connected components in $G_{r,c}$ is equal to $h^0(r,c)$, where $h^0$ is the Hilbert function of the persistence module $H_0(G_{r,c})$.
Thus, we write
\[P(N_\mathcal{I}=\HilSurvParameter)=\frac{1}{|\mathcal{I}^\#|}\sum_{(r,c)\in \mathcal{I}^\#}\indicatorone_{\{\HilSurvParameter\}}(h^0(r,c) )\quad \text{ and }\quad
\HilSurv^\mathcal{I}(\HilSurvParameter)=P(N_\mathcal{I}\geq \HilSurvParameter)=\frac{1}{|\mathcal{I}^\#|}\sum_{(r,c)\in \mathcal{I}^\#}\indicatorone_{[\HilSurvParameter,\infty)}(h^0(r,c) ),\]
where $\indicatorone_{A}$ is the indicator function with $\indicatorone_{A}(x)=1$ if $x\in A$ and $\indicatorone_{A}(x)=0$ otherwise.
The Hilbert matrix with respect to the grid $\mathcal{I}^\#$ has entries $h^0(r,c)$ for $(r,c)\in \mathcal{I}^\#$.
Therefore, the Hilbert-count survival curve $\HilSurv^\mathcal{I}(\HilSurvParameter)=P(N_\mathcal{I} \geq \HilSurvParameter)$ at threshold $\HilSurvParameter\in\N$ is equal to the fraction of Hilbert matrix entries that are greater than or equal to $\HilSurvParameter$. 
For the Hilbert-count survival curves plotted in the main text, we use $\mathcal{I} = \mathcal{R}=[0.32,0.69]\times[12.26,51.47]$, and write $N$ and $\HilSurv$ instead of $N_\mathcal{I}$ and $\HilSurv^\mathcal{I}$ when referring to the ROI computed in the previous subsection.
The distribution of $N$ together with the corresponding survival function $\HilSurv$ of the dendrite segment d004 is shown in Figure~\ref{SI:fig:Hilbert-count-distribution}.

\clearpage

\subsection{Sensitivity of Hilbert-count survival curves to ROI parameter ranges}\label{SI:sec:roi-sensitivity}

\begin{figure}[h!]
    \centering
    \includegraphics{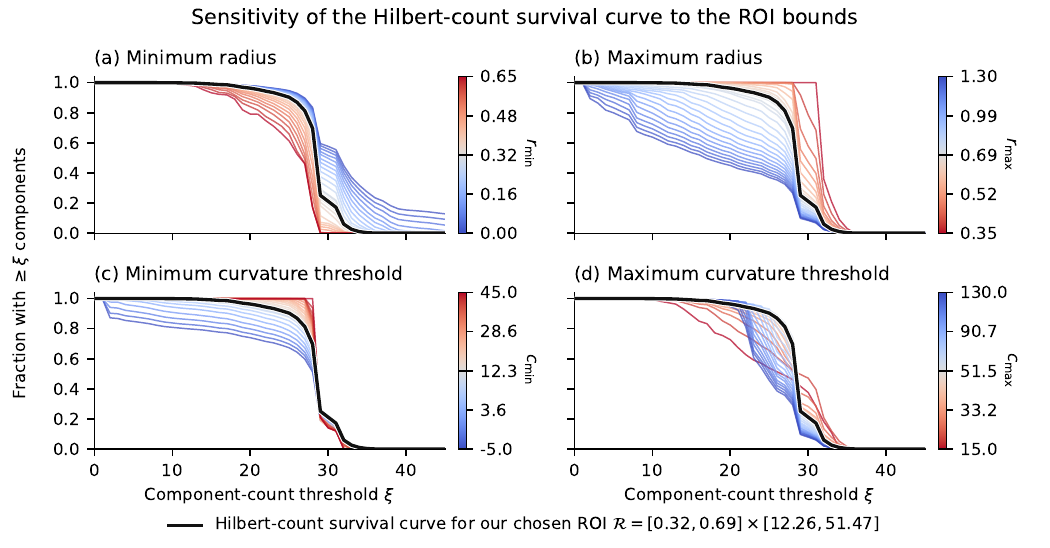}
    \caption{
    Effects of changing individual bounds of the region of interest (ROI) in the dendrite segment d009.
    The Hilbert-count survival curve of the ROI with radius range $[0.32,0.69]$ and curvature range $[12.26,51.47]$ is shown in black.
    Each plot varies one of the four range bounds, and leaves the other three fixed.
    Changes which increase the area of the ROI are colored blue, and changes which decrease the area of the ROI are shown in red.}
    \label{SI:fig:d009-roi-boundary-variations}
    \end{figure}

In this section, we investigate how Hilbert-count survival curves are affected by changing the radius or curvature threshold ranges in the ROI.
Figure \ref{SI:fig:d009-roi-boundary-variations} shows the effect on the Hilbert-count survival curve of increasing and decreasing each of the four bounds $r_{\min}$, $r_{\max}$, $c_{\min}$, and $c_{\max}$ which define the ROI.
Recall (\secref{SI:sec:roi-definition}) that we chose the radius bounds from known measurements of spine length and head diameter, while the curvature bounds were a more heuristic choice based on curvature percentiles. 
Figure~\ref{SI:fig:d009-roi-boundary-variations} suggests that small changes in the geodesic radius range have a comparatively larger effect on the Hilbert-count survival curves than small changes in the curvature range. 
It is therefore more important to choose a good geodesic radius range in the ROI, while the definition of the curvature range can be less precise.

We now give a quantitative analysis of the effect of changing the bounds of the ROI.
Let $\mathcal{I}=[a_1,b_1]\times[a_2,b_2]\subseteq\R^2$ be any region within geodesic radius-curvature parameter space.
The $L_1$-distance: 
\begin{equation}
    \|\HilSurv-\HilSurv^\mathcal{I}\|_1=\sum_{\xi\in \N}|\HilSurv(\xi)-\HilSurv^\mathcal{I}(\xi)|,
\label{SI:eq:l1error}
\end{equation}

\noindent may be used to compare the Hilbert-count survival curve $\HilSurv$ computed using the ROI $\mathcal{R} = [0.32,0.69]\times[12.26,51.47]$ to a Hilbert-count survival curve $\HilSurv^\mathcal{I}$ computed using the region $\mathcal{I}$.
We note that the $L_1$-norm of a Hilbert-count survival curve $\HilSurv^\mathcal{I}$ equals the expected value of the underlying random variable $N_\mathcal{I}$, i.e., $\mathbb{E}[N_\mathcal{I}]=\|\HilSurv^\mathcal{I}\|_1=\sum_{\xi\in \N}\HilSurv^\mathcal{I}(\xi)$, and can thus be viewed as a spine count point estimate. 

\begin{figure}[h]    
    \includegraphics{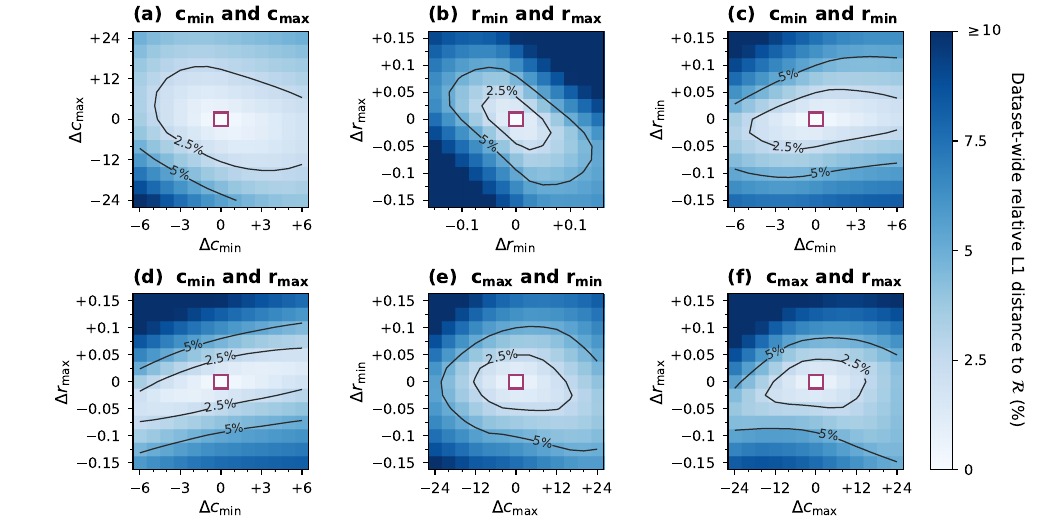}
    \caption{The effect of changing the ROI $\mathcal{R}=[r_{\min},r_{\max}]\times[c_{\min},c_{\max}]=[0.32,0.69]\times[12.26,51.47]$ on the Hilbert-count survival curve.
    Each subplot varies $2$ of the $4$ range bounds.
    The square in the center corresponds to the ROI $\mathcal{R}$ (hence the relative error is $0$).
    The other squares are colored based on the dataset-wide relative L1-distance to the Hilbert-count survival curve computed using $\mathcal{R}$.
    }
    \label{SI:fig:roi-boundary-variations-relative-L1-error}
\end{figure}

We define the \emph{dataset-wide relative $L_1$-distance} $\text{dist}(\mathcal{I}, \mathcal{R})$ of a candidate ROI $\mathcal{I}$ to the ROI $\mathcal{R}$ that we use in our analysis to be the sum over all 28 dendrite segments of the $L_1$-distances \eqref{SI:eq:l1error} between the two curves, divided by the sum over all 28 dendrite segments of the $L_1$-norm of the Hilbert-count survival curve $\HilSurv$:
\begin{equation}
\label{SI:def:distIR}
  \text{dist}(\mathcal{I}, \mathcal{R}) = \frac{\sum_{\text{all 28 dendrites}} \|\HilSurv-\HilSurv^\mathcal{I}\|_1}{\sum_{\text{all 28 dendrites}} \|\HilSurv\|_1}.
\end{equation}
The dataset-wide relative $L_1$-distance \eqref{SI:def:distIR} quantifies how much the count estimates induced by $\mathcal{I}$ differ from the counts induced by $\mathcal{R}$, normalized by a point estimate of spine count.
In Figure \ref{SI:fig:roi-boundary-variations-relative-L1-error}, we vary $2$ out of the $4$ bounds of the ROI $\mathcal{R} = [0.32,0.69]\times[12.26,51.47]$ at a time, and plot the dataset-wide relative $L_1$-distance for different ROIs $\mathcal{I}$. 

Changing the bound $c_{\min}=12.26$ by $\pm3$ only leads to a $1.4\%$ change in the Hilbert-count survival curve, see Table~\ref{tab:roi-bound-sensitivity}.
Similarly, changing $c_{\max}=51.47$ by $\pm 8$ only leads to a relative $L_1$-distance of $1.5\%$.
Even if we change $c_{\max}$ by $\pm 20$, which corresponds to adding or removing roughly $50\%$ of the area in the ROI, the relative error is only $4.3\%$.
This analysis indicates the empirical stability of the Hilbert-count survival curve with respect to small changes in the curvature threshold range.

Changing the radius range in the ROI appears to have a larger impact on the resulting Hilbert-count survival curves, see Figure \ref{SI:fig:roi-boundary-variations-relative-L1-error} and Table~\ref{tab:roi-bound-sensitivity}.
Nonetheless, small changes in the ROI radius ranges lead to small relative changes in the count functions.

\begin{table}[!ht]
\caption{Dataset-wide relative L1-distance of Hilbert-count survival curves for varying a single bound of the region of interest $\text{ROI}=[r_{\min},r_{\max}]\times[c_{\min},c_{\max}]=[0.32,0.69]\times[12.26,51.47]$.
For a bound $b\in\{r_{\min},r_{\max},c_{\min},c_{\max}\}$, the value in the $\%$-column gives the maximum of the relative $L_1$-distances for the two bounds $b\pm \Delta $.}\label{tab:roi-bound-sensitivity}
\begin{ruledtabular}
\begin{tabular}{rrrrrrrr}
\multicolumn{2}{c}{$c_{\min}$} & \multicolumn{2}{c}{$c_{\max}$} & \multicolumn{2}{c}{$r_{\min}$} & \multicolumn{2}{c}{$r_{\max}$} \\
\cline{1-2}\cline{3-4}\cline{5-6}\cline{7-8}
$\pm \Delta$ & \% & $\pm \Delta$ & \% & $\pm \Delta$ & \% & $\pm \Delta$ & \% \\
\hline
1 & 0.4 & 4 & 0.8 & 0.025 & 1.2 & 0.025 & 1.5 \\
2 & 0.9 & 8 & 1.5 & 0.05 & 2.5 & 0.05 & 3.0 \\
3 & 1.4 & 12 & 2.4 & 0.075 & 3.8 & 0.075 & 4.7 \\
4 & 2.0 & 16 & 3.3 & 0.1 & 5.0 & 0.1 & 6.4 \\
5 & 2.7 & 20 & 4.3 & 0.125 & 6.2 & 0.125 & 8.1 \\
6 & 3.5 & 24 & 5.6 & 0.15 & 7.6 & 0.15 & 9.9 \\
\end{tabular}
\end{ruledtabular}
\end{table}

\clearpage

\subsection{Overcounting and undercounting due to non-spine protrusions and mesh artifacts}
\label{SI:sec:overcounting}
\begin{figure}[h]
    \centering
    \includegraphics[width=1\linewidth]{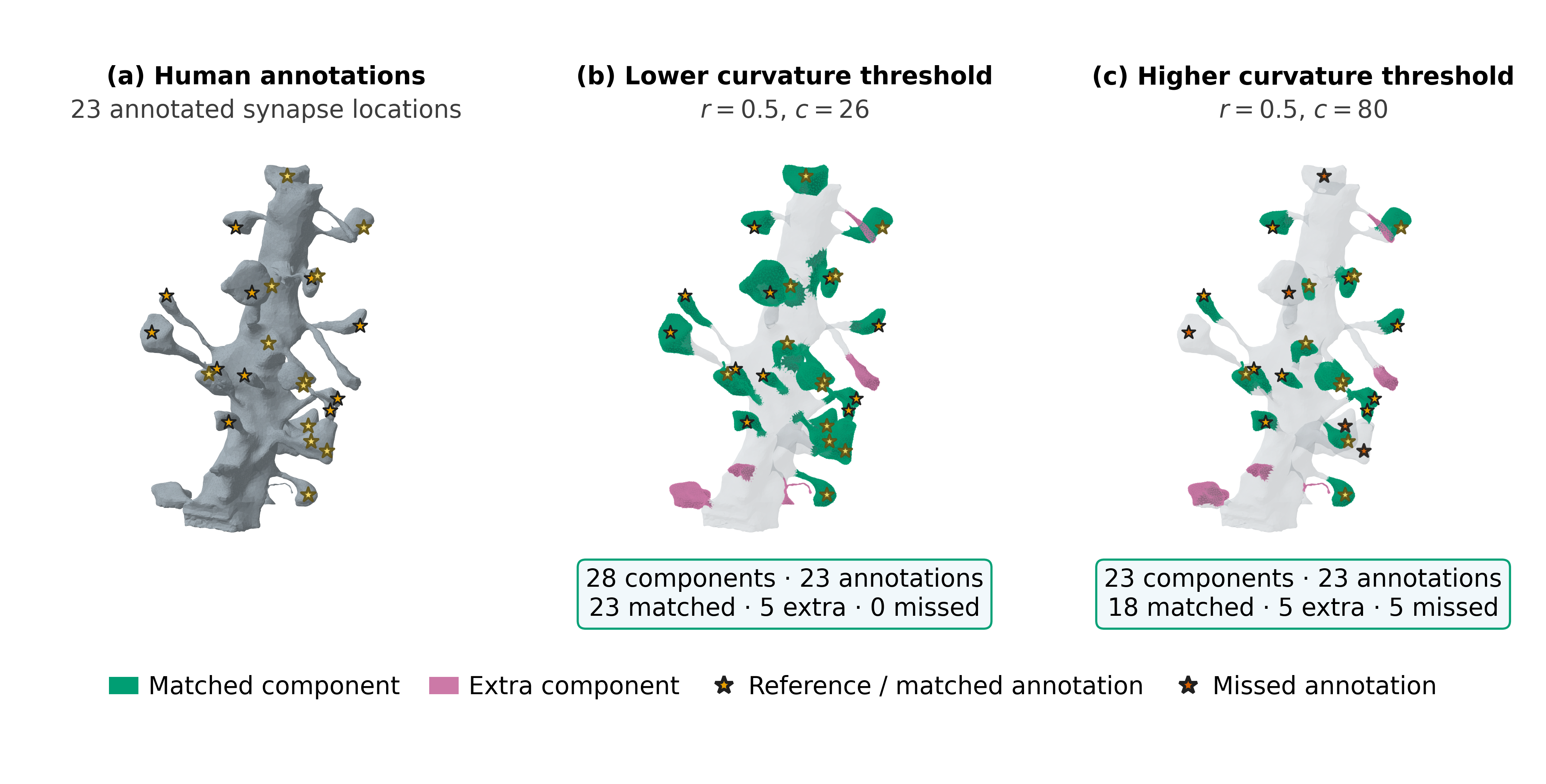}
    \caption{
    Example of a dendrite segment which contains convex spine-like protrusions, and hence connected components in the geodesic bifiltration, which do not correspond to dendritic spines.
    \textbf{Left:} The dendrite segment d009 with the human annotations of dendritic spine synapses.
    \textbf{Middle:}
    Connected components of the bifiltration at radius $0.5$ and curvature threshold $c=26$. 
    The connected components are colored in green if they contain an annotated spine-synapse location, and pink otherwise. 
    The bifiltration picks up all geometric spine-like protrusions, but its connected components overcount by 5 since 5 of these protrusions do not contain a spine-synapse annotation.
    \textbf{Right:} 
    For a larger curvature threshold, the number of connected components agrees with the number of spines, but 5 connected components do not correspond to annotated spines, and 5 annotated spines are missed. 
    }
    \label{SI:fig:overcounting}
\end{figure}

Our method may overcount or undercount spines on the dendrite, for reasons we outline in this subsection.
The geodesic bifiltration detects convex protrusions from the dendrite shaft using surface geometry, without considering the presence of a synaptic contact. 
Such protrusions include dendritic spines, but they also include spine-like protrusions lacking a synapse. 
The presence of a synapse can not in general be inferred from the spine geometry alone \cite{spine-ambiguities}.
Our method thus counts morphological dendritic spines, which can be larger in number than the synaptic dendritic spines annotated in \cite{Bartol2015}.
An example of overcounting due to non-synaptic protrusions is given in Figure~\ref{SI:fig:overcounting}.

\begin{figure}
    \centering
    \includegraphics{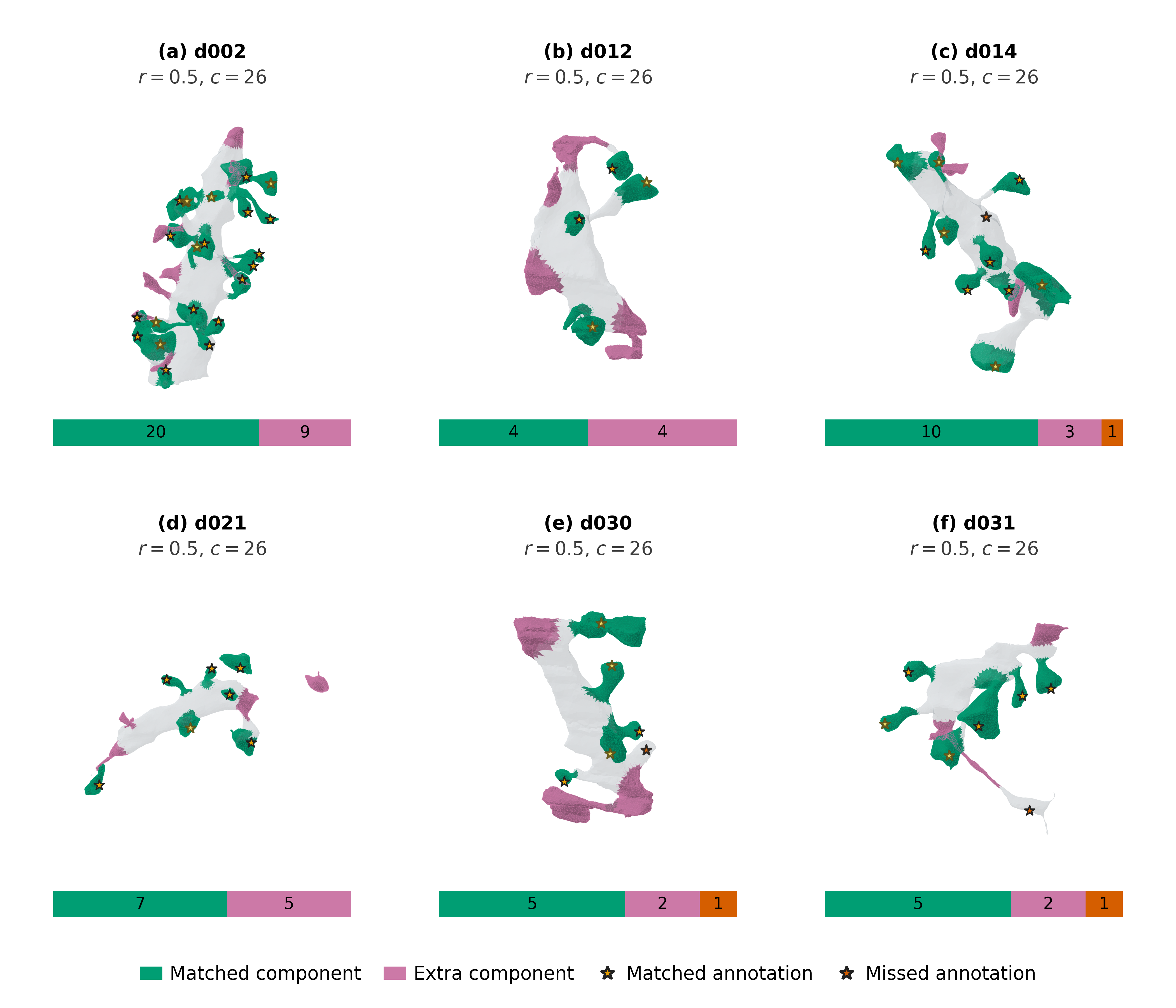}
    \caption{Example dendrite segments which contain convex protrusions, and hence connected components in the geodesic bifiltration, which do not correspond to dendritic spines.
    The plots show the connected components of the geodesic bifiltration at radius $0.5$ and Gaussian product curvature threshold $26$.
    The connected components are colored based on agreement with spine-synapse annotations.
    \textbf{(a)}: The tip of the dendrite shaft has high curvature and appears as a connected component in the bifiltration.
    \textbf{(b),(d),(e)}: The boundary of the dendrite segment has a flat cap, which can lead to points of high curvature at the segmentation boundaries and extra connected components in the bifiltration.
    \textbf{(c)}:
    An annotated spine-synapse located on a stubby spine on the dendrite shaft does not appear in connected components in the bifiltration because it does not contain points of high curvature.
    \textbf{(d)}: The mesh is not connected, so the two small connected components which are not part of the main dendrite segment contain points of high curvature and thus appear as connected components in the bifiltration.
    \textbf{(f)}: A spine head with a long synapse which is missed due to mesh artifacts at head and neck.
    }
    \label{SI:fig:failure-examples}
\end{figure}

Furthermore, some connected components appear in the geodesic bifiltration which correspond to neither spines nor spine-like protrusions from the dendrite shaft.
For example, the distal end of a dendrite,
i.e., the tip at the end of a dendrite,
contains points of high curvature, which can induce a connected component in the geodesic bifiltration that does not correspond to a spine head.
Additionally, the dendrite segments we analyze are flat at the segmentation boundary, which we assume is due to cropping.
The transition from the dendrite shaft to the flat segmentation boundary can also lead to points of high curvature, which result in additional connected components in the geodesic bifiltration.
We did not correct for such boundary artifacts in our analysis, since doing so would require additional preprocessing of the data presented in \cite{harris_2015}.
A selection of examples in which some connected components in the geodesic bifiltration do not correspond to spine-like protrusions is presented in Figure~\ref{SI:fig:failure-examples}.

\clearpage

\subsection{Evaluating the accuracy of spine counts}

We considered taking an `optimization' approach to choosing hyperparameters (such as region of interest and curvature type) for counting dendritic spines.
We determined that such an approach was not appropriate for the dendritic spine dataset, which only has 28 dendrite segments, each of which has four different human-annotated spine counts which occasionally vary significantly.
Optimizing hyperparameters for this data would risk over-fitting.
Furthermore, our method tends to overcount spine-like protrusions geometrically similar to spines, which are not recorded in the human-annotated spine count (see \secref{SI:sec:overcounting}).
It is for this reason that we chose a more heuristic approach to specializing our method to dendrite data.

However, we would suggest the following method for evaluating Hilbert-count survival curves in future work in which more data is available. 
Given human-annotated spine counts $n_1,\dots, n_l$, define the annotation count random variable $M$ as the uniform distribution on the human counts (assigning equal probability $1/l$ to each count).
The annotation count survival curve is then:
\[A_S(\HilSurvParameter)=\frac{1}{l}\sum_{i=1}^l\indicatorone_{[\HilSurvParameter,\infty)}(n_i).\]

\begin{figure}[b]
    \centering
    \includegraphics{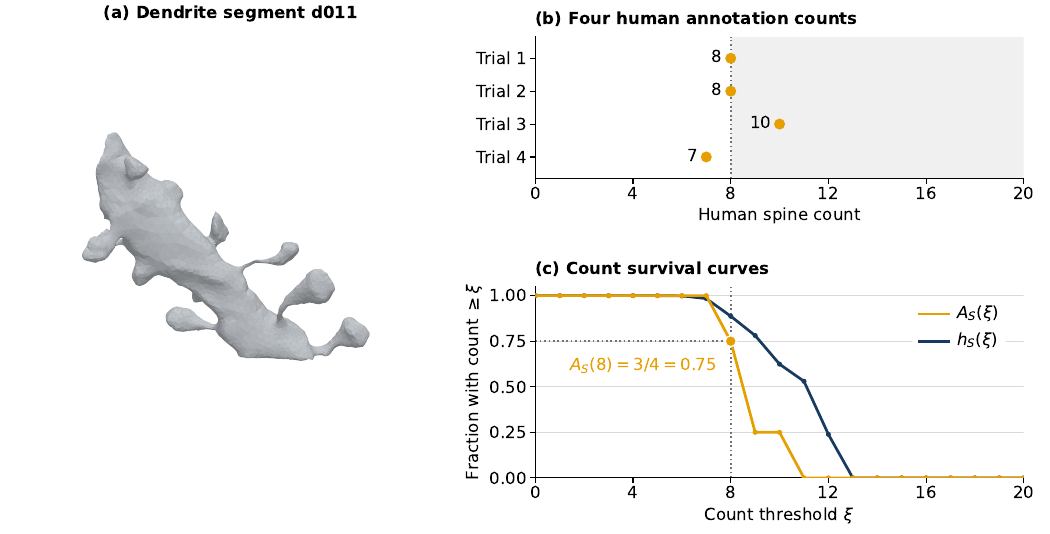}
    \caption{Construction of the annotation count survival function $A_S(\HilSurvParameter)$. 
    \textbf{(a)} The dendrite segment d011. 
    \textbf{(b)} The human annotation counts from the four different trials for the dendrite segment d011.
    \textbf{(c)} Comparison of the annotation count survival function to the Hilbert-count survival curve.
    The plotted graphs of $\HilSurv(\xi)$ and $A_S(\xi)$ are extended to non-integer inputs $\xi$ by linear interpolation.
    }
    \label{SI:fig:annotation-count-function}
\end{figure}

The $l_1$-distance $\|\HilSurv - A_S\|_1=\sum_{\HilSurvParameter\geq 1}|\HilSurv(\HilSurvParameter)-A_S(\HilSurvParameter)|$ then measures the difference between the Hilbert-count survival curve computed by our method and the collection of human-annotated spine counts. 
This distance could be minimized under different hyperparameters (such as curvature type and region of interest) to determine which best reproduce the human-annotated spine counts. 
An example of the annotation count survival curve, plotted against a Hilbert-count survival curve, is shown in Figure \ref{SI:fig:annotation-count-function}.
The Hilbert-count survival curve is slightly larger than the annotation count survival curve, due to our method counting 1--2 spine-like protrusions not recorded by the human annotations.

\clearpage

\subsection{Comparing the Euclidean and the geodesic bifiltration}

\begin{figure}[h]
    \centering
\includegraphics{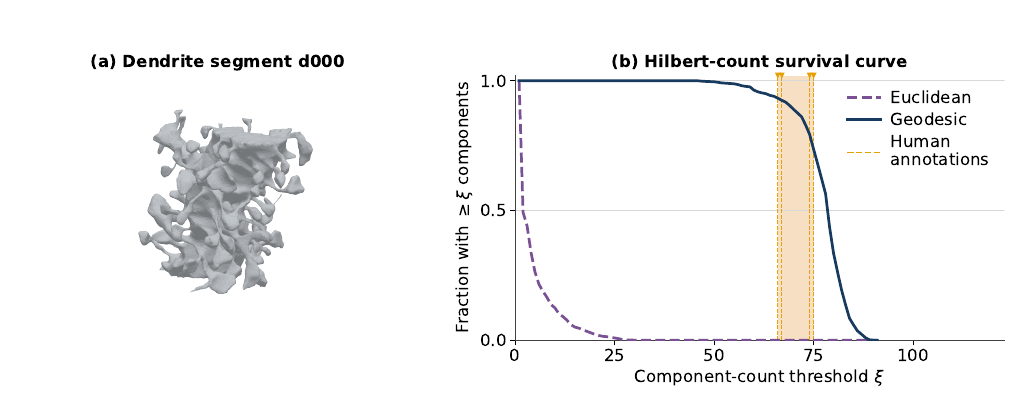}
    \caption{The Euclidean bifiltration does not count spines. (b) shows the Hilbert-count survival curve of the Euclidean superlevel bifiltration and its geodesic counterpart of the dendrite segment (a). Both filtrations use Gaussian product curvature.
    }
    \label{SI:fig:euclidean-vs-geodesic-d000}
\end{figure}

The Euclidean bifiltration is not suitable for counting spines.
Different spine heads are close to each other with respect to the Euclidean distance---much closer than they are to the dendrite shaft.
Indeed, those connected components in the Euclidean bifiltration which belong to different spine heads get connected to neighboring spines for small radius values, which means that the number of connected components does not provide an accurate estimate for the number of spines.
The geodesic distance avoids this problem by taking into account the distance between spine heads on the mesh, which is large.
Figure~\ref{SI:fig:euclidean-vs-geodesic-d000} presents the Hilbert-count survival curve for a dendrite with over 50 spines, which does not give a spine-count estimate.

\clearpage
\subsection{Comparing curvature types}

\begin{figure}
    \centering
\includegraphics[width=\linewidth,height=0.9\textheight,keepaspectratio]{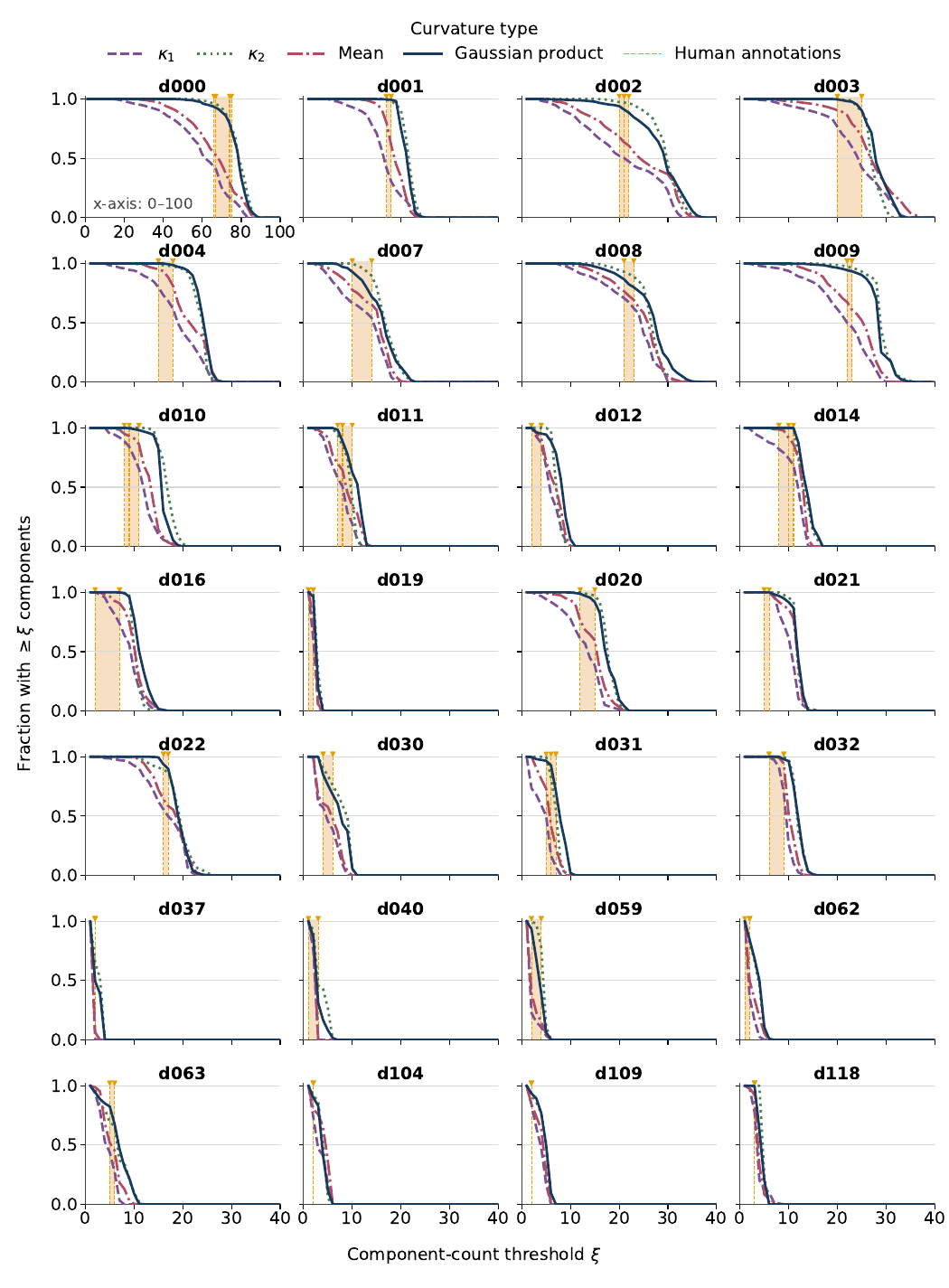}

    \caption{Comparison of Hilbert-count survival curves between curvature types for all 28 dendrite segments.
    Gaussian product curvature and $\kappa_2$ curvature yield similar results, whereas mean curvature and $\kappa_1$ curvature miss spines.
    }
    \label{SI:fig:hilbert-count-curvature-comparions-all-spines}
\end{figure}

We compare the Hilbert-count survival curves produced using maximum $\kappa_1$, minimum $\kappa_2$, mean $(\kappa_1 + \kappa_2)/2$ and Gaussian product $(\kappa_1 \cdot \kappa_2)$ curvature in Figure~\ref{SI:fig:hilbert-count-curvature-comparions-all-spines}.
We use the same curvature percentile bounds to determine the region of interest for each curvature type, but since the raw ranges of curvature values are different for each type, this step yields different curvature ranges for different curvature types.

Gaussian product curvature and minimum $\kappa_2$ curvature yield similar Hilbert-count survival curves. 
Both maximum $\kappa_1$ curvature and mean $(\kappa_1 + \kappa_2)/2$ tend to undercount spines.
Undercounting by these curvature types is most visible in the largest dendrite segment d000 in Figure~\ref{SI:fig:hilbert-count-curvature-comparions-all-spines}.
This plot confirms our intuition that only minimum and Gaussian product curvature will distinguish spine heads as separate connected components in the geodesic bifiltration.

\subsection{Smoothing and downsizing of surface meshes}

\begin{figure}
    \centering
\includegraphics[width=\linewidth,height=0.9\textheight,keepaspectratio]{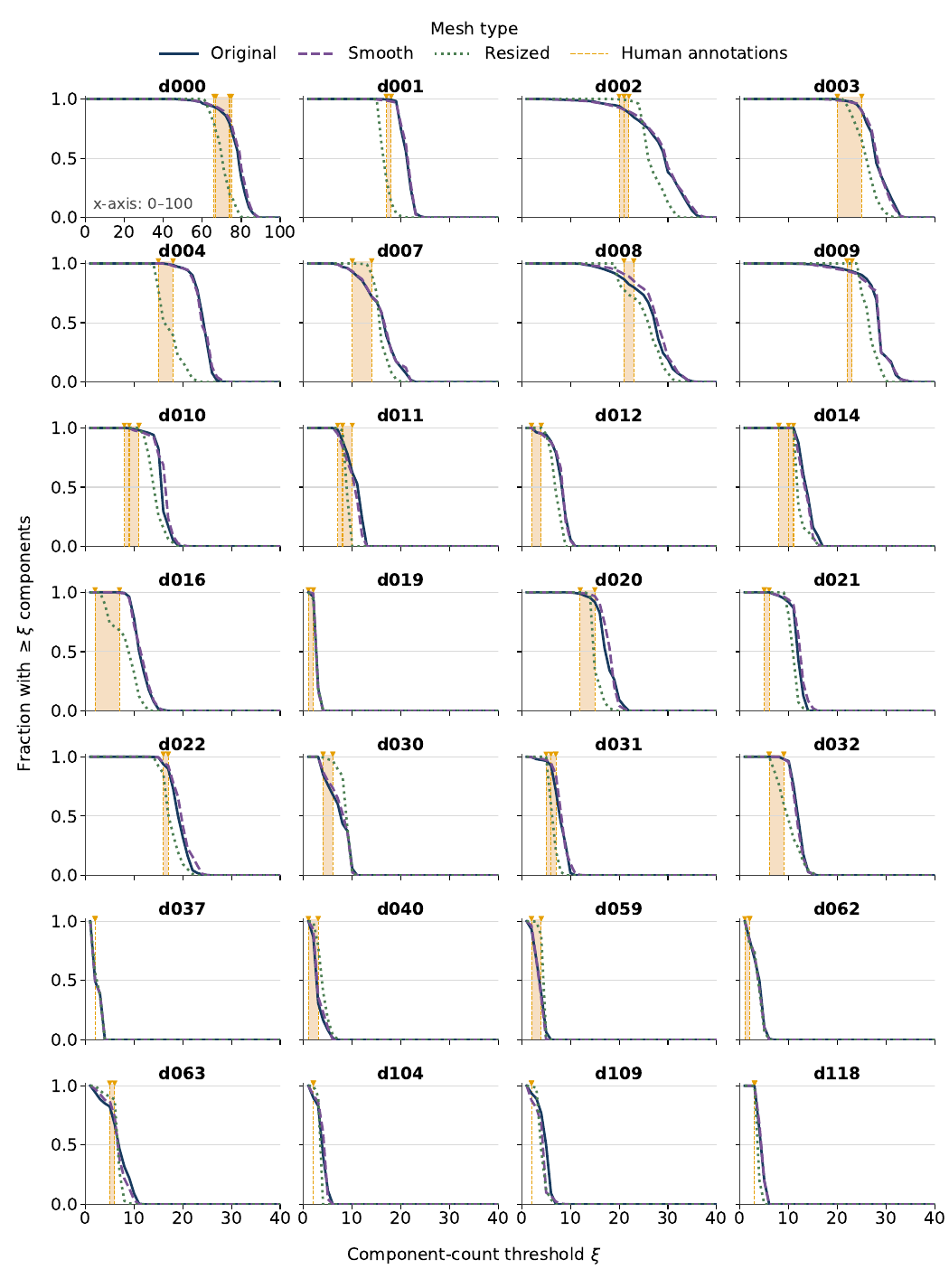}
    \caption{Effects of mesh postprocessing on Hilbert-count survival curves for all 28 dendrite segments.
    We compare the original meshes, smoothed meshes, and smoothed-and-resized meshes.
    The count curves of the original and smoothed meshes are almost identical across all dendrite segments.
    The resized smoothed meshes yield different curves in some cases.}
    \label{SI:fig:mesh_comparison_all_spines}
\end{figure}

The surface meshes from~\cite{harris_2015} were smoothed and downsized in~\cite{Geraldo2025}. 
Here, we compare the Hilbert-count survival curves of the original meshes from~\cite{harris_2015} to the smoothed and the resized meshes in Figure~\ref{SI:fig:mesh_comparison_all_spines}.
To smooth the meshes, the authors used Willmore force and a gradient-descent step.
For the resized meshes, the number of vertices was downsampled to $1/8$ of the original number of vertices by quadric decimation.

We refer the reader to \cite[page 3606]{Geraldo2025} and \cite[Supplementary Document, Section S6.2]{Geraldo2025} for further details.

A principal radius of 14 was used for the curvature computations of the original meshes, leading to an average neighborhood diameter of graph distance 1.358\microm\ for the curvature computation.
As the smoothed meshes contain the same number of vertices, we also use a principal radius of 14, which gives an average neighborhood diameter of 1.355\microm.
The downsampled meshes contain fewer vertices which are further apart.
We therefore use a principal radius of 5 for the downsampled meshes to yield a similar average neighborhood diameter of 1.335\microm.

The Hilbert-count survival curves of the original and smoothed meshes are almost identical across all dendrite segments.
This indicates that, given a densely triangulated mesh surface and a sufficiently large principal radius for the curvature computation, the Hilbert-count survival curve is not strongly affected by mesh smoothing.
It therefore appears that mesh smoothing is not necessary as a preprocessing step for our method of spine counting.
The resized meshes do yield slightly different survival curves in some cases, but the results remain similar in most cases---see Figure~\ref{SI:fig:mesh_comparison_all_spines}.

\clearpage

\bibliography{biblio}

\end{document}%
  \endgroup
  \twocolumngrid

\printbibliography{biblio}          
\end{document}